\documentclass[11pt,a4paper]{article}
\usepackage[utf8]{inputenc}
\usepackage[top=15mm,bottom=15mm,left=18mm,right=18mm]{geometry}
\usepackage{amsmath,amssymb,amsfonts}
\usepackage{mathtools}
\usepackage{graphicx}
\usepackage{array}
\usepackage{caption}
\usepackage{subcaption}
\usepackage{microtype}
\usepackage[hidelinks]{hyperref}

\graphicspath{{figures/}}
\allowdisplaybreaks

\DeclareMathOperator{\sn}{sn}
\DeclareMathOperator{\cn}{cn}
\DeclareMathOperator{\dn}{dn}
\DeclareMathOperator{\cd}{cd}
\DeclareMathOperator{\sd}{sd}
\DeclareMathOperator{\nd}{nd}
\DeclareMathOperator{\am}{am}
\DeclareMathOperator{\sgn}{sgn}

\title{Krylov-Complexity in Top-Down Holographic $\mathcal{M}$-theory inspired-QCD}
\author{Shivam Singh Kushwah\thanks{email-shivams\_kushwah@ph.iitr.ac.in}\\
Department of Physics,\\
Indian Institute of Technology Roorkee, Roorkee 247667, Uttarakhand, India}
\date{}

\begin{document}
\maketitle

\begin{abstract}
We study Krylov state complexity in a top-down holographic dual of thermal QCD-like theories: an $\mathcal{M}$-theory uplift that is UV complete (conformal in the UV), IR confining, and includes quartic curvature ($\mathcal{O}(R^{4})$) corrections. Following Caputa \textit{et al.} \cite{Caputa:2024sux}, we read off the complexity from the proper radial momentum of a massive particle released from rest in the bulk. Above $T_c$, the particle falls towards the black-hole horizon without ever reaching it. The complexity grows quadratically at first and then exponentially, with exponent $\lambda_K=2\pi T$ set by the surface gravity of the horizon. Below $T_c$, the geometry caps off smoothly. The particle now reaches the tip in finite time and bounces back, so the complexity stays bounded and oscillates. At leading order in $N$ we prove that the motion is periodic, give the period exactly as an elliptic-type integral, and find the trajectory in closed form in terms of Jacobi elliptic functions. The oscillation frequency is set by the Kaluza--Klein scale and depends on how far from the tip the particle is released. The non-conformal correction lowers the growth rate above $T_c$ and makes the oscillations longer and larger below it. We show that, at next-to-leading order in $N$, these non-conformal effects can be written in terms of a single running coupling built from the type IIA dilaton. Above $T_c$ the radial function takes the Klebanov--Strassler form dressed by this coupling, and the non-conformal factor of the late-time amplitude obeys an RG evolution equation of Callan--Symanzik type, while $\lambda_K$ is untouched by the running. Below $T_c$ the bare cascade logarithm cancels, and only its cross term with the running dilaton survives, which slightly raises the rate at the tip. The higher-derivative corrections leave $\lambda_K$ unchanged and slightly enhance the complexity, at a level suppressed in $1/N$. 
\end{abstract}

\large
\tableofcontents
\setlength{\parskip}{3pt}

\section{Introduction}\label{sec:intro}

Quantum complexity quantifies, in a precise operational sense, the difficulty of preparing a specified target state (or implementing a specified operator) starting from a chosen reference state, using a fixed set of elementary unitary operations. Complexity has become a valuable diagnostic of the dynamics of quantum many-body systems, particularly in regimes where conventional correlators fail to track the growth of information under unitary evolution. Entanglement entropy, while a powerful measure of quantum correlations, saturates on timescales set by scrambling and thermalization, and is therefore blind to the continued growth of operator or state complexity at much later times \cite{Susskind:2014rva}. This observation motivated the construction of several holographic proposals for complexity, most notably the complexity-volume (CV) and complexity-action (CA) conjectures, and, more recently, Krylov-based measures built directly from operator or state growth in the boundary theory.

The CV conjecture identifies the complexity of a boundary state with the volume of an extremal, codimension-one bulk hypersurface $B$ anchored to the corresponding boundary Cauchy slice \cite{Susskind:2014rva, Stanford:2014jda},
\begin{equation}\label{eq:CV}
\mathcal{C}_V=\max_{\Sigma=\partial B}\frac{\mathcal{V}(B)}{G_N\,l},
\end{equation}
where $G_N$ is Newton's constant and $l$ is a bulk length scale -- conventionally taken to be the AdS radius or the horizon radius $r_h$ -- whose choice is not fixed by the conjecture itself. This residual scale ambiguity motivated the complementary complexity-action (CA) proposal \cite{Brown:2015bva, Brown:2016wib}, which instead identifies complexity with the on-shell gravitational action evaluated on the Wheeler-DeWitt (WdW) patch anchored to the same boundary slice,
\begin{equation}\label{eq:CA}
\mathcal{C}_A=\frac{I_{WdW}}{\pi\hbar}.
\end{equation}
While the CA proposal removes the length-scale ambiguity of CV, it introduces its own set of subtleties, most notably the need for null-boundary counterterms to render the WdW action reparametrization-invariant, together with a persistent ambiguity in normalizing the affine parameter along the null boundaries of the patch \cite{Lehner:2016vdi} which will eventually turn out to be a mathematically tedious task for the backgrounds including the higher-derivative corrections.

Krylov complexity offers a route around these difficulties. Given only a Hamiltonian and an initial coherent state excited by conformal operators, the Lanczos algorithm generates the associated Krylov basis \textit{uniquely}, and the resulting sequence of Lanczos coefficients $\{b_n\}$ -- rather than a choice of bulk slice, gauge, or counterterm scheme -- determines the growth of complexity. The construction gained further physical weight through the universal operator growth hypothesis of Parker \textit{et al.} \cite{Parker:2018yvk}, which relates the asymptotic growth rate of $\{b_n\}$ directly to the Lyapunov exponent governing operator scrambling, thereby furnishing a boundary-intrinsic chaos diagnostic. This makes Krylov complexity a particularly well-suited probe of thermalization and operator growth in strongly coupled, finite-temperature gauge theories, where tracking the rate of information spreading across a confinement-deconfinement region is of direct physical interest.

The central idea of Krylov complexity is to characterize the dynamical spreading of an initially simple state or operator in a basis generated directly by the Hamiltonian or Liouvillian. For an operator $\mathcal{O}$, its Heisenberg evolution is governed by the Liouvillian $\mathcal{L}$,
\begin{equation}\label{eq:Liouvillian}
\mathcal{L}\mathcal{O}=[H,\mathcal{O}],\qquad \mathcal{O}(t)=e^{i\mathcal{L}t}\mathcal{O},
\end{equation}
and repeated action of $\mathcal{L}$ generates the Krylov subspace,
\begin{equation}\label{eq:Krylov-basis}
\mathcal{O},\quad \mathcal{L}\mathcal{O},\quad \mathcal{L}^2\mathcal{O},\quad\cdots.
\end{equation}
After orthonormalization through the Lanczos procedure, one obtains the Krylov basis $\{|O_n\rangle\}$ satisfying
\begin{equation}\label{eq:Lanczos}
b_{n+1}|O_{n+1}\rangle=\mathcal{L}|O_n\rangle-a_n|O_n\rangle-b_n|O_{n-1}\rangle,
\end{equation}
where $a_n$ and $b_n$ are the Lanczos coefficients. The time-evolving state or operator can consequently be expanded as
\begin{equation}\label{eq:O-expansion}
|\mathcal{O}(t)\rangle=\sum_{n=0}^{\infty}\varphi_n(t)|O_n\rangle,
\end{equation}
and the corresponding Krylov complexity is defined as
\begin{equation}\label{eq:CK-def}
\mathcal{C}_K(t)=\sum_{n=0}^{\infty}n\,|\varphi_n(t)|^2.
\end{equation}
Thus, $\mathcal{C}_K(t)$ quantifies the spreading of the evolving configuration along the dynamically generated Krylov chain, providing a measure of dynamical complexity that is distinct from spatial notions of complexity or entanglement entropy \cite{Parker:2018yvk}.

A particularly useful feature of the Krylov construction is that the Lanczos coefficients are determined by the underlying dynamics, their large-$n$ behavior is closely related to operator growth; in generic chaotic systems, one may encounter asymptotic behavior of the form
\begin{equation}\label{eq:bn-linear}
b_n\sim\alpha n,
\end{equation}
with the growth coefficient $\alpha$ providing a bound on the Lyapunov exponent,
\begin{equation}\label{eq:lyapunov-bound}
\lambda_L\leq 2\alpha.
\end{equation}
Krylov complexity therefore provides a complementary diagnostic of operator growth, scrambling, and nonequilibrium dynamics \cite{Parker:2018yvk}. In contrast to out-of-time-order correlators (OTOCs), which probe the growth of particular commutators or correlators, Krylov complexity characterizes the distribution of the evolving state or operator over the Krylov basis.

The connection between Krylov dynamics and holography becomes particularly useful when complexity is formulated in terms of state spreading. Caputa \textit{et al.} proposed a relation between the rate of spread complexity and the proper radial momentum of a massive probe particle in suitable holographic geometries \cite{Caputa:2024sux}. Schematically, this relation takes the form
\begin{equation}\label{eq:CK-Prho}
\epsilon\,\frac{d\mathcal{C}_K}{dt}=P_\rho,
\end{equation}
where $\varepsilon$ is the proportionality factor, and $P_\rho$ denotes the proper radial momentum of the infalling massive particle. This relation provides a geometric interpretation of the growth of spread/Krylov complexity in terms of radial motion in the bulk. This proposal has since been explored in a range of holographic settings \cite{Baggioli:2024wbz, Nunez:2026vhw, Fatemiabhari:2025usn, Khan:2026lcz}

To implement this prescription in the $\mathcal{M}$-theoretic QGP-like background, we will utilize the generic methodology of Nunez et al\cite{Fatemiabhari:2026goj} developed for generic warped geometries, where they provided the examples the Klebanov-Witten, Klebanov-Tseytlin, and Klebanov-Strassler geometries to test the Caputa et al's \cite{Caputa:2024sux} prescription in Eq\eqref{eq:CK-Prho}. For that we consider a massive probe as a particle propagating radially in a general static Einstein-frame geometry \cite{Fatemiabhari:2026goj}
\begin{equation}\label{eq:metric-AB}
ds_E^2=-\mathcal{A}(r)\,dt^2+\mathcal{A}(r)\mathcal{B}(r)\,dr^2+\cdots.
\end{equation}
For the geometry considered here, the functions $\mathcal{A}(r)$ and $\mathcal{B}(r)$ are determined by the corresponding background metric. In particular, identifying $\mathcal{A}(r)=|G_{tt}(r)|$ gives
\begin{equation}\label{eq:B-def}
\mathcal{B}(r)=\frac{G_{rr}(r)}{G_{tt}(r)},
\end{equation}
so that $\mathcal{A}(r)\mathcal{B}(r)=G_{rr}(r)$. The action of the massive probe particle is then
\begin{equation}\label{eq:probe-action}
S_{\rm p}=-m\int dt\,\sqrt{\mathcal{A}(r)\left(1-\mathcal{B}(r)\dot r^{\,2}\right)}.
\end{equation}
The corresponding radial momentum and conserved Hamiltonian are
\begin{equation}\label{eq:Pr}
P_r=\frac{m\mathcal{A}(r)\mathcal{B}(r)\dot r}{\sqrt{\mathcal{A}(r)\left(1-\mathcal{B}(r)\dot r^{\,2}\right)}},
\end{equation}
and
\begin{equation}\label{eq:Ham-general}
\mathcal{H}=\frac{m\mathcal{A}(r)}{\sqrt{\mathcal{A}(r)\left(1-\mathcal{B}(r)\dot r^{\,2}\right)}}.
\end{equation}
Solving for the radial velocity, one obtains
\begin{equation}\label{eq:rdot-general}
\dot r(t)=\pm\frac{1}{\mathcal{H}}\sqrt{\frac{\mathcal{H}^2-m^2\mathcal{A}(r)}{\mathcal{B}(r)}},
\end{equation}
and, equivalently,
\begin{equation}\label{eq:t-of-r}
\frac{t-t_0}{\mathcal{H}}=\pm\int dr\,\sqrt{\frac{\mathcal{B}(r)}{\mathcal{H}^2-m^2\mathcal{A}(r)}}.
\end{equation}
The resulting trajectory determines the proper radial momentum entering the spread-complexity relation from Eq\eqref{eq:CK-Prho}, and therefore provides a direct link between the bulk probe dynamics and the time evolution of $\mathcal{C}_K(t)$.

Following the framework formulated by Caputa et al.\cite{Caputa:2024sux}, the time evolution of the holographic Krylov complexity satisfies the canonical relation $\epsilon\,\partial_t\mathcal{C}_K=\mathcal{P}_\rho$. Choosing a parameterized proper radial coordinate defined by $d\rho^2=\mathcal{A}(r)\mathcal{B}(r)\,dr^2$ establishes the coordinate transformation rule $d\dot r/d\dot\rho=1/\sqrt{\mathcal{A}(r)\mathcal{B}(r)}$, which maps the conjugate momentum formulation to:
\begin{equation}\label{eq:Prho-def}
\epsilon\,\partial_t\mathcal{C}_K=\mathcal{P}_\rho=\frac{\partial L}{\partial\dot\rho}=\frac{\partial L}{\partial\dot r}\frac{d\dot r}{d\dot\rho}\,,
\end{equation}
which evaluates directly to the final coordinate-independent form:
\begin{equation}\label{eq:CKdot-general}
\epsilon\,\dot{\mathcal{C}}_K=\sqrt{\frac{\mathcal{H}^2-m^2\mathcal{A}(r)}{\mathcal{A}(r)}}\,.
\end{equation}

This construction is particularly useful in top-down holographic backgrounds, where the geometry encodes warp factor, conifold structures etc. Finite-temperature effects, flavor contributions, non-conformal deformations, and higher-derivative corrections modify $\mathcal{A}(r)$ and $\mathcal{B}(r)$ and consequently alter the radial trajectory and the associated Krylov dynamics. In the present work, we exploit this correspondence to investigate how these geometric deformations affect the evolution of Krylov complexity in the confined and deconfined phases of the $\mathcal{M}$-theoretic QGP setup. In the deconfined phase, the probe dynamics is governed by the black-hole geometry, whereas in the confined phase the geometry terminates at an IR endpoint or end-of-the-space denoted as $r_0$, leading to qualitatively different radial motion and, consequently, different behaviour of the Krylov complexity.

From Ref. \cite{Caputa:2024sux}, the proposal of Caputa \textit{et al.} for computing Krylov complexity in holographic gravity duals plays a central role in our analysis. Their construction rests on the observation that Krylov complexity -- describing the evolution of an initially simple state into a complex one -- can be effectively mimicked, or probed, by the motion of an infalling massive particle in the dual bulk geometry. This observation underlies their conjecture that the rate of spread complexity growth is directly proportional to the proper radial momentum of the infalling particle, $\dot{\mathcal{C}}\sim P_{\rm proper}$.

We adopt this relation as a \textit{postulate}, taking it to hold even in non-conformal settings where the dual geometry is no longer (asymptotically) AdS. One might object that the original construction of Ref. \cite{Caputa:2024sux} relies explicitly on the $SL(2,\mathbb{R})$ subgroup of the $SO(2,p)$ isometry group of AdS$_{p+1}$, and is therefore justified, strictly speaking, only in conformal or near-AdS regimes. Nevertheless, in the absence of a rigorous non-conformal derivation of this relation, we treat $\dot{\mathcal{C}}\sim P_{\rm proper}$ as a conjecture to be tested empirically rather than derived from first principles, following the methodology of Ref. \cite{Fatemiabhari:2026goj}, where Nu\~nez \textit{et al.} tested this postulate to genuinely non-conformal backgrounds, including the Klebanov--Tseytlin (KT), and Klebanov--Strassler (KS) models. Building on this body of work, we further extend the analysis of Nu\~nez \textit{et al.} by adopting the conjecture of Caputa \textit{et al.} as a postulate and testing it within the UV-complete, IR-confining, top-down M-theoretic inspired QCD model incorporating HD-corrections.

The remainder of this paper is organized as follows. In Sec. \ref{sec:setup}, we review the construction of the top-down $\mathcal{M}$-theoretic background dual to thermal QCD-like theories, summarizing the parent type IIB setup, its SYZ-mirror uplift to eleven-dimensional supergravity, and the $\mathcal{O}(R^4)$ corrections. In Sec. \ref{sec:deconfined}, we apply the proper-momentum realization of spread/Krylov complexity to the deconfined phase ($T>T_c$). We derive the radial trajectory and the Hamiltonian of an infalling massive probe in the black-hole background, obtain the early-time quadratic and late-time exponential growth with Krylov exponent $\lambda_K=2\pi T$, compute the $\mathcal{O}(\beta)$ corrections (Sec. \ref{sec:deconf-beta}), and confirm these results numerically (Sec. \ref{sec:deconf-num}). In Sec. \ref{sec:confined}, we repeat this analysis for the confined background ($T<T_c$), where the geometry ends at a smooth IR tip $r_0$ rather than at a horizon. We analyse the complexity rate near the tip, obtain its $\mathcal{O}(\beta)$ corrections (Sec. \ref{sec:conf-beta}), and compute the trajectory, the proper momentum and the complexity numerically (Sec. \ref{sec:conf-num}), contrasting the bounded, periodic behaviour with the unbounded growth of the deconfined phase. In Sec. \ref{sec:dilaton}, we show that, at next-to-leading order in $N$, the non-conformal part of the complexity rate in both phases can be written in terms of a single running coupling built from the type IIA dilaton. In the deconfined phase this gives the Klebanov--Strassler cascade dressed by the running dilaton, with a cascade $\beta$-function and an RG evolution equation of Callan--Symanzik type for the non-conformal factor of the late-time amplitude. In the confined phase only the cross term between the cascade and the running dilaton survives. We also compare our results with the universal features identified in recent holographic studies. Sec. \ref{sec:conclusion} summarizes our results. Appendix \ref{app:turning} shows that the probe has no turning point in the black-hole background, and Appendix \ref{app:periodic} proves the periodicity of the probe motion in the confined phase, gives the period exactly, and gives the trajectory in closed form. Appendix C derives the ratio $\mathcal{T}_{\rm IR}/\mathcal{T}_{\rm UV}\simeq0.800$ of the oscillation periods for infrared and ultraviolet release, quoted in Eq.~(\ref{eq:period-ratio-th}). Appendix D lists the components of the M-theory metric in the black-hole and thermal backgrounds that enter the probe dynamics, together with the compact notation used in the main text.

\section{$\mathcal{M}-$QGP Setup: A Short Review}\label{sec:setup}

In this construction, the parent type IIB setup features $N$ spacetime-filling D3-branes situated at the tip of a warped resolved conifold. In addition, $M$ spacetime-filling D5-branes wrap a shrinking $S^2$ at the North Pole of the resolved, squashed $S^2$ of radius $a$ (the resolution parameter), with an equal number of anti-D5-branes positioned at the South Pole to ensure UV consistency. Flavor degrees of freedom enter via $N_f$ D7-branes, embedded through the Ouyang prescription \cite{Ouyang:2003df}, which wrap a vanishing squashed $S^3$ and extend into the IR down to $|\mu_{Ouyang}|^{2/3}$, where $|\mu_{Ouyang}|$ denotes the modulus of the Ouyang embedding parameter for the flavor D7-branes, defined via
\begin{equation}\label{eq:Ouyang}
\left(9a^2r^4+r^6\right)^{1/4}e^{\frac{i}{2}(\psi-\phi_1-\phi_2)}\sin\frac{\theta_1}{2}\sin\frac{\theta_2}{2}=\mu_{\rm Ouyang}.
\end{equation}
To preserve conformality, an equal number of $\overline{D7}$-branes are present in the UV. These flavor branes give rise to a UV $SU(N_f)\times SU(N_f)$ symmetry, which is broken down to the diagonal $SU(N_f)$ in the IR - where the $\overline{D7}$-branes are absent -- reflecting the onset of chiral symmetry breaking.

In the bulk description \cite{metrics}, deforming the vanishing squashed $S^3$ of the conifold generates IR confinement in the dual gravity theory. Finite temperature is incorporated via thermal backgrounds for $T<T_c$ and black-hole geometries for $T>T_c$. A finite separation between the $D5$-$\overline{D5}$ branes requires an additional $S^2$ resolution of the conifold, characterized by the resolution parameter $a$. Including backreaction modifies the warp factor and fluxes, yielding a warped, resolved, and deformed conifold geometry in the large-$N$ limit. This Type IIB dual of \cite{metrics} is particularly useful in the intermediate-$N$ MQGP limit discussed in \cite{MQGP}.\\
\begin{equation}\label{eq:MQGP-limit}
g_s\equiv\frac{1}{\mathcal{O}(1)},\quad M,N_f\equiv\mathcal{O}(1),N>1:\frac{\left(g_sM^2\right)^{m_1}\left(g_sN_f\right)^{m_2}}{N}<1,\ m_{1,2}\in\mathbb{Z}^+\cup\{0\},
\end{equation}
In the IR, at the completion of the Seiberg-like duality cascade, one has $N_c=M$. From \cite{ACMS}, for the values of $g_s$, $M$, and $N_f$ listed in the table\eqref{tab:values}. For the flavor sector, we study embeddings of
\begin{table}[t]
\centering
\footnotesize
\begin{tabular}{|c|c|c|p{0.17\textwidth}|}
\hline
S. No. & Parameter & Value chosen & Physics reason\\ \hline
1. & $g_s$ & 0.1 & QCD fine structure constant at EW scale\\ \hline
2. & $M$ & 3 & Number of colors after a Seiberg-like duality cascade to match real QCD\\ \hline
3. & $N_f$ & 2 or 3 & Number of light quarks in real QCD\\ \hline
\end{tabular}
\caption{QCD-Motivated values of $g_s,M,N_f$. Values consistent with \eqref{eq:MQGP-limit}.}
\label{tab:values}
\end{table}
D7-branes in the small Ouyang modulus limit ($|\mu_{\rm Ouyang}|\ll1$, as defined in \eqref{eq:Ouyang}), taking $N_f=2$ or $3$, in order to model the light-quark sector \cite{Vikas+Gopal+Aalok}.

The $\mathcal{M}$-theory uplift of \cite{metrics} incorporates $\mathcal{O}(R^4)$ corrections in 11-dimensional supergravity in order to probe the intermediate coupling regime of thermal QCD, as discussed in \cite{OR4}. The construction begins by obtaining the Type IIA Strominger--Yau--Zaslow (SYZ) mirror of the Type IIB background via a triple T-duality along a local sLag $T^3(x,y,z)$ \cite{M.Ionel and M.Min-OO (2008)}, where $(x,y,z)$ are the toroidal equivalents of $(\phi_1,\phi_2,\psi)$, in the large complex-structure limit \cite{MQGP, NPB}. Under T-duality, all color and flavor branes of the Type IIB theory are mapped to color and flavor D6-branes. The resulting background is then uplifted to M-theory, yielding a genuine $G_2$-structure consistent with the equations of motion, as in \cite{SYZ-free-delocalization}. This uplift is shown to remain valid even after removing the intermediate delocalization approximation. The analysis is further simplified by working near small $\theta_{1,2}$ and in the vanishing Ouyang modulus limit, effectively focusing on the light-quark sector (first-generation quarks [+ the $s$ quark]) as defined via (\eqref{eq:Ouyang}).\\
\begin{equation}\label{eq:delocalisation}
(\theta_1,\theta_2)=\left(\frac{\alpha_{\theta_1}}{N^{1/5}},\frac{\alpha_{\theta_2}}{N^{3/10}}\right),\ \alpha_{\theta_{1,2}}\equiv\mathcal{O}(1).
\end{equation}
Additionally, the somewhat differing powers of $N$ for the delocalized $\theta_{1,2}$ serve as a reminder that the resolved $S^2(\theta_2,\phi_2)$ and the vanishing $S^2(\theta_1,\phi_1)$, within the pair of squashed $S^2$'s, do not sit on the ``same footing''. From the perspective of the on-shell action, substituting $N^{1/5}\sin\theta_1$ or $N^{3/10}\sin\theta_2$ for the $\mathcal{O}(1)$ delocalization parameters $\alpha_{\theta_{1,2}}$, respectively, renders the results independent of the delocalization up to $\mathcal{O}\left(\frac{1}{N}\right)$ (as shown in \cite{OR4}). One can subsequently choose an alternative delocalization by substituting $\sin\theta_{1,2}$ with
\begin{eqnarray}\label{eq:delocalisation-gen}
&&\left(\frac{\tilde\alpha_{\theta_1}}{N^{\gamma_{\theta_1}}},\frac{\tilde\alpha_{\theta_2}}{N^{\gamma_{\theta_2}}}\right),\gamma_{\theta_1}\neq\frac{1}{5},\gamma_{\theta_2}\neq\frac{3}{10},\ \tilde\alpha_{\theta_{1,2}}\equiv\mathcal{O}(1)
\end{eqnarray}
We define the $\mathcal{M}$-theory uplift (finite-but-large-$N$/intermediate coupling) metric of \cite{metrics} as follows \cite{MQGP}, \cite{OR4},
{\footnotesize
\begin{eqnarray}\label{eq:metric-bh}
&&ds_{11}^2=e^{-\frac{2\phi^{\rm IIA}}{3}}\Bigg[\frac{1}{\sqrt{h(r,\theta_{1,2})}}\left(-g(r)dt^2+\left(dx^1\right)^2+\left(dx^2\right)^2+\left(dx^3\right)^2\right)+\sqrt{h(r,\theta_{1,2})}\left(\frac{dr^2}{g(r)}+ds^2_{\rm IIA}(r,\theta_{1,2},\phi_{1,2},\psi)\right)\Bigg]\nonumber\\
&&+e^{\frac{4\phi^{\rm IIA}}{3}}\left(dx^{11}+A_{\rm IIA}^{F_1^{\rm IIB}+F_3^{\rm IIB}+F_5^{\rm IIB}}\right)^2,
\end{eqnarray}}
where $A_{\rm IIA}^{F^{\rm IIB}_{i=1,3,5}}$ (the type IIA RR 1-forms) are generated from the type IIB fluxes ($F_{1,3,5}^{\rm IIB}$) via the SYZ mirror applied to the type IIB string dual \cite{metrics}, $\phi^{\rm IIA}$ is the type IIA dilaton profile, and $g(r)=1-\frac{r_h^4}{r^4}$. The thermal gravitational dual for low-temperature QCD, denoted $T<T_c$, is then defined as follows:
{\footnotesize
\begin{eqnarray}\label{eq:metric-th}
&&ds_{11}^2=e^{-\frac{2\phi^{\rm IIA}}{3}}\Bigg[\frac{1}{\sqrt{h(r,\theta_{1,2})}}\left(-dt^2+\left(dx^1\right)^2+\left(dx^2\right)^2+\tilde g(r)\left(dx^3\right)^2\right)+\sqrt{h(r,\theta_{1,2})}\left(\frac{dr^2}{\tilde g(r)}+ds^2_{\rm IIA}(r,\theta_{1,2},\phi_{1,2},\psi)\right)\Bigg]\nonumber\\
&&+e^{\frac{4\phi^{\rm IIA}}{3}}\left(dx^{11}+A_{\rm IIA}^{F_1^{\rm IIB}+F_3^{\rm IIB}+F_5^{\rm IIB}}\right)^2,\nonumber\\
\end{eqnarray}}
where $\tilde g(r)=1-\frac{r_0^4}{r^4}$. Note that exchanging $t\rightarrow x^3$ and $x^3\rightarrow t$ in \eqref{eq:metric-bh}, followed by a Double Wick rotation in the new $x^3,t$ coordinates, reproduces \eqref{eq:metric-th}, as in the standard holographic description of the confinement--deconfinement transition \cite{Witten:1998zw}; here $h(r,\theta_{1,2})$ denotes the ten-dimensional warp factor \cite{metrics, MQGP}. Equivalently, this relation can be written as $-g_{tt}^{\rm BH}(r_h\rightarrow r_0)=g_{x^3x^3}^{\rm thermal}(r_0)$ and $g_{x^3x^3}^{\rm BH}(r_h\rightarrow r_0)=-g_{tt}^{\rm Thermal}(r_0)$, consistent with the results of \cite{VA-Glueball-decay, OR4} (see \cite{Kruczenski et al-2003} for the analogous discussion of Euclidean/black $D4$-branes in type IIA).

We now consider the spatial part of the solitonic $M3$-brane [which, locally, can be viewed as a homologous sum of $S^2_{\rm squashed}$ wrapped over a solitonic $M5$-brane \cite{DM-transport-2014}] appearing in \eqref{eq:metric-th}. Its world-volume is given by $\mathbb{R}^2(x^{1,2})\times S^1(x^3)$, with the associated Kaluza--Klein scale $M_{\rm KK}$ taken to be extremely small, $\frac{2r_0}{L^2}\left[1+\mathcal{O}\left(\frac{g_sM^2}{N}\right)\right]$. The circle $S^1(x^3)$ has a correspondingly large period $\frac{2\pi}{M_{\rm KK}}$, where $L=\left(4\pi g_sN\right)^{\frac14}$ and $r_0$ is the very small IR cut-off defining the thermal background (see also \cite{Armoni et al-2020}). In this way, 4D physics is recovered in the limit $\lim_{M_{\rm KK}\rightarrow0}\mathbb{R}^2(x^{1,2})\times S^1(x^3)=\mathbb{R}^3(x^{1,2,3})$. For the $T<T_c$ thermal background of \eqref{eq:metric-th}, we henceforth set $\tilde g(r)$ to unity in the working metric.

The eleven-dimensional supergravity action of \cite{OR4}, including the $\mathcal{O}(R^4)$ terms, is given by:

\begin{eqnarray}\label{eq:S11}
S&=&\frac{1}{2\kappa_{11}^2}\left[S_M+S_{\partial M}+S_{HD}\right]-\mathcal{S}^{\rm ct},
\end{eqnarray}

where\\

\begin{eqnarray}\label{eq:S11-terms}
S_M&=&\int_{M_{11}}\sqrt{g}\,R-\frac12\int_{M_{11}}\sqrt{g}\,G_4^2-\frac16\int_{M_{11}}C_3\wedge G_4\wedge G_4,\nonumber\\
S_{\partial M}&=&\int_{\partial M_{11}}\sqrt{h}\,K,\nonumber\\
S_{HD}&=&\frac{\left(4\pi\kappa_{11}^2\right)^{\frac23}}{\left(2\pi\right)^4\,3^2\cdot2^{13}}\Bigg(\int_{\mathcal{M}}d^{11}x\,\sqrt{g}\left(J_0-\frac12E_8\right)+3^2\cdot2^{13}\int C_3\wedge X_8+\int t_8t_8\,G^2R^3+\cdots\Bigg).
\end{eqnarray}
with,
\begin{align}\label{eq:J0-kappa}
&J_0=3\cdot2^8(R^{HMNK}R_{PMNQ}{R_H}^{RSP}{R^Q}_{RSK}+\frac12R^{HKMN}R_{PQMN}{R_H}^{RSP}{R^Q}_{RSK}),\nonumber\\
&\kappa_{11}^2=\frac{(2\pi)^8l_p^9}{2}.
\end{align}

See \cite{OR4} for the explicit expressions for $E_8$, $X_8$, and $t_8$. Here, $\mathcal{S}^{\rm ct}$ denotes the counterterms required for the holographic renormalization of the action in \eqref{eq:S11}. The higher-derivative contributions exhibit a hierarchy, with the $J_0$ term providing the dominant contribution among the higher-derivative corrections \cite{MQGP}. By varying the action with respect to the metric $g_{MN}$ and the three-form potential $C_{MNP}$, we obtain the corresponding equations of motion. The former gives the Einstein equations, including the higher-derivative corrections at $\mathcal{O}(\beta)$, while the latter yields the equation of motion for the three-form potential. These coupled equations can be solved perturbatively in $\beta$ by employing the following ansatz:
\begin{align}\label{eq:ansatz}
&g_{MN}=g_{MN}^{\beta^0}+\beta g_{MN}^{\beta},\nonumber\\
&C_{MNP}=C_{MNP}^{(0)}+\beta C_{MNP}^{\beta}.
\end{align}
where \cite{Becker-sisters-O(R^4)}:
\begin{equation}\label{eq:beta-def}
\beta\equiv\frac{\left(2\pi^2\right)^{\frac13}\left(\kappa_{11}^2\right)^{\frac23}}{\left(2\pi\right)^4\,3^22^{12}}\sim l_p^6.
\end{equation}
EOM corresponding to $C_{MNP}$ may be expressed symbolically as follows\footnote{In \eqref{eq:C3-EOM}, $\epsilon_{11}\partial C^{\beta^0}\partial C^{\beta}$ is a schematic way of writing $\epsilon^{M_1\ldots M_{11}}\partial_{[M_4}C^{\beta^0}_{M_5M_6M_7]}\partial_{[M_8}C^{\beta}_{M_9M_{10}M_{11}]}$ with $\epsilon_{11}$ denoting $\epsilon^{M_1\ldots M_{11}}$.}:
\begin{eqnarray}\label{eq:C3-EOM}
&&\beta\partial\left(\sqrt{-g}\partial C^{\beta}\right)+\beta\partial\left[\left(\sqrt{-g}\right)^{\beta}\partial C^{\beta^0}\right]+\beta\epsilon_{11}\partial C^{\beta^0}\partial C^{\beta}=\mathcal{O}(\beta^2)\sim0\nonumber\\
&&\hspace{3.2in}[\mbox{up to }\mathcal{O}(\beta)].\nonumber\\
\end{eqnarray}
$C_{MNP}^{\beta}=0$ has been proven in \cite{OR4} to be a consistent truncation of $\mathcal{O}(\beta)$ corrections the $\mathcal{M}$-theory uplift of \cite{MQGP}, \cite{NPB} provided $\mathcal{C}_{zz}-2\mathcal{C}_{\theta_1z}=0,|\mathcal{C}_{\theta_1x}|\ll1$ where $C_{MN}$ are the constants of integration appearing in the solutions to the equations of motion of $h_{MN}$. In light of this, $\mathcal{O}(R^4)$ corrections are applied exclusively to the metric and are defined as:
\begin{equation}\label{eq:delta-g}
\delta g_{MN}=g_{MN}^{\beta}=g_{MN}^{\beta^0}f_{MN}(r).
\end{equation}
With $\mathcal{O}(R^4)$ corrections included, the $\mathcal{M}$ theory metric typically takes a particular form:
\begin{equation}\label{eq:metric-fMN}
g_{MN}=g_{MN}^{\beta^0}\left(1+\beta f_{MN}(r)\right).
\end{equation}
where $f_{MN}(r)$ are given in \cite{OR4}. The metric components \eqref{eq:metric-fMN} are worked out near the $\psi=2n\pi,\ n=0,1,2$ coordinate patches, in which $g_{rM}=0$ for $M\neq r$, and where the $M_5=(S^1\times_wR^3)\times R_{>0}$ and the unwarped $\tilde M_6(S^1_{\mathcal{M}}\times_wT^{\rm NE})$ of $SU(3)$ structure -- with $S^1_{\mathcal{M}}$ the $\mathcal{M}$-theory circle and $T^{\rm NE}$ the non-Einsteinian deformation of $T^{1,1}$ -- decouple.

We now turn to one of the most puzzling questions underlying the calculations of the forthcoming sections: under what circumstances can the flavour degrees of freedom be accounted for without explicitly introducing probe branes? This can be addressed by recalling that, upon uplifting the type IIA mirror to $\mathcal{M}$-theory, all the $D6$-branes - both color and flavor - are replaced by geometry and fluxes (e.g., converted into KK-monopoles), leaving us with $\mathcal{M}$-theory on a $G_2$-structure manifold in which no explicit branes survive. In particular, in our setup, the flavor sector - originally introduced via space-time filling $N_f$ flavor $D6$-branes embedded through a trivial Ouyang embedding - is likewise geometrized upon uplift: the charges $M$ and $N_f$ are realized entirely as flux data on the internal geometry rather than as sources for explicit branes. This is precisely what renders the $\mathcal{M}$-theory uplift a so-called ``no-brane'' uplift, and it is in this sense that probe fundamental branes are not required to introduce the fundamental (flavor) sector.

\section{Krylov-Complexity in the deconfined regime $T>T_c$}\label{sec:deconfined}

In Sec. \ref{sec:intro}, we introduced generic expressions for the canonical momentum and the conserved Hamiltonian associated with the generalized warped geometries of Nunez \textit{et al.} \cite{Fatemiabhari:2026goj}. To incorporate higher-derivative corrections into the Krylov state complexity, we decompose both the metric and the Hamiltonian into a leading-order piece and a first-order correction in the coupling $\beta$:
\begin{eqnarray}
G_{MN}^{\mathcal{M}}&=&G_{MN}^{(0)}+\beta\,G_{MN}^{(1)},\label{eq:G-expand}\\
\mathcal{H}&=&\mathcal{H}^{(0)}+\beta\,\mathcal{H}^{(1)}.\label{eq:H-expand}
\end{eqnarray}
Following the proposal of Caputa \textit{et al.} \cite{Caputa:2024sux}, the spread complexity of the boundary theory is encoded in the motion of a massive particle falling radially into the bulk. Within this correspondence, the particle starts from rest, which reflects the locally massive excited initial state of the dual quantum system excited by the local conformal operator. We impose the same requirement in the presence of higher-derivative (HD) corrections. To do so, we expand the radial velocity perturbatively to first order in the HD coupling and demand $\dot r(0)=0$. Since this condition must hold at every order of the expansion, it implies both $\dot r^{(0)}(0)=0$ and $\dot r^{(\beta)}(0)=0$. Using Eqs. \eqref{eq:G-expand} and \eqref{eq:rdot-general}, and following Ref. \cite{Fatemiabhari:2026goj}, the radial velocity of the infalling particle up to $\mathcal{O}(\beta)$ takes the form
{\footnotesize
\begin{eqnarray}\label{eq:rdot-beta-general}
\dot r&=&\frac{1}{\mathcal{H}^{(0)}}\sqrt{\frac{G_{tt}^{(0)}\left((\mathcal{H}^{(0)})^2-G_{tt}^{(0)}m^2\right)}{G_{rr}^{(0)}}}+\frac{\beta}{2\,(\mathcal{H}^{(0)})^2\left(G_{rr}^{(0)}\right)^2}\Bigg[\frac{(\mathcal{H}^{(0)})^3\left(G_{rr}^{(0)}G_{tt}^{(1)}-G_{rr}^{(1)}G_{tt}^{(0)}\right)}{\sqrt{\dfrac{G_{tt}^{(0)}\left((\mathcal{H}^{(0)})^2-G_{tt}^{(0)}m^2\right)}{G_{rr}^{(0)}}}}+\frac{\mathcal{H}^{(0)} G_{tt}^{(0)}m^2\left(G_{rr}^{(1)}G_{tt}^{(0)}-2G_{rr}^{(0)}G_{tt}^{(1)}\right)}{\sqrt{\dfrac{G_{tt}^{(0)}\left((\mathcal{H}^{(0)})^2-G_{tt}^{(0)}m^2\right)}{G_{rr}^{(0)}}}}\nonumber\\
&&+\frac{2\mathcal{H}^{(1)} G_{rr}^{(0)}\left(G_{tt}^{(0)}\right)^2m^2}{\sqrt{\dfrac{G_{tt}^{(0)}\left((\mathcal{H}^{(0)})^2-G_{tt}^{(0)}m^2\right)}{G_{rr}^{(0)}}}}\Bigg]+\mathcal{O}\left(\beta^2\right),
\end{eqnarray}
}
where we have defined
\begin{equation}\label{eq:B-expand}
\mathcal{B}=\frac{G_{rr}^{(0)}}{G_{tt}^{(0)}}+\frac{\beta\left(G_{rr}^{(1)}G_{tt}^{(0)}-G_{rr}^{(0)}G_{tt}^{(1)}\right)}{\left(G_{tt}^{(0)}\right)^2}.
\end{equation}
For the $\mathcal{M}$QGP geometry, substituting the metric components listed in Sec. \ref{Sec:metric}, the leading-order radial velocity becomes
\begin{equation}\label{eq:rdot0-bh}
\dot r^{(0)}=\frac{\big(r^4-r_h^4\big)\big(r^2+3r_h^2\big)\sqrt{\mathcal{F}(r)}}{2\sqrt{\pi}\,r^2\sqrt{g_sN}\,\sqrt{\mathcal{H}(r)}}\sqrt{1-\frac{r_*^2\big(r^4-r_h^4\big)\mathcal{F}(r)}{r^2\big(r_*^4-r_h^4\big)\mathcal{F}(r_*)}}\,,
\end{equation}
where\\
\begin{align}
\mathcal{F}(x)&=32\pi^2N\left[\,1-\frac{3g_sM^2}{4\pi N}\log x+\frac{3g_s^2M^2N_f}{32\pi^2N}\big(\log N-6+\log16\big)\log x-\frac{9g_s^2M^2N_f}{8\pi^2N}\log^2x\right],\label{eq:F-bh}\\[4pt]
\mathcal{G}(r)&=32\pi^2N\left[\,1+\frac{3g_sM^2}{4\pi N}\log r-\frac{3g_s^2M^2N_f}{32\pi^2N}\big(\log N-6+\log16\big)\log r+\frac{9g_s^2M^2N_f}{8\pi^2N}\log^2r\right],\label{eq:G-bh}\\[4pt]
\mathcal{H}(r)&=32\pi^2N\,\big(r^2+2r_h^2\big)\big(r^2+3r_h^2\big)\left[\,\frac{\mathcal{G}(r)}{32\pi^2N}-\frac{2\sqrt3\,g_sM^2}{N}\,\frac{r^2r_h^2\big(c_1+c_2\log r_h\big)}{\big(r^2+2r_h^2\big)\big(r^2+3r_h^2\big)}\right].\label{eq:Hcal-bh}
\end{align}
To fix the initial condition, we take the infalling particle to start from rest on a fixed surface $r=r_*$. We place this surface at the inner edge of the IR--UV interpolating region, so that the trajectory begins exactly where conformality is first broken. That is, we impose
\begin{equation}\label{eq:bc-bh}
\dot r\big(t=0,\,r=r_*\big)=0\,,\qquad r_*=\mathcal{R}_{D5-\overline{D5}}-\delta\,,\qquad\delta\to0^+.
\end{equation}
The reason for this choice, which plays the role of a UV cut-off, is as follows. In $\mathcal{M}$QGP, the region $r>\mathcal{R}_{D5-\overline{D5}}$ is conformal: there the numbers of $D5$- and $\overline{D5}$-branes are equal, so the effective number of fractional branes vanishes, $M_{\rm eff}=0$. The thin shell $\mathcal{R}_{D5-\overline{D5}}-\delta<r<\mathcal{R}_{D5-\overline{D5}}+\delta$, with $\delta\to0^+$, defines the IR--UV interpolating region, in which we treat the theory as nearly conformal. Releasing the particle at the inner edge of this shell ensures that its entire trajectory lies in the non-conformal region.

Alternatively, one could replace the sharp transition at $\mathcal{R}_{D5-\overline{D5}}$ by a smooth profile for the number of fractional branes,
\begin{equation}\label{eq:M-smooth-bh}
M(r)=M\big(1-f(r)\big)=\frac{M}{1+e^{\tilde\alpha\,(r-\mathcal{R}_{D5-\overline{D5}})}}\,,\qquad f(r)=\frac{e^{\tilde\alpha\,(r-\mathcal{R}_{D5-\overline{D5}})}}{1+e^{\tilde\alpha\,(r-\mathcal{R}_{D5-\overline{D5}})}}\,,\qquad\tilde\alpha\gg1,
\end{equation}
which interpolates between $M(r)\simeq M$ in the IR and $M(r)\simeq0$ in the UV. With such a profile, the particle could be released from the conformal UV region. Since the qualitative features of results will remain unchanged, we restrict ourselves to the simpler choice $r_*=\mathcal{R}_{D5-\overline{D5}}-\delta$, $\delta\to0^+$.

Since the Hamiltonian is conserved along the geodesic, we can fix its value by evaluating it at the initial point, via $\mathcal{H}^{(0)}=m\sqrt{G_{tt}^{(0)}(r_*)}$, which gives
\begin{equation}\label{eq:H0-bh}
\mathcal{H}^{(0)}=\frac{m\,\sqrt{r_{\ast}^4-r_h^4}\,\sqrt{\mathcal{F}(r_{\ast})}}{8\,\pi^{5/4}\,g_s^{1/4}N^{3/4}\,r_{\ast}}\,.
\end{equation}
Following the framework of Caputa et al. \cite{Caputa:2024sux} and the methodology of \cite{Fatemiabhari:2026goj}, as reviewed in Sec. \ref{sec:intro}, the time evolution of the holographic Krylov complexity is governed by the proper radial momentum of the probe, $\epsilon\,\dot{\mathcal{C}}_{\mathcal{K}}=\mathcal{P}_\rho$. Here $\rho$ is the proper radial coordinate, defined by $d\rho^2=\mathcal{A}(r)\mathcal{B}(r)\,dr^2$, so that $\dot\rho=\sqrt{\mathcal{A}(r)\mathcal{B}(r)}\,\dot r$ and
\begin{equation}\label{eq:Prho-Lag}
\mathcal{P}_\rho=\frac{\partial L}{\partial\dot\rho}=\frac{\partial L}{\partial\dot r}\,\frac{d\dot r}{d\dot\rho}=\frac{1}{\sqrt{\mathcal{A}(r)\mathcal{B}(r)}}\,\frac{\partial L}{\partial\dot r}\,.
\end{equation}
We fix the sign of $\mathcal{P}_\rho$ by taking it positive while the probe moves towards the IR and negative while it moves back towards $r_*$, so that $\epsilon\,\partial_t\mathcal{C}_{\mathcal K}=\mathcal{P}_\rho$ with $\epsilon>0$ gives $\mathcal{C}_{\mathcal K}\ge0$. Expressing $\partial L/\partial\dot r$ in terms of the conserved Hamiltonian $\mathcal{H}$, this gives
\begin{equation}\label{eq:Cdot-general}
\epsilon\,\dot{\mathcal{C}}_{\mathcal{K}}=\sqrt{\frac{\mathcal{H}^2-m^2\mathcal{A}(r)}{\mathcal{A}(r)}}\,.
\end{equation}
With the Hamiltonian given in eq\eqref{eq:H0-bh}, we can now evaluate the rate of change of the spread complexity using Eq. \eqref{eq:Cdot-general}. At $\mathcal{O}(\beta^0)$, this gives
\begin{equation}\label{eq:Cdot0-bh}
\frac{\epsilon\,\dot{\mathcal{C}}_{\mathcal{K}}^{(0)}}{m}=\sqrt{\frac{r^2\big(r_*^4-r_h^4\big)\,\mathcal{F}(r_*)}{r_*^2\big(r^4-r_h^4\big)\,\mathcal{F}(r)}-1}\,,
\end{equation}
where $\mathcal{F}$ is given in Eq. \eqref{eq:F-bh}. At leading order in $N$ (LON), and further take $r_*\gg r_h$, Eq. \eqref{eq:Cdot0-bh} simplifies to
\begin{equation}\label{eq:Cdot-LON-rstar-bh}
\frac{\epsilon\,\dot{\mathcal{C}}_{\mathcal{K}}^{(0)}}{m}\bigg|_{{\rm LON},\,{\rm near}~r_*}\simeq\sqrt{2-\frac{2r}{r_*}}\,.
\end{equation}
In this early time regime the radial equation of motion ~Eq\eqref{eq:rdot0-bh} at leading order in $N$ can also be integrated analytically, giving $r(t)\simeq r_*-r_*^3t^2/(8\pi g_sN)$. Substituting this into Eq. \eqref{eq:Cdot-LON-rstar-bh}, we find $\epsilon\,\dot{\mathcal{C}}_{\mathcal{K}}^{(0)}/m\simeq r_*\,t/(2\sqrt{\pi g_sN})$. Integrating once more with $\mathcal{C}_{\mathcal{K}}(0)=0$ then yields
\begin{equation}\label{eq:CK-LON-rstar-bh}
\mathcal{C}_{\mathcal{K}}^{(0)}\Big|_{{\rm LON},\,{\rm near}~r_*}\simeq\frac{m\,r_*\,t^2}{4\epsilon\sqrt{\pi g_sN}}\,.
\end{equation}
Thus, close to the starting point of the trajectory, the Krylov complexity grows quadratically in time. Being an even function of $t$, it agrees with the behaviour found in Ref. \cite{Fatemiabhari:2026goj}.

We now turn to the near-horizon regime. At leading order in $N$ (LON), the $M$- and $N_f$-dependent corrections are subleading, and we drop them for now, which we restore in the later subsection analytically as next-to-leading order in $N$ (NLON) corrections capturing the non-conformal contribution. At LON, the growth rate of the complexity is set by the proper radial momentum,
\begin{equation}\label{eq:Cdot-LON-NH-bh}
\epsilon\,\dot{\mathcal{C}}_{\mathcal{K}}=\frac{m}{2}\sqrt{\frac{r_*^4-r_h^4}{r_h\,r_*^2\,(r-r_h)}}\,.
\end{equation}
Similarly, the late time behaviour of the trajectory at LON, turns out to be $(r-r_h)\sim e^{-\frac{4r_h\,t}{\sqrt{3\pi}\sqrt{g_s}\sqrt{N}}}$. Using the temperature obtained from the leading-order metric, $T=r_h/\big(\sqrt3\,\pi^{3/2}\sqrt{g_sN}\big)$ \cite{Gopal-Tc-Vorticity}, one obtains the universal infall law $r-r_h\propto e^{-4\pi T\,t}$ of Ref. \cite{Fan:2024iop} (proportionality constant is scaled out). As a result, the proper radial momentum grows as $|P_\rho|\propto e^{2\pi T\,t}$. Integrating Eq. \eqref{eq:Cdot-LON-NH-bh} with $\mathcal{C}_{\mathcal{K}}(0)=0$, we obtain
\begin{equation}\label{eq:CK-LON-NH-bh}
\mathcal{C}_{\mathcal{K}}(t)\simeq\frac{\mathcal{A}}{2\pi T\,\epsilon}\left(e^{2\pi T\,t}-1\right),\qquad\mathcal{A}=m\sqrt{\frac{r_*^4-r_h^4}{4\,r_h\,r_*^2\,(r_*-r_h)}}\,,
\end{equation}
which agrees with the growth $\mathcal{C}_{\mathcal{K}}(t)\propto e^{2\pi T\,t}$ found in Ref. \cite{Fan:2024iop}. The two results differ only in the normalisation $\epsilon$ of the complexity--momentum relation, which we take from Caputa \textit{et al.} \cite{Caputa:2024sux}.

Eq. \eqref{eq:CK-LON-NH-bh} also tells us about the Lanczos coefficients. In the continuum limit, $\dot{\mathcal{C}}_{\mathcal{K}}=2b(\mathcal{C}_{\mathcal{K}})$, so the exponential growth implies asymptotically linear coefficients, $b_n\simeq\alpha n$ with $\alpha=\pi T$. The Krylov exponent $\lambda_K=2\alpha=2\pi T$ therefore saturates the chaos bound \cite{Maldacena:2015waa, Parker:2018yvk}, as expected for a fast scrambler. Notably, this exponent does not depend on the probe mass, on $r_*$, on the non-conformal data $(M,N_f)$, or on the higher-derivative corrections. Hence, it provides a top-down realisation of the universality argued in Ref. \cite{Fan:2024iop}.

The early-time result admits a similar comparison. At leading order in $N$ and for $r_h\ll r_*$, the Hamiltonian reduces to $\mathcal{H}\simeq m\,r_*/L$ with $L=(4\pi g_sN)^{1/4}$. Eq. \eqref{eq:CK-LON-rstar-bh} can then be written as
\begin{equation}\label{eq:CK-t2-bh}
\mathcal{C}_{\mathcal{K}}(t)\simeq\frac{\mathcal{H}}{2\epsilon L}\,t^2,
\end{equation}
which has the same form as the AdS result $K=Et^2/(2\ell_{\rm AdS})$ of Ref. \cite{Fan:2024iop}, under the identification $E\to\mathcal{H}$ and $\ell_{\rm AdS}\to L$.

To summarise, both the early-time and late-time behaviour obtained above match the universal features of Krylov complexity identified by Fan \cite{Fan:2024iop} for asymptotically AdS black holes. This serves as a consistency check of our calculation, now carried out in a top-down, non-conformal background with flavour and $\mathcal{O}(R^4)$ corrections.

\subsection{$\mathcal{O}(\beta)-corrections$ in deconfined region(i.e, $T>T_c$)}\label{sec:deconf-beta}

As for Eq. \eqref{eq:H0-bh}, we fix the Hamiltonian at $\mathcal{O}(\beta)$ by requiring that the $\mathcal{O}(\beta)$ correction to the radial velocity of the infalling particle vanish at the starting point $r_*$. This gives
\begin{equation}\label{eq:H1-bh}
\mathcal{H}^{(1)}=\frac{27\,b^{10}\big(1+9b^2\big)^4\,m\,M\big(6a^2+r_h^2\big)\big(r_*-2r_h\big)\sqrt{r_*^4-r_h^4}\,\log^3r_h\,\Sigma}{\big(3b^2-1\big)^5\big(1+6b^2\big)^4\,(\pi g_s)^{1/4}\,NN_f\,(\log N)^4\,r_h^4\big(9a^2+r_h^2\big)\,\alpha_{\theta_2}^3\,\sqrt{\mathcal{F}(r_*)}}\,.
\end{equation}
with, $\Sigma=\Big(19683\sqrt6\,\alpha_{\theta_1}^6+6642\,\alpha_{\theta_1}^3\alpha_{\theta_2}^2-40\sqrt6\,\alpha_{\theta_2}^4\Big)$. 
Since $\mathcal{F}(r_*)\simeq32\pi^2N$ at large $N$, Eq. \eqref{eq:H1-bh} scales as $\mathcal{H}^{(1)}\sim N^{-3/2}(\log N)^{-4}$, so the higher-derivative correction to the Hamiltonian is suppressed at large $N$. Substituting Eq. \eqref{eq:H1-bh} into the $\mathcal{O}(\beta)$ part of Eq. \eqref{eq:rdot-beta-general}, we obtain the higher-derivative correction to the radial velocity of the infalling massive particle,
\begin{equation}\label{eq:rdot-beta-bh}
\dot r^{(\beta)}=-\,\frac{\beta\,\big(C_{zz}^{\rm bh}-2C_{\theta_1z}^{\rm bh}+2C_{\theta_1x}^{\rm bh}\big)\big(r^4-r_h^4\big)\sqrt{r^2+9b^2r_h^2}\,\sqrt{\big(r_*^2-r^2\big)\big(r_h^4+r^2r_*^2\big)}}{4\sqrt{\pi g_sN}\,r^3\sqrt{r^2+6b^2r_h^2}\,\sqrt{r_*^4-r_h^4}}\,.
\end{equation}
As required, $\dot r^{(\beta)}$ vanishes at $r=r_*$, and, like $\dot r^{(0)}$, it vanishes as $\sqrt{r-r_h}$.

In the $\mathcal{M}$-QGP setup with the $C_3=0$ truncation, it was shown in \cite{OR4} that
\begin{equation}\label{eq:Cth1x-bh}
\big|C_{\theta_1x}^{\rm bh}\big|\ll1,
\end{equation}
and
\begin{equation}\label{eq:Czz-Cth1z-bh}
-C_{zz}^{\rm bh}+2C_{\theta_1z}^{\rm bh}\approx0.
\end{equation}
The combination $C_{zz}^{\rm bh}-2C_{\theta_1z}^{\rm bh}+2C_{\theta_1x}^{\rm bh}$ appearing in \eqref{eq:rdot-beta-bh} is therefore negligible, so $\dot r^{(\beta)}\simeq0$: the radial velocity of the infalling massive particle receives no higher-derivative correction at $\mathcal{O}(\beta)$.

Using, the radial trajectory follows from
\begin{equation}\label{eq:t-of-r-bh}
t(r)=\int_{r_*}^{r}\frac{dr'}{\dot r^{(0)}(r')+\dot r^{(\beta)}(r')},
\end{equation}
Inverting $t(r)$ gives the trajectory $r(t)$, along this trajectory, the Krylov complexity follows by integrating the proper radial momentum given in Eq. \eqref{eq:Cdot-general}. However, the integrand $1/\dot r^{(0)}$ is sufficiently complicated that $t(r)$, and hence $r(t)$, cannot be obtained in closed form. We therefore evaluate the integral numerically to determine $r(t)$ and, from it, $\mathcal{C}_{\mathcal{K}}(t)$.

The conserved Hamiltonian is $\mathcal H=\mathcal H^{(0)}+\beta\mathcal H^{(1)}$, with $\mathcal H^{(0)}$ and $\mathcal H^{(1)}$ given in Eqs.~\eqref{eq:H0-bh} and \eqref{eq:H1-bh}, and similarly $\mathcal A=\mathcal A^{(0)}+\beta\mathcal A^{(1)}$, with $\mathcal A^{(0)}=-G^{(0)}_{tt}$ and $\mathcal A^{(1)}=-G^{(1)}_{tt}$. Expanding \eqref{eq:Cdot-general} to first order in $\beta$ gives $\dot{\mathcal C}_{\mathcal K}=\dot{\mathcal C}_{\mathcal K}^{(0)}+\dot{\mathcal C}_{\mathcal K}^{(\beta)}$, where $\dot{\mathcal C}_{\mathcal K}^{(0)}$ is given in \eqref{eq:Cdot0-bh} and the $\mathcal O(\beta)$ correction in the backreacted $\mathcal M$-QGP background is
\begin{equation}
\label{eq:Cdot-beta-bh}
\epsilon\,\dot{\mathcal C}_{\mathcal K}^{(\beta)}=
\frac{27\,b^{10}(1+9b^2)^4\,m\,M\,\beta\,(6a^2+r_h^2)\,\log^3 r_h\;\Sigma}
{4\pi\,(3b^2-1)^5(1+6b^2)^4\,N^{5/4}N_f(\log N)^4\,r_h^4\,(9a^2+r_h^2)\,\alpha_{\theta_2}^3}\;
\frac{r^2\,(r+r_{\ast}-2r_h)\sqrt{r_{\ast}^2-r^2}\,\bigl(r_{\ast}^4-r_h^4\bigr)}
{r_{\ast}\,(r+r_{\ast})\sqrt{\bigl(r^4-r_h^4\bigr)\bigl(r_h^4+r^2r_{\ast}^2\bigr)}}\,,
\end{equation}


Using the near-horizon trajectory obtained earlier, $r-r_h\approx (r_{\ast}-r_{h})\, e^{-\frac{4r_h t}{\sqrt{3\pi g_sN}}}=(r_{\ast}-r_{h})\,e^{-4\pi T t}\;\longrightarrow\;(r_{\ast}-r_{h})\,e^{-4\pi T\,t}\,$. Inserting this trajectory into the near-horizon limit of Eq.~\eqref{eq:Cdot-beta-bh}, we obtain
\begin{equation}
\epsilon\,\dot{\mathcal C}^{(\beta)}_{\mathcal K}
= \beta\,
\frac{27\, b^{10}\,\bigl(1+9b^2\bigr)^4\, m\, M\,
\Sigma\,
\bigl(6a^2+r_h^2\bigr)\,
\bigl(r_{\ast}-r_h\bigr)^{3/2}\sqrt{r_{\ast}^4-r_h^4}\;\bigl(\log r_h\bigr)^3}
{8\pi\,\bigl(3b^2-1\bigr)^5\bigl(1+6b^2\bigr)^4(\log N)^4\,N^{5/4}N_f\,
\bigl(9a^2+r_h^2\bigr)\,
r_h^{9/2}\,r_{\ast}\,\alpha_{\theta_2}^3}\;
e^{2\pi T\,t}\,
\label{eq:Cdot-beta-NH-bh}
\end{equation}

Considering the full treatment up to $\mathcal{O}(\beta)$ via expanding Eq(\ref{eq:Cdot0-bh}) up to NLO provides the non-conformal contribution, and using Eq.(\ref{eq:Cdot-beta-NH-bh}), the total rate of change of spread complexity dubbed as proper radial momentum of the infalling particle in the IR turned out to be of the form

\begin{equation}
\frac{\epsilon\,\dot{\mathcal C}_{\mathcal K}}{m}
= \frac12\sqrt{\frac{r_{\ast}^4-r_h^4}{r_h\,r_{\ast}^2 (r_{\ast}-r_h)}}\;
\Bigl(1+\eta_M+\beta\,\tilde{\delta}\Bigr)\,e^{2\pi T\,t}\,,
\label{eq:Cdot-NH-full-bh}
\end{equation}
where the leading non-conformal correction, sourced by $M\neq0$, and the higher-derivative correction are
\begin{align}
\eta_M &= \frac{3\,g_sM^2}{64\pi^2N}\,\log\!\Bigl(\frac{r_h}{r_{\ast}}\Bigr)
\Bigl[8\pi+g_sN_f\bigl(6-\log N-\log 16+12\log r_h+12\log r_{\ast}\bigr)\Bigr],
\label{eq:etaM-bh}\\[4pt]
\tilde{\delta} &= \frac{27\, b^{10}\bigl(1+9b^2\bigr)^4 M\,
\Sigma\,\,
\bigl(6a^2+r_h^2\bigr)\,
\bigl(r_{\ast}-r_h\bigr)^{2}\bigl(\log r_h\bigr)^3}
{4\pi\,\bigl(3b^2-1\bigr)^5\bigl(1+6b^2\bigr)^4(\log N)^4\,N^{5/4}N_f\,
\bigl(9a^2+r_h^2\bigr)\,
r_h^{4}\,\alpha_{\theta_2}^3}\,,
\label{eq:delta-bh}
\end{align}
with
\begin{equation}
T=\frac{r_h}{\sqrt3\,\pi^{3/2}\sqrt{g_sN}},
\end{equation}
Integrating Eq.~\eqref{eq:Cdot-NH-full-bh} with $\mathcal C_{\mathcal K}(0)=0$ gives
\begin{equation}
\mathcal C_{\mathcal K}(t)\simeq
\frac{m}{4\pi T\,\epsilon}
\sqrt{\frac{r_{\ast}^4-r_h^4}{r_h\,r_{\ast}^2(r_{\ast}-r_h)}}\;
\Bigl(1+\eta_M+\beta\,\tilde{\delta}\Bigr)
\Bigl(e^{2\pi T\,t}-1\Bigr)\,.
\label{eq:CK-NH-full-bh}
\end{equation}
Since the temperature receives no higher-derivative (HD) corrections, the exponential factor governing the near-horizon scrambling behaviour remains unaffected by such corrections. Consequently, the HD contributions to the rate of change of Krylov complexity, and hence to the Krylov complexity itself, do not arise from the exponential factor. Instead, they originate entirely from the non-conformal effects associated with the Seiberg-like duality cascade, which drives the RG flow from the UV to the IR. In particular, setting $M=0$ eliminates the Seiberg-like duality cascade, and the system reduces to the Klebanov--Witten model. In this limit, the corresponding non-conformal contributions vanish, and therefore no HD corrections to the Krylov complexity survive.

The sign of the higher-derivative contribution in Eq. \eqref{eq:delta-bh}, on the other hand, is determined by the factor $1/(3b^2-1)$. In particular, we have $(\log r_h)^3<0$. Furthermore, taking $b=\frac{1}{\sqrt3}+\varepsilon$, where $\varepsilon=\frac{c_1-c_2\kappa_{r_h}N^{1/3}}{N},$and $\kappa_{r_h}=\Big[3(6\pi)^{1/3}(g_sN_f)^{2/3}(g_sM^2)^{1/3}\Big]^{-1}$, we find that $\varepsilon<0$ for the values of $(c_1,c_2)$ adopted in \cite{Kushwah:2024ngr}. Consequently, $3b^2-1<0$, so that $\frac{1}{(3b^2-1)^5}<0$. Combining this with $(\log r_h)^3<0$, and noting that all the remaining factors are positive for $\alpha_{\theta_1},\alpha_{\theta_2}=\mathcal{O}(1)>0$, we obtain $\tilde\delta>0$. Therefore, unlike the non-conformal contribution, the higher-derivative correction enhances the Krylov complexity.

\subsection{Numerical Computations:}\label{sec:deconf-num}

To determine the trajectory of the infalling massive particle, we impose the boundary condition that it starts from rest at $r_*=\mathcal{R}_{D5-\overline{D5}}-\delta$, with $\delta\to0^+$, and then falls freely. This point lies at the inner edge of the IR-UV interpolating region, just inside the radius $\mathcal{R}_{D5-\overline{D5}}$ beyond which $M=N_f=0$ and the $\mathcal{M}$-QGP background becomes conformal. Since the particle moves inward from $r_*$, its entire trajectory lies in the non-conformal region, where we take $M=3$ and $N_f=3$, as in Table \ref{tab:values}. For the numerical value of $\varepsilon$ we follow \cite{Kushwah:2024ngr} and take $\varepsilon=\big(c_1-c_2\,\kappa_{r_h}N^{1/3}\big)/N$, with the lattice-compatible values $c_1=-109$ and $c_2=-10$ extracted from Fig. 2 of \cite{Kushwah:2024ngr}. Here $\kappa_{r_h}=\Big[3(6\pi)^{1/3}(g_sN_f)^{2/3}(g_sM^2)^{1/3}\Big]^{-1}$, for which we use the approximate value $\kappa_{r_h}\simeq0.3$.

\begin{figure}[h]
\centering
\begin{subfigure}[t]{0.48\textwidth}
\centering
\includegraphics[width=\textwidth]{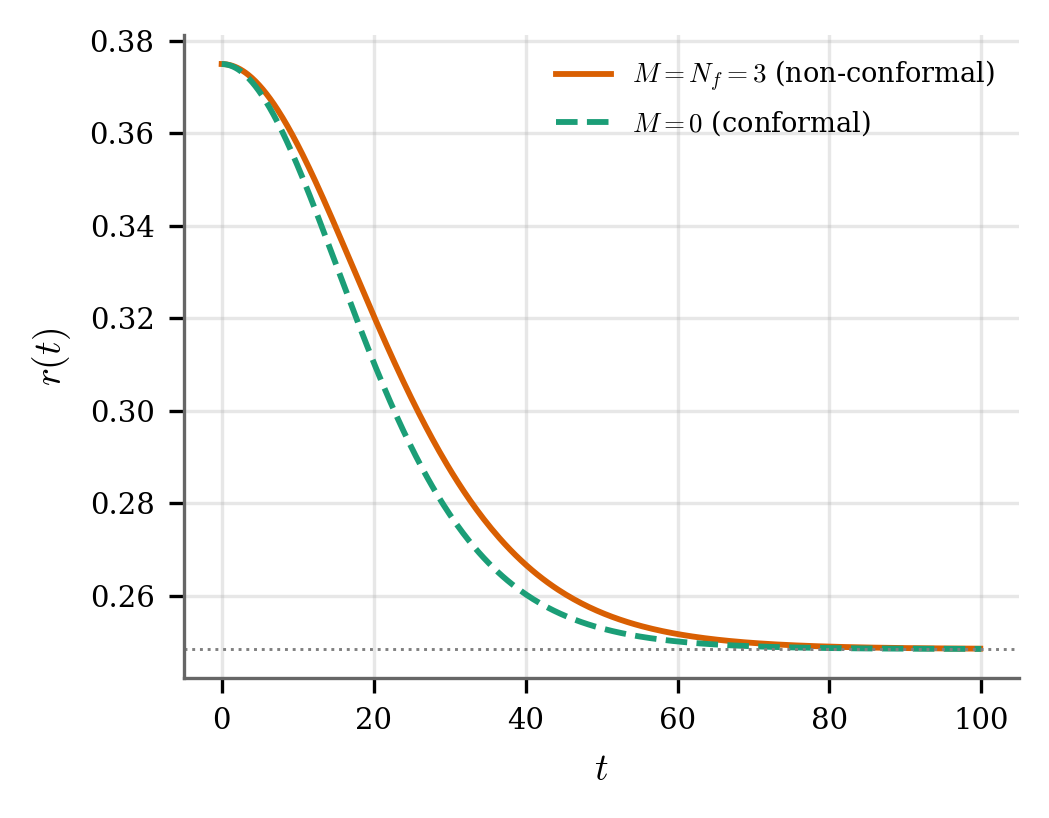}
\caption{Radial position $r(t)$ of a massive probe released from rest at $r_*=0.375$ in the black-hole background ($T>T_c$), with $r_h=0.2485$ (dotted line), $g_s=0.1$, $N=100$, $m=1$, $c_1=-109$ and $c_2=-10$. Dashed (green): the conformal case $M=0$, which is independent of $N_f$ because every non-conformal correction is proportional to $M^2$. Solid (orange): the non-conformal case $M=N_f=3$. The probe approaches the horizon only asymptotically; there is no turning point. The duality cascade slows the infall.}
\label{fig:1a}
\end{subfigure}\hfill
\begin{subfigure}[t]{0.48\textwidth}
\centering
\includegraphics[width=\textwidth]{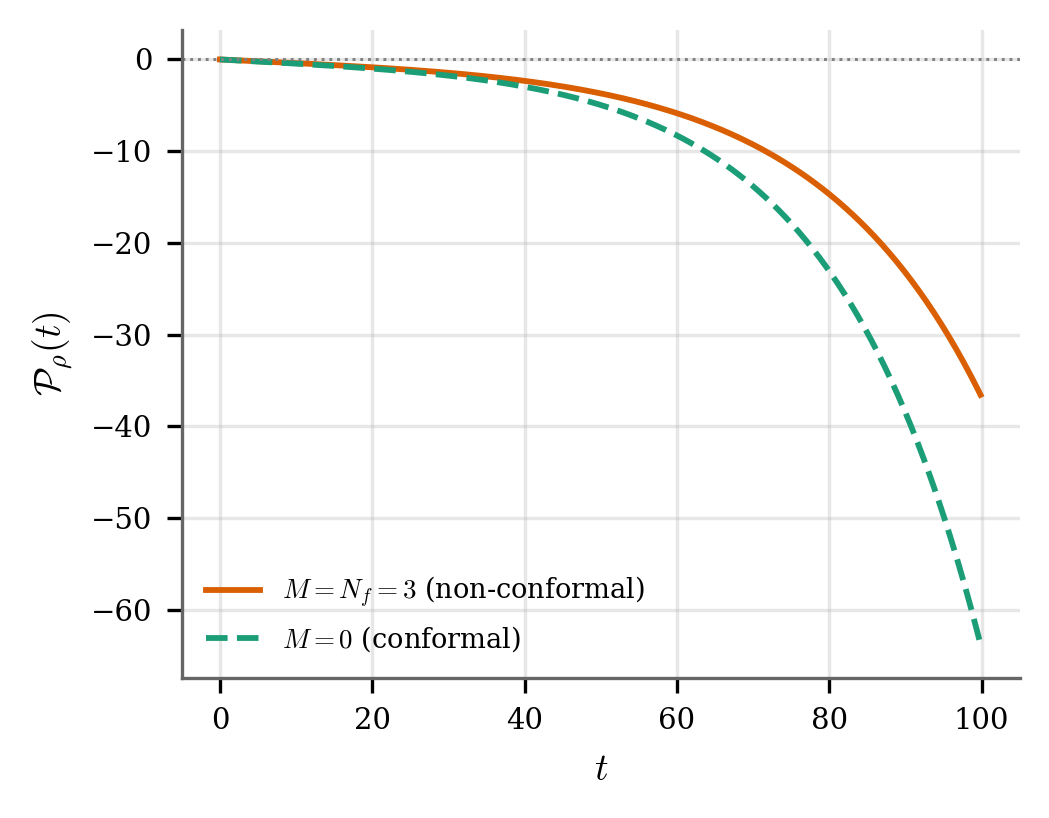}
\caption{Proper radial momentum of the probe in the black-hole background, displayed as $\mathcal{P}^{\rm out}_r=-\mathcal{P}_\rho$, for the parameters of Fig.~\ref{fig:1a}. It vanishes at the release point, is negative throughout the infall, and grows in magnitude without bound as the probe approaches the horizon. Its magnitude is smaller for $M=N_f=3$ (solid) than for $M=0$ (dashed).}
\label{fig:1b}
\end{subfigure}
\caption{Radial profile and proper radial momentum of the massive probe along the infalling geodesic in the black-hole background. Parameters: $g_s=0.1$, $N=100$, $N_f=3$, $M=3$, $m=1$, $c_1=-109$, and $c_2=-10$ from \cite{Kushwah:2024ngr}.}
\label{fig:1}
\end{figure}

In the deconfined phase, space ends at the black-hole horizon $r_h$, which has important consequences for the semiclassical motion of the particle: unlike the smooth tip of the confining geometry, the horizon cannot reflect the particle back towards the UV. Since the radial velocity receives no correction at $\mathcal{O}(\beta)$, Eq. \eqref{eq:rdot-beta-bh}, the trajectory is determined by $\dot r^{(0)}$ alone. We integrate it numerically from $r_*$ towards $r_h$, subject to the aforementioned boundary conditions, which gives the trajectory shown in Fig. \ref{fig:1a}.

\begin{figure}[t]
\centering
\begin{subfigure}[t]{0.48\textwidth}
\centering
\includegraphics[width=\textwidth]{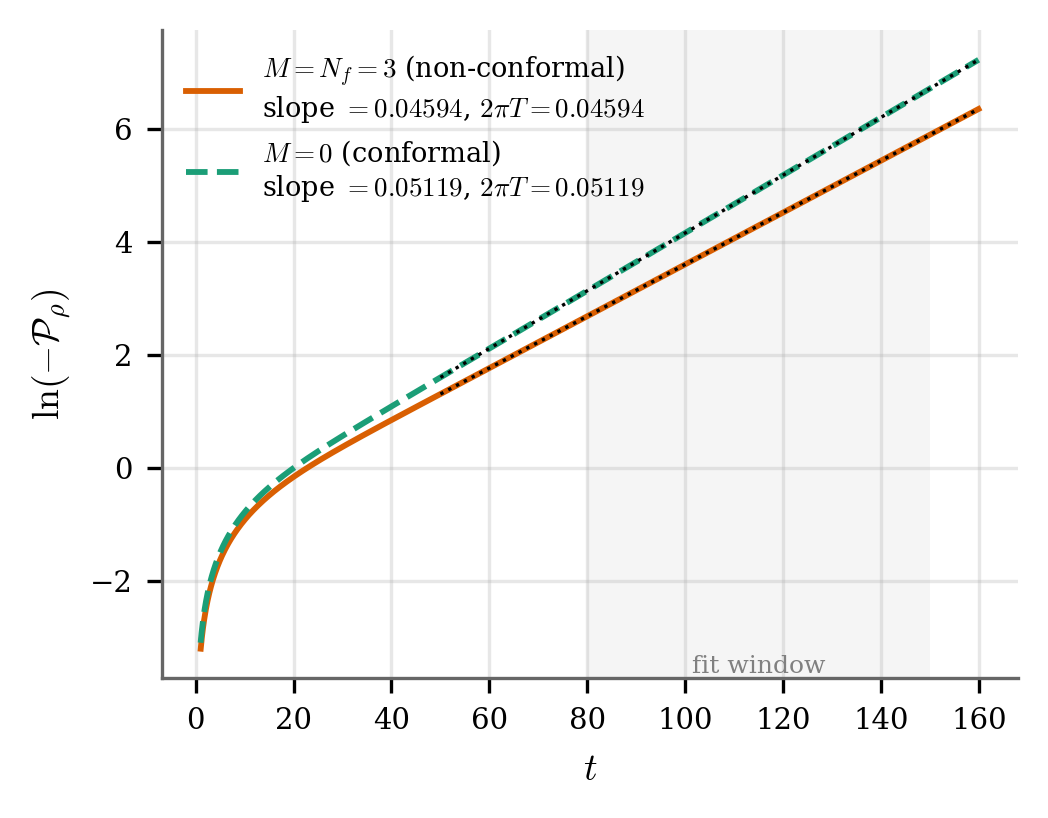}
\caption{Late-time growth rate in the black-hole background: $\ln\mathcal{P}_\rho=\ln\bigl(-\mathcal{P}^{\rm out}_r\bigr)$ against $t$. The dotted lines are linear fits over the shaded window $80<t<150$. The fitted slopes, $0.05119$ for $M=0$ and $0.04594$ for $M=N_f=3$, agree with $2\pi T$ computed from the surface gravity of each case respectively. This confirms $\epsilon\,\dot{\mathcal{C}}_{\mathcal{K}}\propto e^{2\pi T\,t}$, i.e. a Krylov exponent $\lambda_K=2\pi T$.}
\label{fig:2a}
\end{subfigure}\hfill
\begin{subfigure}[t]{0.48\textwidth}
\centering
\includegraphics[width=\textwidth]{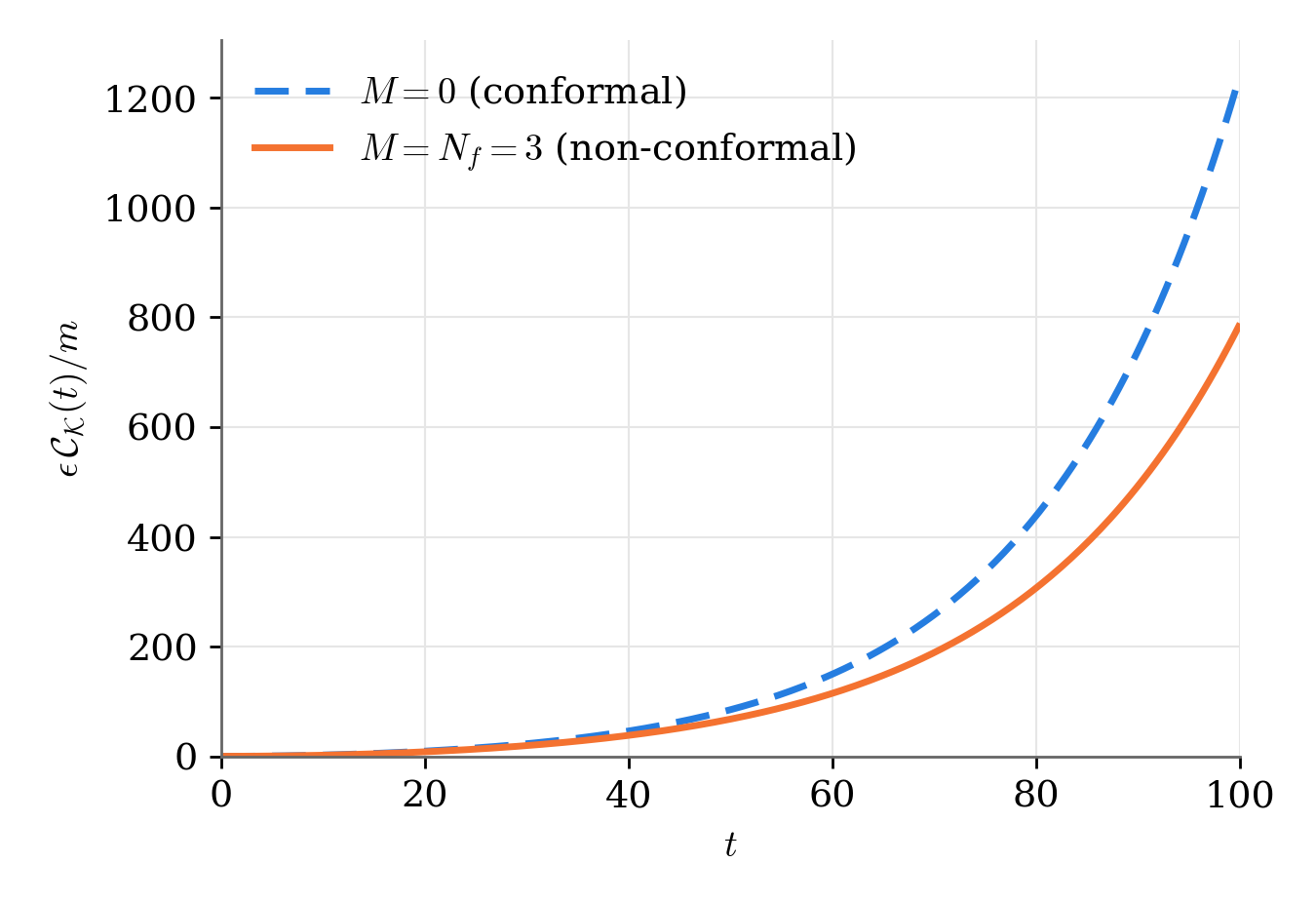}
\caption{Krylov complexity $\epsilon\,\mathcal{C}_{\mathcal{K}}(t)$, obtained from $\epsilon\,\dot{\mathcal{C}}_{\mathcal{K}}=\mathcal{P}_\rho$, in the black-hole background. In both cases the complexity grows as $t^2$ at early times and exponentially at late times, with no saturation. The non-conformal case $M=N_f=3$ (solid) lies below the conformal case $M=0$ (dashed): the duality cascade lowers the complexity.}
\label{fig:2b}
\end{subfigure}
\caption{Late-time growth rate and Krylov complexity of the massive probe in the black-hole background, for the parameters of Fig.~\ref{fig:1}.}
\label{fig:2}
\end{figure}

Using the numerically determined trajectory $r(t)$, we evaluate the proper radial momentum of the infalling massive particle by employing Eqs. \eqref{eq:Prho-Lag} and \eqref{eq:Cdot-general}. The conserved Hamiltonian $\mathcal{H}=\mathcal{H}^{(0)}+\beta\,\mathcal{H}^{(1)}$, given in Eqs.~\eqref{eq:H0-bh} and \eqref{eq:H1-bh}, is fixed by the condition $\dot r(t=0)=0$ at $r=r_*$ discussed above. The resulting time evolution of the proper radial momentum is presented in Fig. \ref{fig:1b}. In Figs.~\ref{fig:1b}, \ref{fig:2a} and \ref{fig:3b} the radial momentum is displayed with the outward orientation, $\mathcal{P}^{\rm out}_r\equiv-\mathcal{P}_\rho$, so that the infalling branch appears negative and the outgoing branch positive. This is a display convention only: the complexity is always obtained from $\epsilon\,\partial_t\mathcal{C}_{\mathcal K}=\mathcal{P}_\rho$, and $\mathcal{C}_{\mathcal K}\ge0$ throughout.

Having obtained the radial momentum along the infalling trajectory, we can further determine the Krylov state complexity by numerically integrating its rate of change along the same free-fall trajectory obtained in fig(\ref{fig:1a}). The resulting evolution of the complexity is shown in Fig. \ref{fig:2b}.

\section{Krylov-Complexity for thermal/hadronic background}\label{sec:confined}

In this section we follow the procedure of the previous section, based on \cite{Fatemiabhari:2026goj}, to evaluate the Krylov state complexity of $\mathcal{M}$-QCD in the confined (hadronic) phase.

As in the deconfined phase, we impose the boundary condition that the infalling particle starts from rest at $t=0$, at $r=r_*=\mathcal{R}_{D5-\overline{D5}}-\delta$ with $\delta\to0^+$, i.e. at the inner edge of the IR-UV interpolating region. Since the particle moves inward from $r_*$, its entire trajectory lies in the non-conformal region, where we again take $M=N_f=3$. Imposing $\dot r^{(0)}(t=0)=0$ at $r=r_*$ given $\mathcal{H}^{(0)}=m\sqrt{G_{tt}(r_*)}$, resultingly conserved Hamiltonian at $\mathcal{O}(\beta^0)$ is
\begin{equation}\label{eq:H0-th}
\mathcal{H}_{\rm th}^{(0)}=\frac{m\,r_*\sqrt{\mathcal{F}_{\rm th}(r_*)}}{8\,\pi^{5/4}g_s^{1/4}N^{3/4}}\,,
\end{equation}
where $\mathcal{F}_{\rm th}$ is given in \eqref{eq:F-th} below. Using the general expression \eqref{eq:rdot-beta-general} for $\dot r(t)$ with this Hamiltonian, the radial velocity of the infalling particle in the confined phase is
\begin{equation}\label{eq:rdot0-th}
\dot r_{\rm th}^{(0)}=\frac{\big(r^2+3r_0^2\big)\sqrt{r^4-r_0^4}}{2\sqrt{\pi g_sN}\,r_*\sqrt{\mathcal{F}_{\rm th}(r_*)}}\sqrt{\frac{\mathcal{F}_{\rm th}(r)\big[r_*^2\,\mathcal{F}_{\rm th}(r_*)-r^2\,\mathcal{F}_{\rm th}(r)\big]}{\tilde{\mathcal{A}}_{\rm th}(r)}}\,,
\end{equation}
with
\begin{align}
\mathcal{F}_{\rm th}(r)&=32\pi^2N\left[\,1+\frac{3g_s^2M^2N_f}{32\pi^2N}\log N\,\log r-\frac{9g_s^2M^2N_f}{8\pi^2N}\log^2r\right],\label{eq:F-th}\\[4pt]
\mathcal{G}_{\rm th}(r)&=32\pi^2N\left[\,1-\frac{3g_s^2M^2N_f}{32\pi^2N}\log N\,\log r+\frac{9g_s^2M^2N_f}{8\pi^2N}\log^2r\right],\label{eq:G-th}\\[4pt]
\tilde{\mathcal{A}}_{\rm th}(r)&=32\pi^2N\big(r^2+2r_0^2\big)\big(r^2+3r_0^2\big)\left[\,\frac{\mathcal{G}_{\rm th}(r)}{32\pi^2N}-\frac{2g_sM^2}{N}\,\frac{r^2r_0^2\big(c_1+c_2\log r_0\big)}{\big(r^2+2r_0^2\big)\big(r^2+3r_0^2\big)}\right].\label{eq:A-th}
\end{align}
Here $r_0$ is the IR end of the space point dubbed as IR cut-off in the confined geometry. Unlike the horizon $r_h$ of the deconfined phase, $r_0$ is a smooth point, the tip of the $(r,x_3)$ cigar. From \eqref{eq:rdot0-th}, $\dot r_{\rm th}^{(0)}\propto\sqrt{r-r_0}$ near $r_0$, so the particle reaches it in finite time and is reflected back. This gives the periodic motion analysed in appendix \ref{app:periodic} and shown explicitly in the trajectory plot in fig(\ref{fig:3a}).

The proper radial coordinate in the confined phase is defined by $d\rho^2=G_{rr}^{\rm th}(r)\,dr^2$, which gives the proper radial momentum entering the complexity--momentum relation of Caputa \textit{et al.} \cite{Caputa:2024sux}. Using \eqref{eq:rdot0-th} together with $\mathcal{H}_{\rm th}^{(0)}$, the rate of change of the Krylov complexity in the confined phase at $\mathcal{O}(\beta^0)$ is
\begin{equation}\label{eq:Cdot0-th}
\epsilon\,\dot{\mathcal{C}}_{\mathcal{K},\,\rm th}^{(0)}=m\sqrt{\frac{r_*^2\,\mathcal{F}_{\rm th}(r_*)}{r^2\,\mathcal{F}_{\rm th}(r)}-1}\,.
\end{equation}

\subsubsection*{Near-tip behaviour in the confined phase}

We now analyse the complexity rate \eqref{eq:Cdot0-th} close to the IR cut-off $r_0$. It is convenient to separate the $N$-independent flavour piece of \eqref{eq:F-th},
\begin{equation}\label{eq:F-kappa-th}
\mathcal{F}_{\rm th}(r)=32\pi^2N\left[1+\frac{\kappa_{\rm th}(r)}{32\pi^2N}\right],\qquad\kappa_{\rm th}(r)=3g_s^2M^2N_f\left(\log N\,\log r-12\log^2r\right),
\end{equation}
so that $\kappa_{\rm th}/(32\pi^2N)=\mathcal{O}\big(g_s^2M^2N_f/N\big)$ is small. Keeping terms up to NLO in $N$, the argument of the square root in \eqref{eq:Cdot0-th} becomes
\begin{equation}\label{eq:ratio-expand-th}
\frac{r_*^2\,\mathcal{F}_{\rm th}(r_*)}{r^2\,\mathcal{F}_{\rm th}(r)}-1\simeq\frac{r_*^2-r^2}{r^2}+\frac{r_*^2\big(\kappa_{\rm th}(r_*)-\kappa_{\rm th}(r)\big)}{32\pi^2N\,r^2}\,.
\end{equation}
Taking the square root and expanding,
\begin{equation}\label{eq:Cdot-expand-th}
\frac{\epsilon\,\dot{\mathcal{C}}_{\mathcal{K},\rm th}^{(0)}}{m}\simeq\sqrt{\frac{r_*^2}{r^2}-1}\;\left[1+\frac{r_*^2\big(\kappa_{\rm th}(r_*)-\kappa_{\rm th}(r)\big)}{64\pi^2N\,(r_*^2-r^2)}\right].
\end{equation}
where the flavor contribution turns out to be of the following form:
\begin{equation}\label{eq:kappa-diff-th}
\kappa_{\rm th}(r_*)-\kappa_{\rm th}(r)=3g_s^2M^2N_f\,\log\frac{r_*}{r}\left(\log N-12\log r-12\log r_*\right),
\end{equation}
which gives
\begin{equation}\label{eq:Cdot-flavour-th}
\frac{\epsilon\,\dot{\mathcal{C}}_{\mathcal{K},\rm th}^{(0)}}{m}\simeq\sqrt{\frac{r_*^2}{r^2}-1}\;\left[1+\frac{3g_s^2M^2N_f}{64\pi^2N}\,\frac{r_*^2}{r_*^2-r^2}\,\log\frac{r_*}{r}\left(\log N-12\log r-12\log r_*\right)\right],
\end{equation}
Considering the radial velocity of the infalling massive probe up to LON, which makes, $\mathcal{F}_{\rm th}\to32\pi^2N$ and $\tilde{\mathcal{A}}_{\rm th}(r)\to32\pi^2N\left(r^2+2r_0^2\right)\left(r^2+3r_0^2\right)$, and \eqref{eq:rdot0-th} reduces to
\begin{equation}\label{eq:rdot-LON-th}
\dot r_{\rm th}^{(0)}\simeq\frac{\left(r^2+3r_0^2\right)\sqrt{r^4-r_0^4}}{2\sqrt{\pi g_sN}\,r_*}\sqrt{\frac{r_*^2-r^2}{(r^2+2r_0^2)\,(r^2+3r_0^2)}}\,.
\end{equation}
Writing $r=r_0+x$ with $x\ll r_0$,
\begin{equation}\label{eq:near-tip-limits-th}
r^2+3r_0^2\to4r_0^2\,,\qquad\sqrt{r^4-r_0^4}\simeq2r_0^{3/2}\sqrt{x}\,,\qquad\sqrt{\frac{r_*^2-r^2}{(r^2+2r_0^2)\,(r^2+3r_0^2)}}\to\frac{\sqrt{r_*^2-r_0^2}}{2\sqrt3\,r_0^2}\,,
\end{equation}
with this approximation, we obtain the radial velocity of the massive probe up to LON as:
\begin{equation}\label{eq:rdot-near-tip-th}
\big|\dot r_{\rm th}^{(0)}\big|\simeq k\sqrt{r-r_0}\,,\qquad k=\frac{2r_0^{3/2}\sqrt{r_*^2-r_0^2}}{\sqrt{3\pi g_sN}\,r_*}\,.
\end{equation}
Integrating $dt=dr/\big(k\sqrt{r-r_0}\big)$ and measuring time from the instant at which the particle reaches the tip, $\tau\equiv t-t_{1/2}$, gives $|\tau|=2\sqrt{r-r_0}/k$. Inverting this, we obtain the radial profile of massive probe at the leading order contribution as:
\begin{equation}\label{eq:r-tau-th}
r(\tau)-r_0=\frac{k^2}{4}\,\tau^2=\frac{r_0^3\left(r_*^2-r_0^2\right)}{3\pi g_sN\,r_*^2}\,\tau^2\,.
\end{equation}
The particle reaches $r_0$ in a finite time, and $r-r_0$ grows quadratically in $\tau$ on either side of the tip, with $\tau<0$ on the infalling branch and $\tau>0$ on the outgoing one. Now, utilizing the trajectory obtained at LON, in eq\eqref{eq:r-tau-th}, for the rate of complexity growth. Define, $f(r)\equiv\sqrt{r_*^2/r^2-1}$ and expand about $r_0$. Using $f'(r)=-r_*^2/\big(r^3f(r)\big)$,
\begin{equation}\label{eq:f-near-tip-th}
f(r)\simeq f(r_0)\left[1-\frac{r_*^2\,(r-r_0)}{r_0\,(r_*^2-r_0^2)}\right],\qquad f(r_0)=\sqrt{\frac{r_*^2}{r_0^2}-1}\,.
\end{equation}
Substituting \eqref{eq:r-tau-th}, one gets
\begin{equation}\label{eq:f-tau-th}
f\simeq\sqrt{\frac{r_*^2}{r_0^2}-1}\;\left[1-\frac{r_0^2\,\tau^2}{3\pi g_sN}\right].
\end{equation}
Combining this, the complexity rate near the tip of Eq\eqref{eq:Cdot-flavour-th} turns out to be of form
\begin{equation}\label{eq:Cdot-tip-th}
\frac{\epsilon\,\dot{\mathcal{C}}_{\mathcal{K},\rm th}^{(0)}}{m}\simeq\sqrt{\frac{r_*^2}{r_0^2}-1}\left[1-\frac{r_0^2\,\tau^2}{3\pi g_sN}+\frac{3g_s^2M^2N_f}{64\pi^2N}\,\frac{r_*^2}{r_*^2-r_0^2}\,\log\frac{r_*}{r_0}\left(\log N-12\log r_0-12\log r_*\right)\right].
\end{equation}

Several features follow directly from \eqref{eq:Cdot-tip-th}.
\begin{itemize}
\item \textit{Finite, maximal rate at the tip.} At $\tau=0$ the rate equals $m\sqrt{r_*^2/r_0^2-1}$, its largest value along the trajectory. It is finite, in contrast with the black-hole phase, where the rate grows exponentially without bound.
\item \textit{Quadratic turnover.} Around the tip the rate decreases as $\tau^2$, with curvature $r_0^2/(3\pi g_sN)$, which sets the sharpness of the peak in the oscillating complexity. Since $r_0/\sqrt{\pi g_sN}$ is the infrared mass scale, the width of the peak is controlled by the confinement scale.
\item \textit{Positive flavour correction.} For $r_0<r_*<1$ one has $\log(r_*/r_0)>0$, and the bracket $\log N-12\log r_0-12\log r_*$ is positive. The $\mathcal{O}\big(g_s^2M^2N_f/N\big)$ correction coming from $\mathcal{F}_{\rm th}$ therefore slightly enhances the rate at the tip without changing its shape.
\end{itemize}
Near $r_0$, then, the complexity grows at a finite maximal rate and turns over smoothly and quadratically. This is the local signature of the smooth infrared end of the confining geometry, and the reason the complexity oscillates rather than growing exponentially.

\subsection{$\mathcal{O}(\beta)$-corrections on the thermal side}\label{sec:conf-beta}

As in Sec. \ref{sec:deconfined}, the $\mathcal{O}(\beta)$ correction to the Hamiltonian is
\begin{equation}\label{eq:H1-th}
\mathcal{H}_{\rm th}^{(1)}=\frac{m\,\pi^{3/4}N^{1/4}\,r_*\,f_{x^{10}x^{10}}(r_0)}{g_s^{1/4}\sqrt{\mathcal{F}_{\rm th}(r_*)}}\,,
\end{equation}
where, from \cite{Vikas+Gopal+Aalok},
\begin{equation}\label{eq:f1010-th}
f_{x^{10}x^{10}}(r_0)=-\frac{27\,b^{10}(1+9b^2)^4\,M\,\big(6a^2+r_0^2\big)\log^3r_0\;\Sigma}{\pi\,(3b^2-1)^5(1+6b^2)^4\,N^{5/4}N_f(\log N)^4\,r_0^2\big(9a^2+r_0^2\big)\alpha_{\theta_2}^3}\,,
\end{equation}
with $\Sigma=19683\sqrt6\,\alpha_{\theta_1}^6+6642\,\alpha_{\theta_1}^3\alpha_{\theta_2}^2-40\sqrt6\,\alpha_{\theta_2}^4$. Since $f_{x^{10}x^{10}}\sim M/N^{5/4}$ and $\mathcal{F}_{\rm th}(r_*)\simeq32\pi^2N$, Eq. \eqref{eq:H1-th} gives $\mathcal{H}_{\rm th}^{(1)}\sim M/N^{3/2}$, which is suppressed at large $N$.

Substituting $\mathcal{H}_{\rm th}=\mathcal{H}_{\rm th}^{(0)}+\beta\mathcal{H}_{\rm th}^{(1)}$ into Eq. \eqref{eq:rdot-beta-general}, the $\mathcal{O}(\beta)$ correction to the radial velocity in the confined phase is
\begin{equation}\label{eq:rdot-beta-th}
\dot r_{\rm th}^{(\beta)}=\frac{\beta\sqrt{g_s}\,M^2f_{x^{10}x^{10}}(r_0)\sqrt{r^4-r_0^4}\,\Psi(r)}{256\,\pi^{5/2}N^{3/2}\,r_*\big(r^2+2r_0^2\big)\sqrt{\Lambda(r)}\,\sqrt{r_*^2-r^2}}\,,
\end{equation}
where
\begin{align}
\Psi(r)&\equiv\Lambda(r)\big[\big(3r^2-2r_*^2\big)\Phi(r)-r^2\,\Phi(r_*)\big]-\gamma_0\,r^2\big(r_*^2-r^2\big),\label{eq:Psi-th}\\
\Lambda(r)&\equiv\big(r^2+2r_0^2\big)\big(r^2+3r_0^2\big),\qquad\gamma_0\equiv64\pi^2r_0^2\big(c_1+c_2\log r_0\big),\label{eq:Lambda-gamma0-th}\\
\Phi(x)&\equiv3g_sN_f\log x\,\big(\log N-12\log x\big)=\frac{\mathcal{F}_{\rm th}(x)-32\pi^2N}{g_sM^2}\,.\label{eq:Phi-th}
\end{align}
The term in braces vanishes at $r=r_*$, so $\dot r_{\rm th}^{(\beta)}\propto\sqrt{r_*-r}\to0$ there, consistent with the boundary condition. The prefactor of Eq.~\eqref{eq:rdot-beta-th} carries $\beta\,M^2f_{x^{10}x^{10}}(r_0)/N^{3/2}$, and with $f_{x^{10}x^{10}}(r_0)\sim M/N^{5/4}$ the higher-derivative velocity is of order $\dot r_{\rm th}^{(\beta)}\sim\beta\,M^3N^{-11/4}$. Hence, similar to the deconfined phase, the higher-derivative corrections therefore do not modify the radial velocity at this order at large $N$, and the trajectory is determined by Eq. \eqref{eq:rdot0-th} alone.

Similarly, the $\mathcal{O}(\beta)$ correction to the rate of change of the Krylov complexity in the confined phase is
\begin{equation}\label{eq:Cdot-beta-th}
\epsilon\,\dot{\mathcal{C}}_{\mathcal{K},\,\rm th}^{(\beta)}=\frac{3\,g_s^2\,m\,M^2N_f\,r_*^2\,\beta\,f_{x^{10}x^{10}}(r_0)\big(\log N-12\log r-12\log r_*\big)\big(\log r-\log r_*\big)}{128\,\pi^2N\,r\sqrt{r_*^2-r^2}}\,.
\end{equation}
Substituting Eq. \eqref{eq:f1010-th}, this becomes
\begin{equation}\label{eq:Cdot-beta-full-th}
\epsilon\,\dot{\mathcal{C}}_{\mathcal{K},\,\rm th}^{(\beta)}=-\frac{81\,g_s^2\,m\,M^3\beta\,b^{10}(1+9b^2)^4\big(6a^2+r_0^2\big)\log^3r_0\;\Sigma\,r_*^2\big(\log N-12\log r-12\log r_*\big)\big(\log r-\log r_*\big)}{128\,\pi^3(3b^2-1)^5(1+6b^2)^4\,N^{9/4}(\log N)^4\,r_0^2\big(9a^2+r_0^2\big)\alpha_{\theta_2}^3\;r\sqrt{r_*^2-r^2}}\,,
\end{equation}

Now,we consider the near IR cut-off behaviour of the infalling probe. Since $\dot r_{\rm th}^{(\beta)}$ is suppressed at large $N$, as explained above, the trajectory near the tip is determined by $\dot r_{\rm th}^{(0)}$ alone, and is given by Eq. \eqref{eq:r-tau-th}. It is convenient to rewrite Eq. \eqref{eq:Cdot-beta-th} as
\begin{equation}\label{eq:Cdot-beta-g-th}
\epsilon\,\dot{\mathcal{C}}_{\mathcal{K},\,\rm th}^{(\beta)}=\mathcal{B}\,g(r)\,,\qquad\mathcal{B}\equiv\frac{3\,g_s^2\,m\,M^2N_f\,r_*^2\,\beta\,f_{x^{10}x^{10}}(r_0)}{128\,\pi^2N}\,,
\end{equation}
where
\begin{equation}\label{eq:g-def-th}
g(r)\equiv\frac{\log(r/r_*)\left(\log N-12\log r-12\log r_*\right)}{r\sqrt{r_*^2-r^2}}\,.
\end{equation}
The logarithmic derivative of $g$ at the tip is
\begin{equation}\label{eq:g-logderiv-th}
\frac{g'(r)}{g(r)}\bigg|_{r_0}=\frac{1}{r_0\log(r_0/r_*)}-\frac{12}{r_0\,B_0}-\frac{1}{r_0}+\frac{r_0}{r_*^2-r_0^2}\,,\qquad B_0\equiv\log N-12\log r_0-12\log r_*\,,
\end{equation}
so that $g(r)\simeq g(r_0)\big[1+(r-r_0)\,g'(r_0)/g(r_0)\big]$. Substituting Eq. \eqref{eq:r-tau-th} gives
\begin{equation}\label{eq:g-tau-th}
g\big(r(\tau)\big)\simeq g(r_0)\left[1+\Xi\,\frac{r_0^2\,\tau^2}{3\pi g_sN}\right],
\end{equation}
with
\begin{equation}\label{eq:Xi-th}
\Xi\equiv\left(1-\frac{r_0^2}{r_*^2}\right)\left[\frac{1}{\log(r_0/r_*)}-\frac{12}{B_0}\right]-1+\frac{2r_0^2}{r_*^2}\,.
\end{equation}
Comparing with the $\mathcal{O}(\beta^0)$ expression for the rate of growth of complexity given in Eq\eqref{eq:Cdot-tip-th}, the $\mathcal{O}(\beta)$ rate is $-\frac{\beta}{2}f_{x^{10}x^{10}}(r_0)$ times the non-conformal correction already present at $\mathcal{O}(\beta^0)$. Near the tip it therefore takes the time-dependent form
\begin{equation}\label{eq:Cdot-beta-tau-th}
\frac{\epsilon\,\dot{\mathcal{C}}_{\mathcal{K},\,\rm th}^{(\beta)}(\tau)}{m}\simeq-\frac{\beta}{2}\,f_{x^{10}x^{10}}(r_0)\,\eta_{\rm th}(r_0)\sqrt{\frac{r_*^2}{r_0^2}-1}\;\left[1+\Xi\,\frac{r_0^2\,\tau^2}{3\pi g_sN}\right],
\end{equation}
where
\begin{equation}\label{eq:eta-th}
\eta_{\rm th}(r_0)\equiv\frac{3g_s^2M^2N_f}{64\pi^2N}\,\frac{r_*^2}{r_*^2-r_0^2}\,\log\frac{r_*}{r_0}\,B_0\,.
\end{equation}
Using expression for $f_{x^{10}x^{10}}$ given in Eq. \eqref{eq:f1010-th}, the rate of growth of complexity becomes explicitly
\begin{equation}\label{eq:Cdot-beta-explicit-th}
\epsilon\,\dot{\mathcal{C}}_{\mathcal{K},\,\rm th}^{(\beta)}(\tau)\simeq-\frac{81\,g_s^2\,m\,M^3\beta\,b^{10}(1+9b^2)^4\left(6a^2+r_0^2\right)\log^3r_0\;\Sigma\,r_*^2\,B_0\,\log(r_0/r_*)}{128\,\pi^3(3b^2-1)^5(1+6b^2)^4\,N^{9/4}(\log N)^4\,r_0^3\,(9a^2+r_0^2)\,\alpha_{\theta_2}^3\sqrt{r_*^2-r_0^2}}\left[1+\Xi\,\frac{r_0^2\,\tau^2}{3\pi g_sN}\right].
\end{equation}
The non-conformal term at $\mathcal{O}(\beta^0)$ is proportional to the same function $g(r)$, and therefore acquires the same factor $\big[1+\Xi\,r_0^2\tau^2/(3\pi g_sN)\big]$ along the trajectory. Keeping the $\tau^2$ dependence consistently in both, the complexity rate near the tip up to $\mathcal{O}(\beta)$ in the compact form turns out to be
\begin{equation}\label{eq:Cdot-tip-result-th}
\boxed{\;\frac{\epsilon\,\dot{\mathcal{C}}_{\mathcal{K},\,\rm th}}{m}\simeq\sqrt{\frac{r_*^2}{r_0^2}-1}\left[1-\frac{r_0^2\,\tau^2}{3\pi g_sN}+\eta_{\rm th}(r_0)\left(1-\frac{\beta}{2}\,f_{x^{10}x^{10}}(r_0)\right)\left(1+\Xi\,\frac{r_0^2\,\tau^2}{3\pi g_sN}\right)\right]\;}
\end{equation}
valid for $r_0^2\tau^2\ll3\pi g_sN$.

The sign of the $\mathcal{O}(\beta)$ contribution can be read off term by term. Because $r_0<r_*<1$, both $\log(r_*/r_0)$ and $B_0=\log N-12\log(r_0r_*)$ are positive, and so is $\eta_{\rm th}(r_0)$. In Eq. \eqref{eq:f1010-th}, $\log^3r_0$ is negative because $r_0<1$, while $\Sigma$ is positive for $\alpha_{\theta_{1,2}}=\mathcal{O}(1)$. The remaining sign comes from $b=1/\sqrt3+\varepsilon$: since $\varepsilon<0$, $(3b^2-1)^5$ is negative, and therefore $f_{x^{10}x^{10}}(r_0)<0$. For $\beta>0$ the factor $1-\frac{\beta}{2}f_{x^{10}x^{10}}(r_0)>\mathcal{O}(1)$ in Eq. \eqref{eq:Cdot-tip-result-th}, and hence the $\mathcal{O}(\beta)$ contribution stays positive throughout the near-tip region.

One can draw following conclusion from Eq. \eqref{eq:Cdot-tip-result-th}. The higher-derivative corrections increase the rate of complexity growth, acting in the same direction as the leading non-conformal corrections, just as they do in the deconfined phase. They do so without bringing in anything new: the $\mathcal{O}(\beta)$ term has exactly the same time dependence as the non-conformal correction and merely rescales it by $1-\frac{\beta}{2}f_{x^{10}x^{10}}(r_0)$. No new time scale appears, and the turnover is still set by the infrared scale $r_0/\sqrt{3\pi g_sN}$. Finally, $\Xi$ is dominated by the $1/\log(r_0/r_*)$ term, which is negative, and for our values of $r_0$ and $r_*$ it satisfies $|\Xi|>1$. The correction is therefore strongest at the turning point $\tau=0$ and dies away faster than the leading term as the particle moves off the tip. In other words, the enhancement sits right at the tip, where it makes the peak of the oscillating complexity slightly sharper while leaving its overall shape intact. Since it is suppressed as $N^{-9/4}$ and enters only through the product $\eta_{\rm th}\,\beta f_{x^{10}x^{10}}$, it remains a small correction on top of an already small non-conformal effect.

\subsection{Numerical Computations:}\label{sec:conf-num}

As in the deconfined phase, we consider a massive probe released from rest at $r=r_*=\mathcal{R}_{D5-\overline{D5}}-\delta$, with $\delta\to0^+$, i.e., at the inner edge of the IR--UV interpolating region. Because the probe moves inward from $r_*$, its entire trajectory lies within the non-conformal region, where we set $M=N_f=3$. In the parameter $\varepsilon$, the horizon radius $r_h$ is replaced by the IR endpoint $r_0$, which gives
\begin{equation}\label{eq:epsilon-th}
\varepsilon=\frac{c_1-c_2\,\kappa_{r_0}N^{1/3}}{N},
\end{equation}
with $\kappa_{r_0}=\kappa_{r_h}\simeq0.3$, since $\kappa$ depends only on $g_s$, $M$ and $N_f$ given by $\kappa_{r_0}=\Big[3(6\pi)^{1/3}(g_sN_f)^{2/3}(g_sM^2)^{1/3}\Big]^{-1}$

Eq.~\eqref{eq:rdot-beta-th} shows that the $\mathcal{O}(\beta)$ correction to the probe's velocity is strongly suppressed at large $N$. Since $f_{x^{10}x^{10}}(r_0)\sim M/N^{5/4}$, Eq.~\eqref{eq:rdot-beta-th} scales as $\dot r^{(\beta)}_{\rm th}\sim\beta\,M^3/N^{11/4}$, along with $\beta\sim N^{-4/3}$, this gives $\dot r^{(\beta)}_{\rm th}\sim M^3/N^{49/12}$, i.e. a relative correction $\dot r^{(\beta)}_{\rm th}/\dot r^{(0)}_{\rm th}\sim M^3/N^{43/12}$, which is highly suppressed near the IR end of the space, $r\simeq r_0$. The higher-derivative corrections considered here therefore leave the radial velocity profile unchanged at leading order in $N$. Integrating Eq. \eqref{eq:rdot0-th} from $r_*$ with the initial condition $\dot r(0)=0$ yields the trajectory $r(t)$ shown in Fig. \ref{fig:3a}, which oscillates between $r_*$ and $r_0$, which is analytically proven in Appendix(\ref{app:periodic}) for the leading order behaviour of the infalling probe in the confined region.
\begin{figure}[h]
\centering
\begin{subfigure}[t]{0.48\textwidth}
\centering
\includegraphics[width=\textwidth]{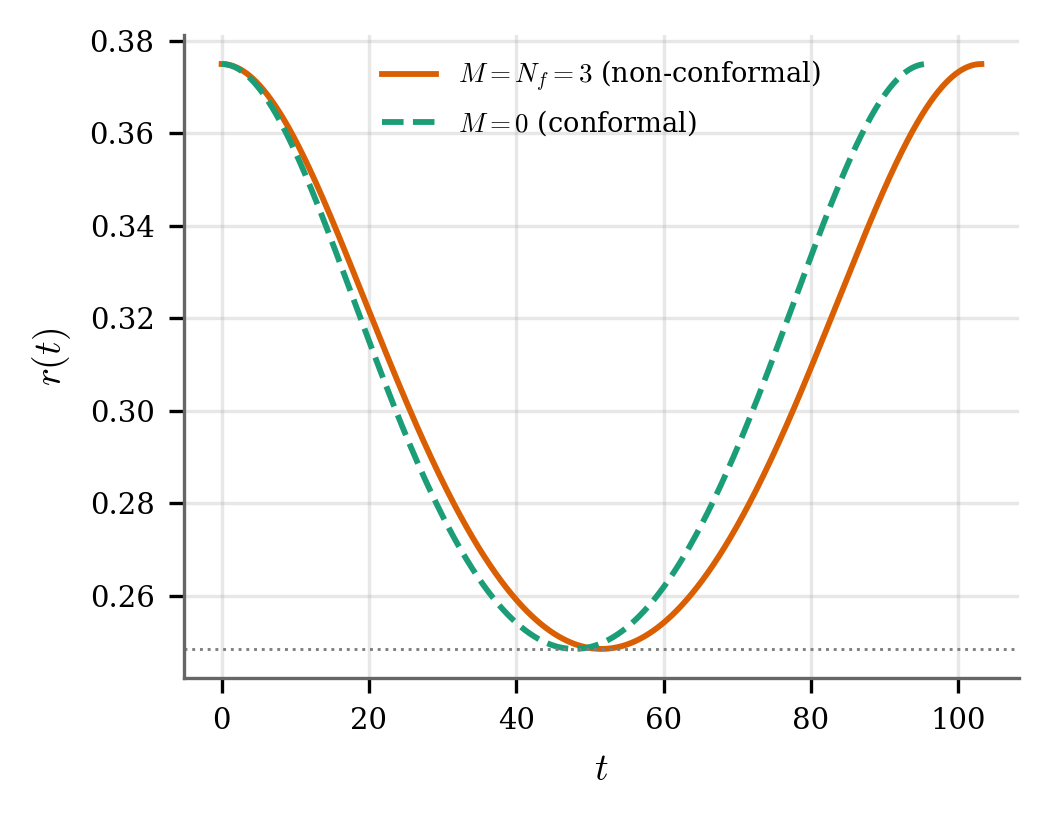}
\caption{Radial position $r(t)$ of a massive probe released from rest at $r_*=0.375$ in the thermal background ($T<T_c$), over one full period. The motion is periodic, and the duality cascade lengthens the period.}
\label{fig:3a}
\end{subfigure}\hfill
\begin{subfigure}[t]{0.48\textwidth}
\centering
\includegraphics[width=\textwidth]{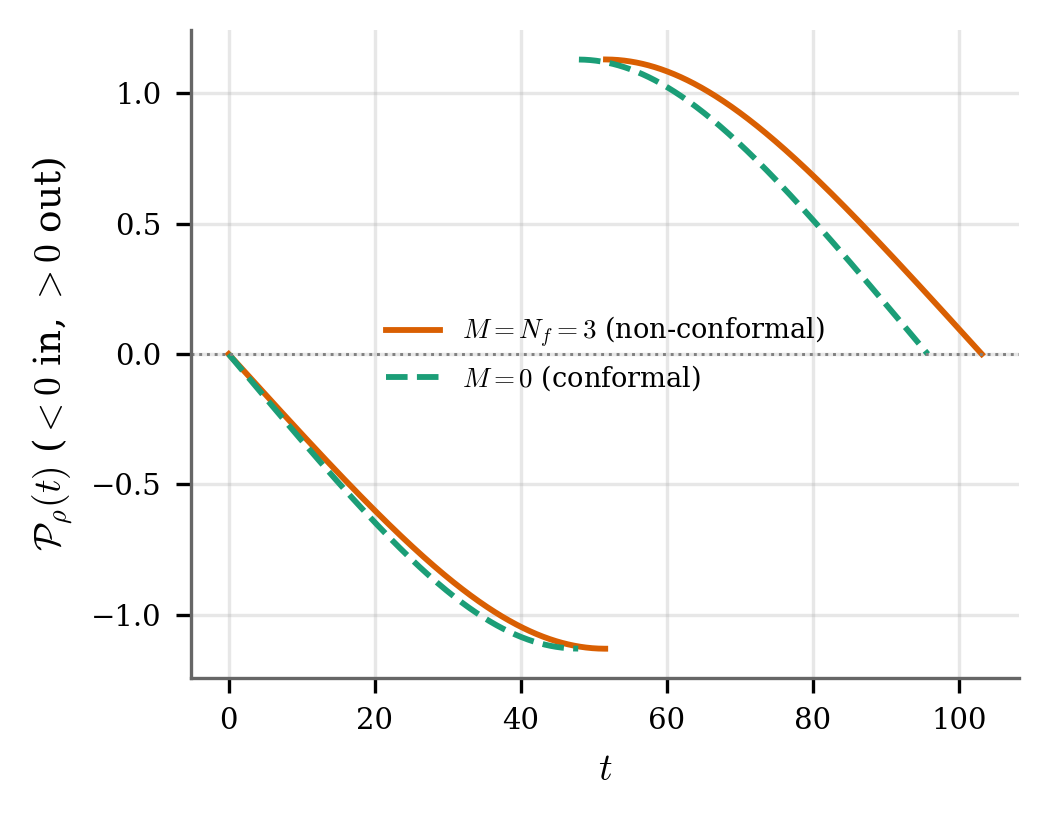}
\caption{Proper radial momentum in the thermal background over one period, displayed as $\mathcal{P}^{\rm out}_r=-\mathcal{P}_\rho$. At the tip $|\mathcal{P}_\rho|=1.1302$ for $M=0$, in agreement with the closed-form value $m\sqrt{\tilde a^2-1}$, and $1.1305$ for $M=N_f=3$.}
\label{fig:3b}
\end{subfigure}
\caption{Radial trajectory and proper radial momentum profile for the infalling massive probe in the thermal background. It shows that qualitatively periodic motion of the infalling probe is preserved in the confined geometry.}
\label{fig:3}
\end{figure}

After obtaining the numerical plot of the infalling trajectory in the confined region, we utilize this as an input to build the profile of the radial proper momentum of the probe.Using this trajectory as input, we obtain the proper radial momentum of the probe, shown in Fig.~\ref{fig:3b}. As in the deconfined phase, it is displayed with the outward orientation $\mathcal{P}^{\rm out}_r=-\mathcal{P}_\rho$: it is negative on the infalling branch, changes sign at the IR end of the space $r_0$, and is positive on the outgoing branch after the reflection from the IR cutoff $r_0$ which is the end-of-the-space in the confined geometry. The respective plot is shown on fig(\ref{fig:3b}).

\begin{figure}[t]
\centering
\includegraphics[width=0.48\textwidth]{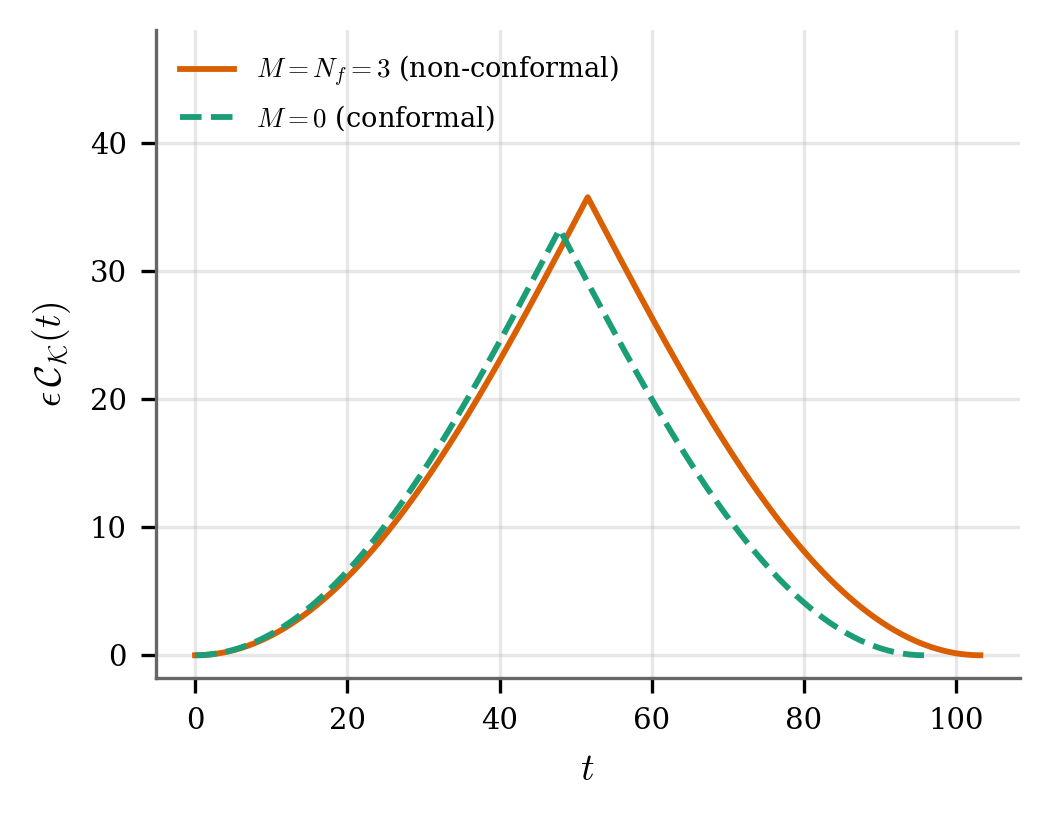}
\caption{Krylov state complexity $\epsilon\,\mathcal{C}_{\mathcal{K}}(t)$ in the thermal background over one period. The complexity grows during the infall, peaks when the probe reaches the tip, and returns to zero as it climbs back to $r_*$, so it is bounded and periodic. For $M=0$ (dashed) the period $95.761$ and the peak $33.265$ agree with the closed-form results $2I(\tilde{a})/M_{KK}$ and $\tilde{a}\,J(\tilde{a})/M_{KK}$ to $10^{-9}$. For $M=N_f=3$ (solid) the period is $103.160$ and the peak $35.766$: the cascade lengthens the period and raises the peak. The cusp at the peak reflects the change of sign of $\mathcal{P}_\rho$ at the tip. The oscillatory behavior obtained in the confined regime is consistent with the results of \cite{Fatemiabhari:2026goj}.}
\label{fig:4}
\end{figure}

Similar to the deconfined region, we can further determine the Krylov state complexity by numerically integrating its rate of change along the same free-fall trajectory obtained in fig(\ref{fig:3a}). The resulting evolution of the Krylov complexity is shown in Fig. \ref{fig:4}.

\section{Krylov Complexity and the Running Dilaton}\label{sec:dilaton}

In the preceding sections, the non-conformal and flavour corrections to the Krylov complexity entered only through the radial functions $F(r)$ (for $T>T_c$) and $F_{\rm th}(r)$ (for $T<T_c$). These functions carry three kinds of logarithm: single logarithms $g_sM^2\log r$ from the Seiberg-like duality cascade \cite{Klebanov:2000nc, Klebanov:2000hb}, and $g_s^2M^2N_f\log N\log r$ and $g_s^2M^2N_f\log^2r$ from the interplay of the cascade with the flavour sector. At leading order the radial coordinate is identified with the boundary energy scale, $r\leftrightarrow\mu$, so logarithms of $r$ are the holographic imprint of renormalisation-group running \cite{Klebanov:2000nc, Klebanov:2000hb}. The type IIA dilaton, sourced by the flavour D7-branes embedded \`a la Ouyang \cite{Ouyang:2003df}, also runs logarithmically \cite{metrics, MQGP, OR4, Kushwah:2026fwn}. In this section we show that, to the order at which $F$ and $F_{\rm th}$ are known, their entire $M$- and $N_f$-dependence, and hence the non-conformal part of the complexity rate as a function of $r$, can be written in terms of a single running coupling built from the dilaton. This makes the RG content of our results explicit and leads to an RG evolution equation of Callan--Symanzik type for the non-conformal factor of the Krylov amplitude.

\paragraph{Working order and notation.} Factoring out the leading $32\pi^2N$, every non-conformal term in $F$ and $F_{\rm th}$ carries an overall factor $g_sM^2/N$:
\begin{equation}\label{eq:F-coeffs}
\frac{F}{32\pi^2N}=1+\frac{g_sM^2}{N}\Big[c_1^{(0)}\log r+g_sN_f\big(c_2^{(0)}\log N\log r+c_3^{(0)}\log r+c_4^{(0)}\log^2r\big)\Big],
\end{equation}
with pure-number coefficients $c_i^{(0)}$, and similarly for $F_{\rm th}$. These terms are therefore next-to-leading order (NLO) in $N$, and they are justified by the large-$N$ limit: for the values of Table \ref{tab:values}, $g_sM^2/N=9\times10^{-3}$. The flavour parameter $g_sN_f$ is not suppressed by $1/N$. The dilaton running it controls is leading order (LO) in $N$, and inside the bracket $F$ and $F_{\rm th}$ are known to first order in $g_sN_f$. We work at exactly this order: first order in $g_sM^2/N$ and, within it, first order in $g_sN_f$. The flavour logarithms inside the bracket need not be small by themselves (for instance $g_sN_f\log N=1.38$ for $g_s=0.1$, $N_f=3$, $N=100$). What keeps them under control is the overall prefactor $g_sM^2/N$, so the terms we neglect are $\mathcal{O}\big((g_sM^2/N)(g_sN_f)^2\big)$ times logarithms. We quantify their size in Sec. \ref{sec:validity}. We write
\begin{equation}\label{eq:L-f-def}
L\equiv\log r,\qquad f(r)\equiv\frac{F(r)}{32\pi^2N},\qquad f_{\rm th}(r)\equiv\frac{F_{\rm th}(r)}{32\pi^2N}.
\end{equation}
Throughout this section $\mu$ denotes the energy (RG) scale of the boundary theory, identified holographically with the radial position of the probe through the UV/IR relation. In the near-conformal region $h\simeq L_{\rm AdS}^4/r^4$, and a mode localised at $r$ has energy $\mu\simeq r/L_{\rm AdS}^2$. Every quantity below depends on $\mu$ only through $d\log\mu$ or differences of $\log\mu$, so
\begin{equation}\label{eq:logmu}
\log\mu=\log r+\text{const},\qquad d\log\mu=d\log r=dL.
\end{equation}
Accordingly, $g_s(\mu)$ is the coupling evaluated at the radial position $r$ dual to $\mu$. We use the shorthand
\begin{equation}\label{eq:dictionary}
\mu_*\leftrightarrow r_*,\qquad\mu_0\leftrightarrow r_0,\qquad\hat\mu\leftrightarrow\hat r,\qquad g_s(T)\equiv g_s\big|_{r=r_h},
\end{equation}
where $\hat r$ is defined in Sec. \ref{sec:dil-conf}, and the last relation uses $r_h\propto T$ at leading order.

In this notation the two functions read
\begin{align}
f(r)&=1+\sigma_{1}L+\sigma_{2}L^2,\quad \sigma_{1}=-\frac{3g_sM^2}{4\pi N}\Big[1-\frac{g_sN_f}{8\pi}\big(\log16N-6\big)\Big],\quad \sigma_{2}=-\frac{9g_s^2M^2N_f}{8\pi^2N},\label{eq:f-ab-bh}\\
f_{\rm th}(r)&=1+\frac{3g_s^2M^2N_f}{32\pi^2N}\big(\log N\,L-12L^2\big).\label{eq:fth-L-th}
\end{align}

\subsection{A running coupling from the type IIA dilaton}\label{sec:dil-coupling}

In the black-hole background the type IIA dilaton given in \cite{Kushwah:2026fwn} is, at $\mathcal{O}(\beta^0)$,
\begin{equation}\label{eq:dilaton-bh}
e^{-\Phi^{\rm IIA}}=\frac{3}{8\pi}\left(\frac{8\pi}{g_s}+2N_f\log N-6N_f\log r+4N_f\log4\right)+\frac{18a^2g_sM^2N_f(c_1+c_2\log r_h)}{N(r^2+3r_h^2)}.
\end{equation}
As $N_f\to0$, \eqref{eq:dilaton-bh} gives $e^{-\Phi^{\rm IIA}}\to3/g_s$. We therefore define the running string coupling
\begin{equation}\label{eq:gs-mu-bh}
g_s(\mu)\equiv3\,e^{\Phi^{\rm IIA}(r)},\qquad g_s(\mu)\big|_{N_f=0}=g_s.
\end{equation}
We drop the last term of \eqref{eq:dilaton-bh}, which is proportional to $a^2$ and formally suppressed by $1/N$ (see Sec. \ref{sec:validity} for its numerical size). Using $2\log N+4\log4=2\log16N$, \eqref{eq:dilaton-bh} then becomes
\begin{equation}\label{eq:gs-inverse-bh}
\frac{1}{g_s(\mu)}=\frac{e^{-\Phi^{\rm IIA}}}{3}=\frac{1}{\bar g_s}-\frac{3N_f}{4\pi}L,\qquad\frac{1}{\bar g_s}\equiv\frac{1}{g_s}+\frac{N_f}{4\pi}\log16N,
\end{equation}
where $\bar g_s$ is the coupling at $r=1$ (i.e. $L=0$). The constant $\log16N$ comes from the angular part of the dilaton evaluated at the delocalised $\theta_{1,2}$. The inverse coupling is exactly linear in $L$, so
\begin{equation}\label{eq:beta-g-bh}
\beta_g\equiv\frac{dg_s(\mu)}{d\log\mu}=\frac{3N_f}{4\pi}\,g_s(\mu)^2.
\end{equation}
The flow \eqref{eq:beta-g-bh} is LO in $N$: it involves $g_sN_f$ but no power of $1/N$. It is a one-loop-type flow, in which the flavour corrections  drive the coupling to grow towards the UV. Its formal Landau pole lies at $\log r\simeq16$ for $g_s=0.1$, $N_f=3$, $N=100$, far outside the region probed. In the full construction it is never reached, owing to the UV completion via the brane--anti-brane configuration of \cite{metrics}: for $r>\mathcal{R}_{D5-\overline{D5}}$ the $\overline{D5}$- and $\overline{D7}$-branes cancel the fractional and flavour charges, $M_{\rm eff}=N_f^{\rm eff}=0$, so that $\beta_g=0$ and $g_s(\mu)$ freezes in the conformal UV. The flow \eqref{eq:beta-g-bh} therefore holds only in the non-conformal region $r<\mathcal{R}_{D5-\overline{D5}}$, which contains the whole probe trajectory. Integrating \eqref{eq:beta-g-bh} gives
\begin{equation}\label{eq:gs-expand-bh}
g_s(\mu)=\frac{\bar g_s}{1-\frac{3N_f}{4\pi}\bar g_sL}=\bar g_s\Big[1+\frac{3N_f}{4\pi}\bar g_sL+\Big(\frac{3N_f}{4\pi}\Big)^2\bar g_s^2L^2+\ldots\Big],\qquad\bar g_s=g_s\Big[1-\frac{g_sN_f}{4\pi}\log16N+\ldots\Big].
\end{equation}
Equation \eqref{eq:beta-g-bh} also gives $d\log\mu=dg_s/\beta_g$, which we use repeatedly below.
\paragraph{Interpretation of $g_s(\mu)$.} We stress that $g_s(\mu)=3e^{\Phi^{\rm IIA}}$ is not the QCD coupling. Holographically, the dilaton sets the sum of the inverse gauge couplings of the $SU(N+M)\times SU(N)$ factors, while their difference is set by the $B_2$ flux \cite{Klebanov:2000hb, Ouyang:2003df}. For the flavoured cascade the one-loop coefficients, $b\equiv\partial(8\pi^2/g^2)/\partial\log\mu$, are $b_1=3M-\tfrac34N_f$ and $b_2=-3M-\tfrac34N_f$ \cite{Ouyang:2003df}. The sum, $b_1+b_2=-\tfrac32N_f<0$, is the flavour screening encoded in $\beta_g>0$: with $8\pi^2/g_1^2+8\pi^2/g_2^2=2\pi/g_s(\mu)$, Eq.~\eqref{eq:beta-g-bh} reproduces exactly this coefficient, so $g_s(\mu)$ grows towards the UV. The difference, $b_1-b_2=6M>0$, is the duality cascade, encoded in $\beta_N>0$ of Eq.~\eqref{eq:betaN-bh}: $N_{\rm eff}$ decreases towards the IR. The QCD-like factor $SU(N+M)$ has $b_1>0$ for $N_f<4M$, which includes our values $M=3$, $N_f=2,3$, so its coupling decreases towards the UV. The growth of $g_s(\mu)$ is therefore compatible with asymptotic freedom of the QCD-like sector: in $b_1$ the cascade contribution, which drives $\beta_N$, outweighs the flavour screening, which drives $\beta_g$.

 At leading order $r_h=\sqrt3\,\pi^{3/2}\sqrt{g_sN}\,T$, so
\begin{equation}\label{eq:Lh-bh}
L_h=\log T+\log\big(\sqrt3\,\pi^{3/2}\sqrt{g_sN}\big).
\end{equation}
Substituting this into \eqref{eq:gs-inverse-bh} gives the coupling at the thermal scale, which is the horizon value of the IIA dilaton,
\begin{equation}\label{eq:gs-T-bh}
g_s(T)\equiv3e^{\Phi^{\rm IIA}(r_h)}=\frac{4\pi}{C-3N_f\log T},\qquad C=\frac{4\pi}{g_s}+N_f\log\left(\frac{16}{3\sqrt3\,\pi^{9/2}g_s^{3/2}N^{1/2}}\right),
\end{equation}
where we used $N_f\big[\log16N-\frac32\log(3\pi^3g_sN)\big]=N_f\log\big(16/(3\sqrt3\,\pi^{9/2}g_s^{3/2}N^{1/2})\big)$. The relation $r_h\propto T$ receives $\mathcal{O}(g_sM^2/N)$ corrections from the non-conformal terms of $G_{rr}$. Since $g_s(T)$ enters all results below only inside terms already of order $g_sM^2/N$, these corrections are beyond our working order.

\subsection{The non-conformal factor of the late-time amplitude}\label{sec:dil-factor}

We first isolate how $F$ enters the late-time Krylov complexity. Set $r=r_h+\delta r$ with $\delta r\to0^+$ in the leading-order rate \eqref{eq:Cdot0-bh}. Then $r^4-r_h^4\simeq4r_h^3\,\delta r$, the first term under the square root dominates, and
\begin{equation}\label{eq:Cdot-late-F-bh}
\frac{\epsilon\dot C_K^{(0)}}{m}\simeq\frac12\sqrt{\frac{r_*^4-r_h^4}{r_hr_*^2\,(r-r_h)}}\,\sqrt{\frac{F(r_*)}{F(r_h)}}.
\end{equation}
This is exact at $\mathcal{O}(\beta^0)$ as a function of $r$ near the horizon. To convert it into a function of $t$ we use the late-time trajectory
\begin{equation}\label{eq:late-trajectory-bh}
r-r_h\simeq c_h\,e^{-4\pi Tt},
\end{equation}
where the constant $c_h$ is fixed by integrating the full trajectory from $r_*$; in the near-horizon approximation of \eqref{eq:CK-NH-full-bh}, $c_h=r_*-r_h$. Then
\begin{equation}\label{eq:CK-late-etaM-bh}
C_K(t)\simeq\frac{m}{4\pi T\epsilon}\sqrt{\frac{r_*^4-r_h^4}{r_hr_*^2\,c_h}}\;e^{\eta_M}\big(1+\beta\tilde\delta\big)\big(e^{2\pi Tt}-1\big),\qquad e^{\eta_M}\equiv\sqrt{\frac{F(r_*)}{F(r_h)}},
\end{equation}
which reduces to \eqref{eq:CK-NH-full-bh} for $c_h=r_*-r_h$ and, at NLO in $N$, to \eqref{eq:Cdot-NH-full-bh} with the same factor $(r_*-r_h)^{-1/2}$.

Two kinds of non-conformal dependence enter the amplitude \eqref{eq:CK-late-etaM-bh}. The first is the ratio $e^{\eta_M}$, which comes from the rate as a function of $r$. The second is the constant $c_h$, which depends on $M$ and $N_f$ through the whole trajectory, including the $c_{1,2}$ terms of $H(r)$, eq. \eqref{eq:Hcal-bh}. Only the first is controlled by the running coupling, and the rest of this section concerns it. Equivalently, our statements concern the near-horizon complexity rate (the proper momentum) at fixed radial position, $|P_\rho|(r)/|P_\rho|_{M=0}(r)\to e^{\eta_M}$. They do not concern the amplitude at fixed boundary time $t$, which also contains $c_h$.

The ratio $e^{\eta_M}$ can be written as an evolution factor between the insertion scale $\mu_*\leftrightarrow r_*$ and the thermal scale $\mu\leftrightarrow r_h$:
\begin{equation}\label{eq:etaM-RG-bh}
e^{\eta_M}=\exp\left(\int_{\log r_h}^{\log r_*}\gamma_K(\mu)\,d\log\mu\right),\qquad\gamma_K\equiv\frac12\frac{d\log F}{d\log\mu}.
\end{equation}
The exponent $2\pi T$ does not depend on $F$ at all. At NLO in $N$, $\eta_M=\frac12[f(r_*)-f(r_h)]$. Using \eqref{eq:f-ab-bh}, $f(r_*)-f(r_h)=(L_*-L_h)\big[\sigma_{1}+\sigma_{2}(L_*+L_h)\big]$, which reproduces $\eta_M$ of the deconfined analysis,
\begin{equation}\label{eq:etaM-explicit-bh}
\eta_M=\frac{3g_sM^2}{64\pi^2N}\log\frac{r_h}{r_*}\Big[8\pi+g_sN_f\big(6-\log N-\log16+12\log r_h+12\log r_*\big)\Big].
\end{equation}

\subsection{Deconfined phase: $F$ as the integral of a cascade $\beta$-function}\label{sec:dil-deconf}

\paragraph{The cubic form of $F$.} At NLO in $N$,
\begin{equation}\label{eq:F-cubic-bh}
F(r)=32\pi^2N\left[1-\frac{M_{\rm eff}^2}{3NN_fg_s^3}\Big(g_s(\mu)^3-\bar g_s^3\Big)\right],\qquad M_{\rm eff}^2=M^2\Big[1+\frac{g_sN_f}{8\pi}\big(7\log16N+6\big)\Big].
\end{equation}
\textit{Derivation.} Cubing \eqref{eq:gs-expand-bh} gives $g_s(\mu)^3=\bar g_s^3\big(1+\frac{9N_f}{4\pi}\bar g_sL+\frac{27N_f^2}{8\pi^2}\bar g_s^2L^2+\ldots\big)$, so
\begin{equation}\label{eq:F-cubic-expand-bh}
\frac{M_{\rm eff}^2}{3NN_fg_s^3}\Big(g_s(\mu)^3-\bar g_s^3\Big)=\frac{3M_{\rm eff}^2\bar g_s^4}{4\pi Ng_s^3}L+\frac{9M_{\rm eff}^2N_f\bar g_s^5}{8\pi^2Ng_s^3}L^2+\ldots
\end{equation}
\begin{itemize}
\item $L^2$ term. Its coefficient is already of order $g_s^2M^2N_f/N$, so set $M_{\rm eff}\to M$ and $\bar g_s\to g_s$. This gives $9g_s^2M^2N_f/(8\pi^2N)=-\sigma_{2}$.
\item $L$ term. Use $\bar g_s^4=g_s^4\big(1-\frac{g_sN_f}{\pi}\log16N\big)$. Then $M_{\rm eff}^2\bar g_s^4/g_s^3=g_sM^2\big[1+\frac{g_sN_f}{8\pi}(7\log16N+6)-\frac{g_sN_f}{\pi}\log16N\big]=g_sM^2\big[1-\frac{g_sN_f}{8\pi}(\log16N-6)\big]$, so the coefficient of $L$ in \eqref{eq:F-cubic-expand-bh} is $-\sigma_{1}$.
\end{itemize}
Since \eqref{eq:F-cubic-expand-bh} enters $f$ with a minus sign, both coefficients $\sigma_{1}$ and $\sigma_{2}$ of \eqref{eq:f-ab-bh} are reproduced. The terms the cubic form adds beyond those of $F$ are $\mathcal{O}\big((g_sM^2/N)(g_sN_f)^2\big)$ times logarithms, i.e. beyond the accuracy to which $F$ is known. The factor $1/N_f$ in \eqref{eq:F-cubic-bh} is only apparent, since $g_s(\mu)^3-\bar g_s^3=\mathcal{O}(N_f)$. The limit $N_f\to0$ is smooth and gives the pure-cascade result $f=1-\frac{3g_sM^2}{4\pi N}L$. It is a finite, scheme-like renormalisation of $g_sM^2$ and does not affect any $\log r$ dependence.

\paragraph{What is fixed and what is chosen.} At the order kept, $f$ has two coefficients, $\sigma_{1}$ and $\sigma_{2}$, and \eqref{eq:F-cubic-bh} matches them with one constant, $M_{\rm eff}$, and one structural choice, the power of $g_s(\mu)$. The power is not free. If the cascade running is $\beta_N\propto g_sM^2\,(g_s(\mu)/g_s)^p$, the ratio of the $L^2$ to the $L$ coefficient of $f$ is $\frac{3N_f}{4\pi}\frac p2g_s$ at leading order in $g_sN_f$. The background gives $\sigma_{2}/\sigma_{1}=3g_sN_f/(2\pi)$, which requires $p=4$, equivalently the cubic form of $f$. This is a non-trivial consistency check: the $L^2$ term of $F$ is exactly the cross term generated by inserting the running dilaton into the Klebanov--Strassler cascade. Numerically, $\sigma_{2}/\sigma_{1}=0.1456$ from \eqref{eq:f-ab-bh} against $3g_sN_f/2\pi=0.1432$ for $g_s=0.1$, $N_f=3$, $N=100$; the difference is the $\mathcal{O}(g_sN_f)$ correction in $\sigma_{1}$.

\paragraph{Cascade $\beta$-function.} Define $N_{\rm eff}$ by $f=1-(N_{\rm eff}-N)/(2N)$, i.e. $F\simeq32\pi^2N\,(N_{\rm eff}/N)^{-1/2}$ at NLO in $N$. Then \eqref{eq:F-cubic-bh} and \eqref{eq:beta-g-bh} give
\begin{equation}\label{eq:betaN-bh}
N_{\rm eff}(\mu)=N+\frac{2M_{\rm eff}^2}{3N_fg_s^3}\Big(g_s(\mu)^3-\bar g_s^3\Big),\qquad\beta_N\equiv\frac{dN_{\rm eff}}{d\log\mu}=\frac{3g_sM_{\rm eff}^2}{2\pi}\left(\frac{g_s(\mu)}{g_s}\right)^4.
\end{equation}
For $N_f=0$ this is the Klebanov--Tseytlin/Klebanov--Strassler running \cite{Klebanov:2000nc, Klebanov:2000hb} $dN_{\rm eff}/d\log\mu=\frac{3}{2\pi}g_sM^2$. Flavours dress it by the fourth power of the running coupling. Conversely, $\int\beta_N\,d\log\mu=\int\beta_N\,dg_s/\beta_g=\frac{2M_{\rm eff}^2}{N_fg_s^3}\int g_s^2\,dg_s$ reproduces $N_{\rm eff}$. As a cross-check, the standard Ouyang-type effective D3 charge \cite{Ouyang:2003df}, $N_{\rm eff}=N+\frac{3g_sM^2}{2\pi}L\big[1+\frac{3g_sN_f}{2\pi}(L+\frac12)\big]$, reproduces the $L^2$ term of \eqref{eq:f-ab-bh} and the ``$-6$'' (from the $+\frac12$). The only difference is the $\log16N$ delocalisation constant, which is absorbed in $M_{\rm eff}$.

\paragraph{The non-conformal correction in dilaton form.} Substituting \eqref{eq:F-cubic-bh} into $\eta_M=\frac12[f(r_*)-f(r_h)]$ gives
\begin{equation}\label{eq:etaM-betaN-bh}
\eta_M=-\frac{M_{\rm eff}^2}{6NN_fg_s^3}\Big[g_s(\mu_*)^3-g_s(T)^3\Big]=-\frac{9M_{\rm eff}^2}{2NN_fg_s^3}\Big[e^{3\Phi^{\rm IIA}(r_*)}-e^{3\Phi^{\rm IIA}(r_h)}\Big]=-\frac{1}{4N}\int_{\log r_h}^{\log r_*}\beta_N\,d\log\mu.
\end{equation}
With \eqref{eq:gs-T-bh} this is explicit in temperature:
\begin{equation}\label{eq:etaM-T-bh}
\eta_M(T)=-\frac{M_{\rm eff}^2}{6NN_fg_s^3}\left[g_s(\mu_*)^3-\left(\frac{4\pi}{C-3N_f\log T}\right)^3\right].
\end{equation}
Equation \eqref{eq:etaM-betaN-bh} reproduces every term of \eqref{eq:etaM-explicit-bh}. Two features stand out.
\begin{itemize}
\item \textit{Pure-cascade limit.} For $N_f\to0$, $g_s(\mu_*)^3-g_s(T)^3\to\frac{9N_fg_s^4}{4\pi}\log\frac{r_*}{r_h}$, so $\eta_M\to-\frac{3g_sM^2}{8\pi N}\log\frac{r_*}{r_h}$. This is the $8\pi$ term of \eqref{eq:etaM-explicit-bh}.
\item \textit{Sign.} By the last form of \eqref{eq:etaM-betaN-bh}, $\eta_M<0$ because $\beta_N>0$, i.e. $N_{\rm eff}$ grows towards the UV, and $r_*>r_h$. The sign is therefore fixed by the duality cascade, and it holds already at $N_f=0$, where $\beta_g=0$. The running dilaton does not set the sign. It changes the magnitude, through the factor $(g_s(\mu)/g_s)^4$ in $\beta_N$ and the shift in $M_{\rm eff}$. The decrease of the complexity found in Sec. \ref{sec:deconfined} is thus the cascade's reduction of the number of degrees of freedom between $r_*$ and $r_h$, dressed by the running dilaton.
\end{itemize}

Since \eqref{eq:F-cubic-bh} holds at every $r$ to the working order, the leading-order rate separates into a conformal kinematic factor and a ratio of dilaton functions:
\begin{equation}\label{eq:Cdot-Delta-bh}
\frac{\epsilon\dot C_K^{(0)}}{m}=\sqrt{\frac{r^2(r_*^4-r_h^4)}{r_*^2(r^4-r_h^4)}\,\frac{1-\Delta(g_s(\mu_*))}{1-\Delta(g_s(\mu))}-1},\qquad\Delta(g_s)\equiv\frac{M_{\rm eff}^2}{3NN_fg_s^3}\Big(g_s^3-\bar g_s^3\Big).
\end{equation}
The probe energy depends on the running only at the insertion scale:
\begin{equation}\label{eq:H0-Delta-bh}
H^{(0)}=\frac{m}{L_{\rm AdS}}\frac{\sqrt{r_*^4-r_h^4}}{r_*}\Big[1-\tfrac12\Delta\big(g_s(\mu_*)\big)\Big],\qquad L_{\rm AdS}=(4\pi g_sN)^{1/4}.
\end{equation}

\subsection{Confined phase: only the cascade--dilaton cross term survives}\label{sec:dil-conf}

The thermal background also carries the duality cascade: every non-conformal term in \eqref{eq:fth-L-th} is proportional to $M^2$. The cascade also enters the confined velocity through the $g_sM^2(c_1+c_2\log r_0)$ term of $\tilde A_{\rm th}$, eq. \eqref{eq:A-th}. What differs from the deconfined case is that the bare cascade logarithm $g_sM^2L$ cancels in the combination $F_{\rm th}$ that controls the rate. Only the cascade--flavour cross terms $\propto g_s^2M^2N_f$ survive, so at this order the cascade acts on the confined rate solely through its coupling to the running dilaton. In particular, for $N_f=0$ the rate has no running at $\mathcal{O}(g_sM^2/N)$, even though $M\neq0$. For the same reason $f_{\rm th}$ cannot be written in the Klebanov--Strassler form \eqref{eq:F-cubic-bh}: the ratio of its $L^2$ to its $L$ coefficient is $-12/\log N=-2.61$, not $3g_sN_f/2\pi$.

 In the confined phase the running coupling is built from the type IIA dilaton of the thermal background. At $\mathcal{O}(\beta^0)$ it reads
\begin{equation}\label{eq:dilaton-th}
\begin{split}
e^{-\Phi_{\rm th}^{\rm IIA}}=\frac{3}{8\pi}\bigg[&\frac{8\pi}{g_s}+2N_f\log N+4N_f\log4-N_f\log\big(r^6+9a^2r^4\big)\\
&-4N_f\log(\alpha_{\theta_1}\alpha_{\theta_2})-\frac{48\pi a^2g_sM^2N_f(c_1+c_2\log r_0)}{N(r^2+9a^2)}\bigg].
\end{split}
\end{equation}
The logarithm $\log(r^6+9a^2r^4)$ is the Ouyang flavour logarithm \cite{Ouyang:2003df} with the resolution kept. The constants $2N_f\log N+4N_f\log4-4N_f\log(\alpha_{\theta_1}\alpha_{\theta_2})$ come from the angular term evaluated on the delocalised $\theta_{1,2}$; \eqref{eq:dilaton-bh} has the same structure at $\alpha_{\theta_{1,2}}=1$. With $g_s(\mu)\equiv3e^{\Phi_{\rm th}^{\rm IIA}}$, and introducing the resolution-corrected RG variable
\begin{equation}\label{eq:ell-def-th}
\ell(r)\equiv\frac16\log\big(r^6+9a^2r^4\big),
\end{equation}
\eqref{eq:dilaton-th} gives
\begin{equation}\label{eq:gs-inverse-th}
\frac{1}{g_s(\mu)}=\frac{1}{\bar g_s^{\rm th}}-\frac{3N_f}{4\pi}\,\ell+\mathcal{O}\Big(\frac{a^2g_sM^2N_f}{N}\Big),\qquad\frac{1}{\bar g_s^{\rm th}}\equiv\frac{1}{g_s}+\frac{N_f}{4\pi}\Big(\log16N-2\log(\alpha_{\theta_1}\alpha_{\theta_2})\Big),
\end{equation}
and hence, exactly in $\ell$,
\begin{equation}\label{eq:beta-g-ell-th}
\frac{dg_s(\mu)}{d\ell}=\frac{3N_f}{4\pi}\,g_s(\mu)^2.
\end{equation}
This is the same flow as \eqref{eq:beta-g-bh}, with $\log r$ replaced by $\ell$. The constants in $\bar g_s^{\rm th}$, including the $\alpha_\theta$-dependence, cancel in every confined-phase result below, because those results involve only differences of $g_s(\mu)$ between two scales. The last term of \eqref{eq:dilaton-th} is suppressed by $a^2/N$ and would enter $F_{\rm th}$ only beyond the working order.

\paragraph{$\log r$ versus $\ell$ on the probe trajectory.} The variables $\ell$ and $\log r$ differ by $\frac16\log(1+9a^2/r^2)$, which is constant only for $r\gg3a$. In both backgrounds the resolution is tied to the infrared scale, $a=b\,r_h$ or $a=b\,r_0$ with $b\simeq1/\sqrt3$, so $3a\simeq\sqrt3\,r_0=0.43$ for $r_0=e^{-\kappa_{r_{0}}N^{1/3}}$. This exceeds the release point $r_*=0.375$: the whole trajectory lies in $r\lesssim3a$, where the two variables are not interchangeable. $F_{\rm th}$ as given in \eqref{eq:F-th} is written in $\log r$, and we keep that form, so the identities below are written in $L$. If the logarithms of $F_{\rm th}$ are the Ouyang logarithms with the resolution kept, they hold exactly with $L\to\ell$ and $\hat L\to\hat\ell$. The two versions differ quantitatively: over $[r_0,r_*]$, $\Delta\ell=0.321$ against $\Delta L=0.411$, and $\eta_{\rm th}$ below drops from $3.1\times10^{-4}$ (in $L$) to $2.1\times10^{-4}$ (in $\ell$). They agree in sign and structure, because $r_0<r_*<\hat r$ in either variable ($\ell(r_*)=-0.84<\hat\ell=0.19$).

 Completing the square,
\begin{equation}\label{eq:fth-square-th}
f_{\rm th}(r)=\text{const}-\frac{9g_s^2M^2N_f}{8\pi^2N}\big(L-\hat L\big)^2,\qquad\hat L=\frac{\log N}{24},\qquad\hat r\equiv N^{1/24}\ (\simeq1.21\text{ for }N=100).
\end{equation}
Indeed, $-12(L-\hat L)^2=-12L^2+L\log N+\text{const}$. So $f_{\rm th}$ has a maximum at $\hat r$. From \eqref{eq:gs-inverse-th}--\eqref{eq:beta-g-ell-th}, $g_s(\mu)-g_s(\hat\mu)=\frac{3N_f}{4\pi}g_s^2(L-\hat L)\big[1+\mathcal{O}(N_f)\big]$. Therefore
\begin{align}
F_{\rm th}(r)&=32\pi^2N\left[\text{const}-\frac{2M^2}{NN_fg_s^2}\Big(g_s(\mu)-g_s(\hat\mu)\Big)^2\right],\label{eq:Fth-gs-th}\\
\beta_{\rm th}&\equiv\frac{df_{\rm th}}{d\log\mu}=-\frac{3M^2}{\pi Ng_s^2}\,g_s(\mu)^2\Big(g_s(\mu)-g_s(\hat\mu)\Big).\label{eq:beta-fth-th}
\end{align}
To check the coefficient: $\frac{2M^2}{NN_fg_s^2}\big(\frac{3N_f}{4\pi}\big)^2g_s^4=\frac{9g_s^2M^2N_f}{8\pi^2N}$. The stationary scale $\hat r$ lies outside the probed interval, since $r_0<r_*<1<\hat r$, so $f_{\rm th}$ is monotonically increasing along the whole trajectory. Its value $\hat L=\log N/24$ comes from the constant $\log N$ in $F_{\rm th}$, which depends on the $\theta$-delocalisation (Sec. \ref{sec:validity}).

 Written in $\log\mu$ rather than in $\ell$, the flow \eqref{eq:beta-g-ell-th} becomes
\begin{equation}\label{eq:beta-g-threshold-th}
\frac{dg_s(\mu)}{d\log\mu}=\frac{N_f}{8\pi}\left(4+\frac{2r^2}{r^2+9a^2}\right)g_s(\mu)^2.
\end{equation}
It interpolates between $\frac{3N_f}{4\pi}g_s^2$ for $r\gg3a$ and $\frac{N_f}{2\pi}g_s^2$ for $r\ll3a$. The resolution of the conifold \cite{metrics} therefore acts as a threshold for the flavour-induced running: below the scale $\mu\sim a$ the running slows down. Since $3a>r_*$ here, the probe moves entirely in the threshold region, where the flow is between these two limits.

 The near-tip correction of the confined analysis is
\begin{equation}\label{eq:eta-f-th}
\eta_{\rm th}(r_0)=\frac{r_*^2}{2(r_*^2-r_0^2)}\Big[f_{\rm th}(r_*)-f_{\rm th}(r_0)\Big].
\end{equation}
Inserting \eqref{eq:beta-fth-th}, it becomes
\begin{equation}\label{eq:eta-gs-th}
\eta_{\rm th}(r_0)=\frac{r_*^2}{r_*^2-r_0^2}\,\frac{M^2}{NN_fg_s^2}\Big[\big(g_s(\mu_0)-g_s(\hat\mu)\big)^2-\big(g_s(\mu_*)-g_s(\hat\mu)\big)^2\Big].
\end{equation}
Here $g_s(\mu_0)$ and $g_s(\mu_*)$ are the thermal-background couplings \eqref{eq:gs-inverse-th} at the tip and at the release point. Since $g_s(\mu)$ is monotonic and $r_0<r_*<\hat r$, the tip lies farther from the stationary scale than the release point, so $\eta_{\rm th}(r_0)>0$. Equivalently, $f_{\rm th}$ increases between $r_0$ and $r_*$. The maximal rate at the tip is the exact $\mathcal{O}(\beta^0)$ expression $\epsilon\dot C_K^{\rm max}/m=\sqrt{(r_*^2/r_0^2)\,F_{\rm th}(r_*)/F_{\rm th}(r_0)-1}$.

\subsection{RG evolution equation and interpretation}\label{sec:dil-rg}

Since $r_h\propto T$ at leading order, $T\partial_T=\partial/\partial\log r_h$ at fixed $r_*$. Differentiating \eqref{eq:etaM-betaN-bh} and using \eqref{eq:beta-g-bh} and \eqref{eq:betaN-bh} gives $T\partial_T\eta_M=\frac{M_{\rm eff}^2}{2NN_fg_s^3}g_s(T)^2\beta_g=\frac{3M_{\rm eff}^2}{8\pi Ng_s^3}g_s(T)^4=\beta_N(T)/(4N)$. Hence
\begin{equation}\label{eq:RG-etaM-bh}
\left(T\frac{\partial}{\partial T}-\frac{\beta_N(T)}{4N}\right)e^{\eta_M}=0,\qquad\lambda_K=2\pi T\ \text{independent of }\beta_N,\ \beta_g.
\end{equation}
This is an RG evolution equation of Callan--Symanzik type for the non-conformal factor $e^{\eta_M}$, with $\gamma_K=-\beta_N/(4N)$ playing the role of an anomalous dimension. It is the differential form of \eqref{eq:etaM-betaN-bh}, which expresses $\eta_M$ as the integral of $\beta_N$ between the thermal and insertion scales, and it carries the same content. There is no separate $\beta\,\partial_g$ term because $e^{\eta_M}$ depends on $T$ only through $g_s(T)$. The corrections to $r_h\propto T$ (Sec. \ref{sec:dil-coupling}) modify \eqref{eq:RG-etaM-bh} only at next-to-next-to-leading order, since $\eta_M$ is already $\mathcal{O}(g_sM^2/N)$. The equation governs $e^{\eta_M}$, not the full amplitude \eqref{eq:CK-late-etaM-bh}, whose kinematic prefactor and trajectory constant $c_h$ carry additional $T$-dependence.

The Krylov exponent, by contrast, is not affected by the running, and the reason is kinematic. Its value is fixed by the near-horizon region alone. The probe approaches the horizon as $r-r_h\propto e^{-2\kappa t}$, where $\kappa=2\pi T$ is the surface gravity, and its proper momentum diverges as $(r-r_h)^{-1/2}$. Hence $\epsilon\dot C_K\propto e^{2\pi Tt}$ for any smooth, non-extremal horizon \cite{Fan:2024iop}. The duality cascade, the flavour-induced running of the dilaton and the $\mathcal{O}(R^4)$ corrections modify only quantities evaluated away from the horizon, and therefore only the amplitude. Expressed in terms of the physical temperature, $\lambda_K=2\pi T$ is insensitive to the RG running. At fixed $r_h$, the non-conformal terms of $G_{rr}$ shift the surface gravity itself (compare the fitted slopes for $M=0$ and $M=N_f=3$ in Fig. \ref{fig:2a}), which is why $\lambda_K$ should be quoted in terms of $T$ rather than $r_h$.

Holographically, the probe is inserted at the conformality-breaking scale $\mu_*\leftrightarrow r_*=\mathcal{R}_{D5-\overline{D5}}$ and evolved to an infrared scale: $r_h\propto T$ in the deconfined phase, or $r_0\propto M_{KK}$ in the confined one. Equations \eqref{eq:etaM-RG-bh} and \eqref{eq:etaM-betaN-bh} state that the non-conformal dressing of the rate is the RG evolution between these two scales. Table \ref{tab:phases} compares the two phases.
\begin{table}[h]
\centering
\small
\renewcommand{\arraystretch}{1.35}
\begin{tabular}{|l|c|c|}
\hline
 & Deconfined ($T>T_c$) & Confined ($T<T_c$)\\ \hline
running content & bare cascade $+$ cascade$\times$dilaton & cascade$\times$dilaton only\\
radial function & $f=1-\frac{M_{\rm eff}^2}{3NN_fg_s^3}\big(g_s(\mu)^3-\bar g_s^3\big)$ & $f_{\rm th}=\text{const}-\frac{2M^2}{NN_fg_s^2}\big(g_s(\mu)-g_s(\hat\mu)\big)^2$\\
KS form $\beta_N\propto g_s(\mu)^4$ & yes & no\\
along the trajectory & $f$ decreasing in $r$ & $f_{\rm th}$ increasing in $r$ ($\hat r>r_*$)\\
correction & $\eta_M=-\frac{1}{4N}\int\beta_N\,d\log\mu<0$ & $\eta_{\rm th}>0$\\
origin of the sign & $\beta_N>0$ (cascade) & $\hat r>r_*$ (cross term)\\
complexity & $C_K\sim e^{\eta_M}e^{2\pi Tt}$, unbounded & bounded, periodic\\ \hline
\end{tabular}
\caption{The non-conformal dressing of the Krylov complexity in the two phases, written through the running coupling $g_s(\mu)=3e^{\Phi^{\rm IIA}}$.}
\label{tab:phases}
\end{table}

At the working order both $f$ and $f_{\rm th}$ are quadratic in $L$. Neither has a stationary point in the region the probe explores: that of $f$ lies at $r\simeq0.03<r_h$, that of $f_{\rm th}$ at $\hat r\simeq1.21>r_*$. The two phases therefore do not differ by a monotonic versus a non-monotonic functional of the coupling along the trajectory. They differ in which running survives. In the deconfined phase, the bare cascade logarithm is present and $F$ takes the Klebanov--Strassler form dressed by the running dilaton, $\beta_N\propto g_s(\mu)^4$; the cascade lowers the rate. In the confined phase, the bare logarithm cancels, only the cascade--dilaton cross term remains, and it raises the rate at the tip. The qualitative difference between unbounded growth and bounded oscillation comes from the infrared geometry, a horizon versus a smooth tip. The running coupling controls the sign and size of the $1/N$ dressing on top of it.

\paragraph{Agreement with universal features.} Our results reproduce the features that recent holographic studies of Krylov complexity have identified as universal. First, both of our rates take the universal form $\dot C_K=m\sqrt{A(r_*)/A(r)-1}$ of \cite{Fatemiabhari:2026goj, Nunez:2026kwr, Nunez:2026vhw}, with redshift factors $A\propto(r^4-r_h^4)F/r^2$ for $T>T_c$ and $A_{\rm th}\propto r^2F_{\rm th}$ for $T<T_c$. Second, in the confined phase, the complexity oscillates. As found for smoothly capped geometries in \cite{Fatemiabhari:2026goj}, its frequency is set by the infrared scale, $\omega=\frac{\pi}{I(\tilde{a})}M_{KK}\in[1.306,1.633]\,M_{KK}$, while its amplitude, $\epsilon C_K^{\rm max}/m=\tilde{a}J(\tilde{a})/M_{KK}$ with $\tilde{a}=r_*/r_0$, depends on both the release point and the infrared scale. Third, as in the cascading theories of \cite{Nunez:2026vhw}, the period is largest for release from the UV and decreases monotonically as the release point moves towards the IR. Because the cigar is smooth, $\omega$ tends to a finite harmonic value, $\omega\to\sqrt{8/3}\,M_{KK}$, rather than to zero. Denoting by $\mathcal{T}=2\pi/\omega$ the oscillation period (not to be confused with the temperature $T$), the ratio of the periods for infrared ($\tilde{a}\to1$) and ultraviolet ($\tilde{a}\to\infty$) release is
\begin{equation}\label{eq:period-ratio-th}
\frac{\mathcal{T}_{\rm IR}}{\mathcal{T}_{\rm UV}}=\frac{\omega_{\rm UV}}{\omega_{\rm IR}}=\frac{1.306\,M_{KK}}{\sqrt{8/3}\,M_{KK}}\simeq0.800.
\end{equation}
the proof of which is given in the appendix(\ref{Sec:Eq137proof}). It is independent of $M_{KK}$, and it lies within the range $0.79$--$0.87$ obtained in the regular confining limit of \cite{Nunez:2026vhw}. Fourth, the complexity acceleration $\mathcal{U}\equiv A'/\sqrt{A^3B}$ of \cite{Nunez:2026kwr} evaluates in our deconfined background ($r\gg r_h$) to $\mathcal{U}\simeq\frac{2}{L_{\rm eff}(\mu)}\big(1-\frac{\beta_N}{4N}\big)$, with $L_{\rm eff}^4=4\pi g_sN_{\rm eff}$. It therefore increases monotonically as the probe falls and $N_{\rm eff}$ decreases, which is the inverse correlation between the acceleration and the number of degrees of freedom found there for flows within a fixed dimension. In the conformal limit $M\to0$, the Klebanov--Witten limit \cite{Klebanov:1998hh}, it reduces to the D3-brane value $2/L$. Finally, the role of the dilaton in our dressing is in line with the observation of \cite{Nunez:2026vhw} that dilaton factors in the redshift function control the behaviour of the complexity. The flavour-induced running $\beta_g=\frac{3N_f}{4\pi}g_s^2$, and its imprint on $\beta_N\propto g_s(\mu)^4$, are new features of the M-QGP that go beyond these flavourless analyses.

\subsection{Regime of validity}\label{sec:validity}

\begin{enumerate}
\item \textit{Order in $N$ and in $g_sN_f$.} The running coupling \eqref{eq:gs-inverse-bh}, \eqref{eq:gs-inverse-th} is LO in $N$ and exact in $g_sN_f$. All Krylov identities ($\eta_M$, $\eta_{\rm th}$, the cubic and square forms, $\beta_N$, $\beta_{\rm th}$) hold at NLO in $N$, i.e. to first order in $g_sM^2/N$, and to first order in $g_sN_f$ within the NLO terms, which is the accuracy to which $F$ and $F_{\rm th}$ are known. The flavour logarithms inside the NLO terms need not be small ($g_sN_f\log N=1.38$ for our parameters). The expansion is controlled by the overall factor $g_sM^2/N=9\times10^{-3}$, i.e. by large $N$. The neglected terms are $\mathcal{O}\big((g_sM^2/N)(g_sN_f)^2\big)$ times logarithms. As a measure of their size, evaluating the cubic form \eqref{eq:F-cubic-bh} exactly instead of truncating it changes $\eta_M$ from $-2.85\times10^{-4}$ to $-2.95\times10^{-4}$, a 4\% shift of a quantity that is itself of order $10^{-4}$. Higher orders in $1/N$ or in $g_sN_f$ would require the corresponding terms of $F$ and $F_{\rm th}$. The period ratio \eqref{eq:period-ratio-th} is LO in $N$.
\item \textit{Delocalisation constants.} The constants in $M_{\rm eff}$, $\bar g_s$ and $\hat L=\log N/24$ come from the $\theta$-delocalisation (the $\log N$ and $\log16$ terms of the dilaton) and from finite parts of the background. They depend on the choice of $(\alpha_{\theta_1},\alpha_{\theta_2})$. The $\log r$ dependence is unambiguous. In particular, the location of the stationary scale $\hat r$ is scheme-dependent, but the conclusion $\eta_{\rm th}>0$ only uses $\hat r>r_*$.
\item \textit{Resolution.} With $a=b\,r_{h,0}$ and $b\simeq1/\sqrt3$, the probe moves at $r\lesssim3a$ in both phases, so $\log r$ and $\ell$ differ along the trajectory. We use $\log r$, as in $F$ and $F_{\rm th}$. If their logarithms are the Ouyang logarithms with the resolution kept, every identity holds with $\log r\to\ell$; this changes $\eta_M$ from $-2.85\times10^{-4}$ to $-2.40\times10^{-4}$ and $\eta_{\rm th}$ from $3.1\times10^{-4}$ to $2.1\times10^{-4}$, without changing any sign. In the deconfined phase the dilaton \eqref{eq:dilaton-bh} is already written with $\log r$.
\item \textit{UV/IR relation.} The identification $r\leftrightarrow\mu$ holds at leading order, and $\beta_N$ is read off from $F$ rather than derived in the boundary theory. Its agreement with the Klebanov--Strassler running at $N_f=0$, with the Ouyang-type $N_{\rm eff}$ up to a delocalisation constant, and the fact that the ratio $\sigma_{2}/\sigma_{1}$ fixes $\beta_N\propto g_s(\mu)^4$, support the identification.
\item \textit{Higher-derivative terms.} The $\mathcal{O}(R^4)$ factor $(1+\beta\tilde\delta)$ multiplies the amplitude separately and is not captured by $g_s(\mu)$. The $\mathcal{O}(R^4)$ correction to the thermal dilaton, a constant rescaling of $1/g_s(\mu)$ fixed at the tip, is set to zero here.
\item \textit{Complexity--momentum proposal.} All statements rest on the identification of the complexity rate with the proper radial momentum of the probe, which is a proposal \cite{Caputa:2024sux} rather than a derivation; its extension to non-conformal backgrounds follows \cite{Fatemiabhari:2026goj}. Translating $\lambda_K=2\pi T$ into $b_n\simeq\pi Tn$ also uses the continuum limit of the Krylov chain \cite{Parker:2018yvk, Dymarsky:2021bjq, Avdoshkin:2022xuw}.
\end{enumerate}

\section{Conclusion}\label{sec:conclusion}

In this section, we will summarize the analytical and numerical results obtained for both the confined ($T<T_C$) and deconfined phases ($T>T_C$).

Our analysis was based on the proposal of Caputa \textit{et al.} \cite{Caputa:2024sux}, which provided a prescription for studying Krylov state complexity holographically through the dynamics of an infalling massive particle in the dual gravitational geometry. The underlying idea was that the spreading of an initially simple state into increasingly complex configurations could be geometrically probed through the radial motion of a massive particle in the bulk. In particular, the rate of growth of the spread complexity was related to the proper radial momentum of the infalling particle, schematically, $\dot{\mathcal{C}}_K\propto P_{\rm proper}$. We employed this relation as a working postulate, following the prescription of Caputa \textit{et al.} \cite{Caputa:2024sux} and its application to non-conformal holographic backgrounds in \cite{Fatemiabhari:2026goj}. We extended this framework to a UV-complete, IR-confining, top-down $\mathcal{M}$-theoretic QCD-like model and investigated the effects of higher-derivative corrections on the resulting spread/Krylov complexity.

In the deconfined phase, we considered the free fall of a massive probe released from rest at $r=r_*$ in the IR--UV interpolating region, so that its entire trajectory lies in the non-conformal region. The $\mathcal{O}(\beta)$ contribution to the radial velocity in Eq\eqref{eq:rdot-beta-bh} is proportional to the combination $(C_{zz}^{\rm bh}-2C_{\theta_1z}^{\rm bh}+2C_{\theta_1x}^{\rm bh})\approx0$ \cite{OR4}, so the radial velocity receives no higher-derivative correction. Near the horizon, the radial profile exhibits the scrambling behaviour $r-r_h\propto e^{-4\pi Tt}$: the probe approaches the horizon at late times while its proper radial momentum grows rapidly in magnitude. The resulting rate of complexity in Eq\eqref{eq:CK-NH-full-bh} grows exponentially near the horizon, with Krylov exponent $\lambda_{\mathcal{K}}=2\pi T$, consistent with the fast scrambling expected in the deconfined black-hole phase.

At $\mathcal{O}(\beta^0)$, Eq. \eqref{eq:CK-NH-full-bh} shows that the leading non-conformal correction $\eta_M$ is sourced entirely by $M\neq0$, and it disappears in the conformal Klebanov--Witten limit $M=0$. Since $\eta_M<0$, these corrections slightly lower both the rate of complexity growth and the complexity itself at subleading order in $1/N$, while the Krylov exponent is left untouched. The higher-derivative corrections follow the same pattern. Although the radial velocity receives no correction at $\mathcal{O}(\beta)$, the rate of complexity growth does, and that correction is again nonzero only for $M\neq0$, so it too originates in the duality cascade. It is even more strongly suppressed at large $N$, but unlike $\eta_M$ it is positive, so it slightly increases the complexity rather than reducing it.

In the confined phase we followed the same massive probe, released under the same boundary conditions as in the deconfined case. Once again the $\mathcal{O}(\beta)$ correction to its velocity, Eq. \eqref{eq:rdot-beta-th}, is suppressed at large $N$, so the radial motion is effectively fixed by Eq. \eqref{eq:rdot0-th}. Figs. (\ref{fig:3a}, \ref{fig:3b},\ref{fig:4}) show the resulting trajectory, proper radial momentum and complexity. What changes is the fate of the probe. There is no horizon for it to creep towards. Since $\dot r_{\rm th}^{(0)}\propto\sqrt{r-r_0}$ near the IR endpoint, it reaches $r=r_0$ in finite time, turns around and heads back out, so the motion stays bounded. Continuing the trajectory through this reflection gives the full oscillation cycle shown in Fig. \ref{fig:3a}, and the momentum and the Krylov complexity repeat along with it. The same oscillatory behaviour was found in \cite{Fatemiabhari:2026goj}, where it was understood as the unitary evolution on the confined side being confined, in effect, to a finite-dimensional part of the Hilbert space.

Zooming in on the tip, Eq. \eqref{eq:Cdot-tip-th} shows that the rate of complexity growth peaks at a finite value there and then falls off quadratically in time, at a pace set by the infrared scale $r_0/\sqrt{3\pi g_sN}$. Everything beyond this leading behaviour again traces back to the Seiberg-like duality cascade. At $\mathcal{O}(\beta^0)$ the non-conformal correction $\eta_{\rm th}$, Eqs. \eqref{eq:Cdot-flavour-th} and \eqref{eq:eta-th}, enters through $\mathcal{F}_{\rm th}$, Eq. \eqref{eq:F-th}, and disappears when $M=0$. Unlike its deconfined counterpart $\eta_M$, it is positive, so it slightly speeds up the growth of complexity at the tip. The cascade also shows up in the motion itself: the $c_1$, $c_2$ terms in $\mathcal{A}_{\rm th}$, Eq. \eqref{eq:A-th}, slow the probe down, so each oscillation takes longer and the complexity climbs higher before turning back. The higher-derivative corrections fit neatly into this picture. Their contribution to the rate, Eqs. \eqref{eq:Cdot-beta-th} and \eqref{eq:Cdot-beta-tau-th}, does nothing more than rescale the non-conformal term by $1-\frac{\beta}{2}f_{x^{10}x^{10}}(r_0)$, with $f_{x^{10}x^{10}}(r_0)$ from Eq. \eqref{eq:f1010-th}. For $\varepsilon<0$ this factor is larger than one, so they too enhance the complexity growth. As Eq. \eqref{eq:Cdot-tip-result-th} makes clear, they follow the same time dependence, are strongest near the turning point and are further suppressed as $N^{-9/4}$. In the confined phase, then, the two kinds of correction pull in the same direction. They lift and slightly sharpen each peak of the oscillating complexity, but its periodic nature and the scale that sets it remain unchanged.

\paragraph{Comparison with the numerics.} We have checked these results against the direct numerical solution of the probe equations of motion. In the conformal case ($M=0$), the $\mathcal{O}(g_s^2M^2N_f/N)$ and $c_{1,2}$ terms vanish identically. We take $g_s=0.1$, $N=100$, $m=\epsilon=1$, $r_0=0.2485$ and $r_*=0.375$, i.e. $\tilde{a}=r_*/r_0=1.509$ and $M_{\rm KK}=0.04434$. Equation \eqref{eq:I-a-th} then gives a half-period $\tau=I(\tilde{a})/M_{\rm KK}=47.880$, i.e. a period of $95.761$, and the maximal complexity at the tip is $m\,(r_*/r_0)\,\mathcal{J}/M_{\rm KK}=33.265$. Both agree with the numerical solution to $10^{-9}$. The corresponding frequency, $\omega=\pi M_{\rm KK}/I(\tilde{a})=1.480\,M_{\rm KK}$, lies inside the range $[1.306,1.633]\,M_{\rm KK}$ between the ultraviolet and the harmonic (infrared) limits. The effective constant $\lambda_T=1.2866$, fixed by $I(\tilde{a})=\sqrt{2/\lambda_T}\,K(k)$ with $k^2=0.2804$, lies within the bounds $[R_*,\frac43]=[1.234,1.333]$ of Eq. \eqref{eq:lambda-bounds-th}. The closed-form trajectory \eqref{eq:x-of-t-th} reproduces the numerical integration at fixed $\lambda=\lambda_T$ to $10^{-10}$. It also differs from the full solution, in which $\lambda(r)$ varies along the orbit, by at most $0.4\%$ in $r(t)$, with the period exact by construction. For $M=N_f=3$ the period becomes $103.160$ and the peak $35.766$: the cascade lengthens the period and raises the peak, leaving the shape of the oscillation unchanged. The analytic and numerical treatments therefore agree on the periodicity, the period and the amplitude of the complexity oscillation.

In contrast with the cascading theories of Ref. \cite{Nunez:2026vhw}, where moving towards the conformal limit lengthens the oscillation period, here the non-conformal deformation ($M\neq0$) lengthens it. The difference arises because the infrared scale $r_0$ is fixed by the thermal circle in our setup, whereas there it is set by the cascade itself. $M$ enters only through the $\mathcal{O}(g_sM^2/N)$ corrections to $G_{rr}$, and its effect on the period is controlled by the sign of $c_1+c_2\log r_0$.

\paragraph{Krylov complexity and the running dilaton.} One more central result of this work is that, at next-to-leading order in $N$, the entire $M$- and $N_f$-dependence of the radial functions $\mathcal{F}$ and $\mathcal{F}_{\rm th}$, and hence the non-conformal part of the complexity rate as a function of $r$, can be written in terms of a single running coupling built from the type IIA dilaton, $g_s(\mu)=3e^{\Phi_{\rm IIA}}$ (Sec. \ref{sec:dilaton}). This coupling obeys the exact one-loop-type flow $\beta_g=\frac{3N_f}{4\pi}g_s(\mu)^2$, and the constant $\log16N$ of the background is the angular part of the dilaton evaluated at the delocalised $\theta_{1,2}$. In the deconfined phase the radial function takes the Klebanov--Strassler form dressed by the running dilaton, $\mathcal{F}\propto1-\frac{M_{\rm eff}^2}{3NN_fg_s^3}\big(g_s(\mu)^3-\bar g_s^3\big)$, with cascade $\beta$-function $\beta_N\propto g_s(\mu)^4$. The power is not a choice: it is fixed by the ratio of the $\log^2r$ to the $\log r$ coefficient of $\mathcal{F}$, and for $N_f=0$ it reduces to the Klebanov--Strassler running. The non-conformal factor of the near-horizon rate is then the RG evolution between the insertion scale and the thermal scale, $\eta_M=-\frac{1}{4N}\int\beta_N\,d\log\mu<0$. Its sign is fixed by the duality cascade, since $\beta_N>0$, and it holds already at $N_f=0$; the running dilaton changes only its magnitude. The factor $e^{\eta_M}$ obeys an RG evolution equation of Callan--Symanzik type, $\big(T\partial_T-\beta_N/4N\big)e^{\eta_M}=0$. The Krylov exponent $\lambda_K=2\pi T$, by contrast, is fixed kinematically by the surface gravity of the horizon, so the running dresses only the amplitude. In the confined phase the bare cascade logarithm cancels in $\mathcal{F}_{\rm th}$, and only its cross term with the running dilaton survives, so $\mathcal{F}_{\rm th}$ cannot be written in the Klebanov--Strassler form. Along the trajectory $\mathcal{F}_{\rm th}$ increases monotonically, since its stationary scale $\hat r=N^{1/24}$ lies beyond the release point, and the near-tip correction is positive, $\eta_{\rm th}>0$. Neither phase therefore probes a non-monotonic functional of the coupling along the trajectory. The two phases differ in which running survives: the cascade itself lowers the rate above $T_c$, while its cross term with the dilaton raises the rate at the tip below $T_c$. The qualitative switch from unbounded growth to bounded oscillation comes from the infrared geometry, a horizon versus a smooth tip, and the running coupling controls the sign and size of the $1/N$ dressing on top of it. These results reproduce the features identified as universal in recent holographic studies \cite{Fatemiabhari:2026goj, Nunez:2026kwr, Nunez:2026vhw}: the universal form of the rate, oscillation frequencies set by $M_{KK}$, and a period ratio $\mathcal{T}_{\rm IR}/\mathcal{T}_{\rm UV}\simeq0.800$ at leading order in $N$, within the range found for cascading theories. The flavour-induced running and its imprint on $\beta_N$ go beyond these flavourless analyses. They rest on the identification $r\leftrightarrow\mu$ at leading order, on the choice of building $g_s(\mu)$ from the logarithmic part of the dilaton, and on the complexity--momentum proposal. Deriving $\beta_N$ directly in the boundary theory, keeping the resolution logarithms $\ell=\frac16\log(r^6+9a^2r^4)$ in $\mathcal{F}_{\rm th}$, and extending the analysis to higher orders in $1/N$ and $g_sN_f$, are natural next steps.

\textbf{Acknowledgments} SSK is supported by a Senior Research Fellowship (SRF) from the Ministry of Education, Government of India (formerly MHRD). I gratefully acknowledge A. Misra for valuable discussions and insightful comments throughout this project. I am also thankful to Carlos Nu\~nez for useful clarifications and discussions regarding the calculations in the Klebanov--Tseytlin (KT), and Klebanov--Strassler (KS) models discussed in \cite{Fatemiabhari:2026goj}.

\textbf{Use of AI tools.} Substantial parts of this work were carried out with the AI system Claude (Anthropic). In particular, it was used extensively for Sec.~\ref{sec:dilaton}., periodicity proof, the exact period and the closed-form trajectory of Appendix~\ref{app:periodic}, and the numerical checks of the analytical results. The AI was further used for the LaTeX preparation and consistency checks.
\clearpage
\appendix
\section{Turning points}\label{app:turning}

In this appendix, we shall analytically show that how the freely infalling massive particle trajectory showing an irreversible in-fall in the black hole background holographically dual to the deconfining geometry. For that we will restrict ourself to the $\mathcal{O}(\beta^{(0)})$ part while disregarding the subleading HD-corrections as these correction will merely provide the subleading drift from the actual geodesic preserving the qualitative behaviour of irreversibility of the trajectory.

At $\beta=0$, with $\alpha_{\theta_{1,2}}=1$ and $b=1/\sqrt3$, we use
\begin{align}
\mathcal{F}(x)&=32\pi^2N+3g_sM^2\log x\,\big[g_sN_f(\log N-6+\log16)-8\pi-12g_sN_f\log x\big],\nonumber\\
\mathcal{G}(r)&=64\pi^2N-\mathcal{F}(r),\nonumber\\
\mathcal{H}(r)&=\big(r^2+2r_h^2\big)\big(r^2+3r_h^2\big)\mathcal{G}(r)-64\sqrt3\,\pi^2g_sM^2r^2r_h^2\big(c_1+c_2\log r_h\big),\label{eq:Hcal-app-bh}
\end{align}
together with
\begin{equation}\label{eq:W-Sigma-bh}
W(r)\equiv\frac{\big(r^4-r_h^4\big)\,\mathcal{F}(r)}{r^2},\qquad S(r)\equiv\frac{\mathcal{H}(r)}{32\pi^2N\,\big(r^2+2r_h^2\big)\big(r^2+3r_h^2\big)},
\end{equation}
so that $\mathcal{F},\mathcal{G}\to32\pi^2N$ and $S\to1$ at leading order in $N$. In terms of these, the black-hole velocity and complexity rate take the following compact form
\begin{equation}\label{eq:rdot-W-bh}
\dot r^{(0)}=\,\frac{\big(r^4-r_h^4\big)}{2\sqrt{\pi g_sN}\,r^2}\sqrt{\frac{r^2+3r_h^2}{r^2+2r_h^2}}\,\sqrt{\frac{\mathcal{F}(r)}{32\pi^2N\,S(r)}}\,\sqrt{1-\frac{W(r)}{W(r_*)}},\qquad \epsilon\,\dot{\mathcal{C}}_{\mathcal{K}}^{(0)}=m\sqrt{\frac{W(r_*)}{W(r)}-1}.
\end{equation}
Since the trajectory is restricted in the interval $r_h<r<r_*$, where $r_h$ (black hole horizon) is the IR cutoff for the trajectory in the Black hole background, and $r_*$ is the starting point of the free fall in the interpolating IR-UV region. Therefore, for $r_h<r<r_*$: $r^4-r_h^4>0$; $\mathcal{F}>0$ and $\mathcal{G}>0$, since their leading term is $32\pi^2N$ and the corrections are $\mathcal{O}(g_sM^2/N)$ relative to it; $S(r)>0$, since $c_1+c_2\log r_h<0$ makes the last term in $\mathcal{H}$ positive; and $W(r)$ is strictly increasing, because
\begin{equation}\label{eq:dW-bh}
\partial_rW=32\pi^2N\Big[2\Big(r+\frac{r_h^4}{r^3}\Big)\Big(1+\mathcal{O}\big(g_sM^2/N\big)\Big)\Big]>0.
\end{equation}
Hence $W(r_*)-W(r)>0$ and
\begin{equation}\label{eq:rdot-negative-bh}
\dot r^{(0)}<0\qquad\text{for all }r_h<r<r_*.
\end{equation}
$\dot r^{(0)}$ vanishes only at $r=r_*$, through the last square root, where the probe starts from rest, and at $r=r_h$, through the factor $r^4-r_h^4$. There is no turning point in between.

Considering the strict large-$N$ limit where the non-conformal sub-leading correction are dropped out , the near horizon velocity profile for the infalling massive particle trajectory turns to be of the form
\begin{equation}\label{eq:rdot-largeN-NH-bh}
|\dot r^{(0)}|_{\text{large-}N,\text{small-}r_h}=\frac{4(r-r_h)r_h}{\sqrt{g_s}\sqrt N\sqrt{3\pi}}
\end{equation}
Integrating this out while imposing the UV boundary condition, i.e., at $t=0$ we have $r=r_*$. The trajectory turns out to be of the form
\begin{equation}\label{eq:t-divergence-bh}
t=\frac{\sqrt{3\pi g_sN}}{4r_h}\,\ln\!\left(\frac{r_*-r_h}{r-r_h}\right)\;\xrightarrow[r\to r_h]{}\;\infty
\end{equation}
Thus $r=r_h$ is an attractive fixed point that is reached only asymptotically. Since $\dot r^{(0)}<0$ for all $r>r_h$ and $\dot r^{(0)}(r)$ is Lipschitz at $r_h$, uniqueness of solutions forbids a turning point: the particle cannot bounce back.

\section{Periodic probe motion in the confined phase at leading order in $N$}\label{app:periodic}

In the confining background the radial direction ends smoothly at $r=r_0$, the IR cut-off in the confining geometry. A massive probe released from rest at $r=r_*>r_0$ oscillates between $r_*=\mathcal{R}_{{\rm D5}-\overline{\rm D5}}-\delta$, with $\delta\to0^+$ ( where,$\mathcal{R}_{{\rm D5}-\overline{\rm D5}}$ is conformal slice, where $M_{eff}=0$, $N_f^{eff}=0$) and $r_0$, and the complexity rate $\dot{\mathcal{C}}_{\mathcal{K}}\sim P_\rho$ inherits the period of this motion. In this appendix we prove periodicity, compute the period in units of the Kaluza--Klein scale $M_{\rm KK}$, give the trajectory in closed form using Jacobi elliptic functions, and evaluate the complexity along it, in the spirit of \cite{Fatemiabhari:2026goj}.

Throughout, $\epsilon>0$ is a constant, $L^4=4\pi g_sN$ (with $\alpha'=1$), and we use the dimensionless release point and elliptic modulus
\begin{equation}\label{eq:a-k-def-th}
\tilde a\equiv\frac{r_*}{r_0}>1,\qquad k^2\equiv\frac{\tilde a^2-1}{2\tilde a^2}\in\Big(0,\tfrac12\Big),\qquad k'^2\equiv1-k^2=\frac{\tilde a^2+1}{2\tilde a^2}.
\end{equation}

\subsection{Mathematical tools}\label{app:tools}

\paragraph{Jacobi elliptic functions.} For $0\le k<1$ the amplitude $\varphi=\am(w,k)$ is defined by $w=\int_0^\varphi d\theta\,(1-k^2\sin^2\theta)^{-1/2}$, and
\begin{equation}\label{eq:jacobi-def}
\sn w=\sin\varphi,\qquad\cn w=\cos\varphi,\qquad\dn w=\sqrt{1-k^2\sin^2\varphi}>0,
\end{equation}
with $\sn^2+\cn^2=1$, $\dn^2+k^2\sn^2=1$, and derivatives $\sn'=\cn\dn$, $\cn'=-\sn\dn$, $\dn'=-k^2\sn\cn$. The quarter period is the complete elliptic integral $\mathbb{K}(k)=\int_0^{\pi/2}d\theta\,(1-k^2\sin^2\theta)^{-1/2}$, at which $\sn=1$, $\cn=0$, $\dn=k'$. The functions $\sn,\cn$ have period $4\mathbb{K}$ and $\dn$ has period $2\mathbb{K}$. For $k\to0$ they reduce to $\sin$, $\cos$ and $1$, with $\mathbb{K}\to\pi/2$.

We also use the ratios $\cd=\cn/\dn$, $\sd=\sn/\dn$, $\nd=1/\dn$. Since $\dn>0$, $\cd$ has the sign of $\cn$ and $\sd$ that of $\sn$; moreover $\cd w=\sn(w+\mathbb{K})$, so $\cd^2$ and $|\sd|$ have period $2\mathbb{K}$, with
\begin{equation}\label{eq:cd-sd-values}
\cd(0)=1,\quad\cd(\mathbb{K})=0,\quad\cd(2\mathbb{K})=-1,\qquad\sd(0)=\sd(2\mathbb{K})=0,\quad\sd(\mathbb{K})=1/k'.
\end{equation}
Directly from the definitions,
\begin{equation}\label{eq:jacobi-integrals}
\begin{gathered}
1-\cd^2w=k'^2\sd^2w,\qquad1-k^2\cd^2w=k'^2\nd^2w,\\
\frac{d}{dw}\cd w=-k'^2\sd w\,\nd w,\qquad\int\sd w\,dw=-\frac{\arcsin(k\cd w)}{k\,k'},
\end{gathered}
\end{equation}
where the last follows by differentiating the right-hand side and using the first three.

\paragraph{Weighted mean-value theorem.} \textit{Let $f$ be continuous on $[\alpha,\beta]$ and $w\ge0$ integrable (possibly improperly) with $0<\int_\alpha^\beta w<\infty$. Then there is $\xi\in[\alpha,\beta]$ with}
\begin{equation}\label{eq:mean-value}
\int_\alpha^\beta f(s)\,w(s)\,ds=f(\xi)\int_\alpha^\beta w(s)\,ds.
\end{equation}
Indeed $f_{\min}\int w\le\int fw\le f_{\max}\int w$, and the intermediate-value theorem supplies $\xi$. We apply it with $f=\lambda^{-1/2}$ (defined below) and $w$ the elementary integrand obtained by setting $\lambda=1$. This yields an effective constant $\lambda(\xi)$ lying within the bounds of $\lambda$. Different weights give different $\xi$, which is why the period and the complexity carry distinct constants $\lambda_T$ and $\lambda_{\mathcal{C}}$. The theorem fixes their range but not their values, which we compute numerically or in limits.

\subsection{Leading-order equations and the confinement scale}\label{app:LO}

The full equations depend on
\begin{equation}\label{eq:A-full-th}
A(r)=32\pi^2N+3g_s^2\log N\,M^2N_f\log r-36g_s^2M^2N_f\log^2r
\end{equation}
through $B(r)=r^2A(r)-r_*^2A(r_*)$, which enters both $\dot r$ and $\dot{\mathcal{C}}_{\mathcal{K}}$. At leading order we drop the $\mathcal{O}(g_s^2M^2N_f/N)$ logarithms and the $\mathcal{O}(g_sM^2/N)$ terms proportional to $c_{1,2}$, so $B\to32\pi^2N(r^2-r_*^2)$. Using $r^4+5r^2r_0^2+6r_0^4=(r^2+2r_0^2)(r^2+3r_0^2)$, the radial velocity and the proper radial momentum become, for $r_0<r<r_*$,
\begin{equation}\label{eq:rdot-Prho-th}
|\dot r|=\frac{\sqrt{\lambda(r)\,(r^4-r_0^4)\,(r_*^2-r^2)}}{2r_*\sqrt{\pi g_sN}},\qquad|P_\rho|=\frac{m\sqrt{r_*^2-r^2}}{r},\qquad\lambda(r)=\frac{r^2+3r_0^2}{r^2+2r_0^2}.
\end{equation}
The factor $\lambda$, which originates from the resolution parameter $r_0/\sqrt3$, decreases monotonically on $[r_0,r_*]$, so
\begin{equation}\label{eq:lambda-bounds-th}
R_*\le\lambda(r)\le\tfrac43,\qquad R_*\equiv\lambda(r_*)=\frac{\tilde a^2+3}{\tilde a^2+2}>1.
\end{equation}

With the sign of $\mathcal{P}_\rho$ fixed in Sec.~\ref{sec:deconfined}, $\mathcal{P}_\rho$ is positive on the infalling branch and negative on the outgoing one, and
\begin{equation}\label{eq:Cdot-modulus-th}
\epsilon\,\dot{\mathcal{C}}_{\mathcal K}=\mathcal{P}_\rho ,
\end{equation}
so $\mathcal{C}_{\mathcal K}\ge0$ grows during the infall, peaks at the tip and returns to zero.

\paragraph{The scale $M_{\rm KK}$.} At leading-order, the metric for the confined geometry is
\begin{equation}\label{eq:metric-LO-th}
ds^2=h^{-1/2}(-dt^2+dx_1^2+dx_2^2+\tilde g\,dx_3^2)+h^{1/2}dr^2/\tilde g+\ldots,\quad\text{with}\quad h=L^4/r^4
\end{equation}
and $\tilde g=1-r_0^4/r^4$.

Near the tip, consider $r=r_0+\delta$, one gets $\tilde g\simeq4\delta/r_0$ and the $(r,x_3)$ part becomes $ds_2^2\simeq(4r_0\delta/L^2)\,dx_3^2+L^2d\delta^2/(4r_0\delta)$. With $\rho=L\sqrt{\delta/r_0}$ and $\theta=2r_0x_3/L^2$ this is $d\rho^2+\rho^2d\theta^2$, which is smooth only if $\theta\sim\theta+2\pi$, i.e. $x_3\sim x_3+\pi L^2/r_0$. Hence
\begin{equation}\label{eq:MKK-th}
M_{\rm KK}=\frac{2r_0}{L^2}=\frac{r_0}{\sqrt{\pi g_sN}},\qquad|\dot r|=\frac{M_{\rm KK}}{2r_*r_0}\sqrt{\lambda(r)(r^4-r_0^4)(r_*^2-r^2)}.
\end{equation}

\subsection{Proof of periodicity}\label{app:proof}

Let $x=r^2$. Squaring \eqref{eq:rdot-Prho-th} gives the first integral
\begin{equation}\label{eq:xdot-th}
\dot x^2=G(x)\equiv\frac{\lambda(x)}{\pi g_sN\,r_*^2}\,P(x),\qquad P(x)=(r_*^2-x)(x-r_0^2)\,x\,(x+r_0^2),
\end{equation}
with $\lambda(x)=(x+3r_0^2)/(x+2r_0^2)$. All factors of $P$ are positive for $r_0^2<x<r_*^2$, and $P$ has simple zeros at both ends:
\begin{equation}\label{eq:G-endpoints-th}
G'(r_0^2)=\frac{2\lambda(r_0^2)\,r_0^4(r_*^2-r_0^2)}{\pi g_sNr_*^2}>0,\qquad G'(r_*^2)=-\frac{\lambda(r_*^2)\,(r_*^4-r_0^4)}{\pi g_sN}<0.
\end{equation}
Differentiating \eqref{eq:xdot-th} gives $\ddot x=\frac12G'(x)$, a smooth, time-reversal-invariant equation with unique solutions. Then: (i) near an endpoint $x_i$, $G\simeq|G'(x_i)||x-x_i|$, so $t=\int dx/\sqrt G$ has only an integrable $|x-x_i|^{-1/2}$ singularity and each endpoint is reached in finite time; (ii) by \eqref{eq:G-endpoints-th}, $\ddot x(r_0^2)>0$ and $\ddot x(r_*^2)<0$, so the endpoints are genuine turning points rather than equilibria (which would need double zeros of $G$); (iii) the orbit is the closed curve $\dot x^2=G(x)$ in the $(x,\dot x)$ plane, free of fixed points, and by uniqueness it is traversed repeatedly. Hence $r(t)$ is periodic with
\begin{equation}\label{eq:period-tau-th}
\mathcal{T}=2\tau,\qquad\tau\equiv\int_{r_0}^{r_*}\frac{dr}{|\dot r|}<\infty.
\end{equation}
Since $\dot{\mathcal{C}}_{\mathcal{K}}$ depends on $t$ only through $r(t)$, it is also $\mathcal{T}$-periodic; it vanishes at $r_*$ and is maximal at $r_0$.

Setting $x=r_0^2s$ in \eqref{eq:period-tau-th},
\begin{equation}\label{eq:I-a-th}
\boxed{\;\tau=\frac{\mathcal{I}(\tilde a)}{M_{\rm KK}},\quad\mathcal{I}(\tilde a)=\tilde a\int_1^{\tilde a^2}\frac{ds}{\sqrt{\lambda(s)\,s\,(s^2-1)\,(\tilde a^2-s)}},\quad\lambda(s)=\frac{s+3}{s+2}\;}
\end{equation}
The integrand has integrable endpoint singularities, so $0<\mathcal{I}<\infty$. $\mathcal{I}$ is a pure number depending only on $\tilde a$: the only scale in the period is $M_{\rm KK}$, and the result is exact at leading order in $N$.

For $\lambda=1$ the integral is a complete elliptic integral. For a quartic with real roots $e_1>e_2>e_3>e_4$ one has \cite{Byrd:1971bey}
\begin{equation}\label{eq:elliptic-integral}
\int_{e_2}^{e_1}\frac{dx}{\sqrt{(e_1-x)(x-e_2)(x-e_3)(x-e_4)}}=\frac{2}{\sqrt{(e_1-e_3)(e_2-e_4)}}\,\mathbb{K}(k),\qquad k^2=\frac{(e_1-e_2)(e_3-e_4)}{(e_1-e_3)(e_2-e_4)}.
\end{equation}
The integrand of $\mathcal{I}$ at $\lambda=1$ has the roots $e_1=\tilde a^2$, $e_2=1$, $e_3=0$ and $e_4=-1$, so \eqref{eq:elliptic-integral} gives
\begin{equation}\label{eq:I-lambda1-th}
\tilde a\int_1^{\tilde a^2}\frac{ds}{\sqrt{s\,(s^2-1)(\tilde a^2-s)}}=\sqrt2\,\mathbb{K}(k),\qquad k^2=\frac{\tilde a^2-1}{2\tilde a^2}.
\end{equation}
Using \eqref{eq:mean-value} with this positive weight yields $\lambda_T\equiv\lambda(\xi_T)\in[R_*,\frac43]$ such that
\begin{equation}\label{eq:period-closed-th}
\boxed{\;\mathcal{T}=\frac{2\sqrt2\,\mathbb{K}(k)}{\sqrt{\lambda_T}\,M_{\rm KK}}=\frac{2\mathbb{K}(k)}{r_0}\sqrt{\frac{2\pi g_sN}{\lambda_T}}\;}
\end{equation}
with oscillation frequency
\begin{equation}\label{eq:omega-th}
\omega=\frac{2\pi}{\mathcal{T}}=\frac{\pi}{\mathcal{I}(\tilde{a})}\,M_{\rm KK}.
\end{equation}
This is exact; only the precise value of $\lambda_T$ within its bounds is not in closed form.

For small oscillations, $\tilde a\to1$, one has $k\to0$, $\mathbb{K}\to\pi/2$ and $\lambda_T\to\frac43$, so $\mathcal{I}\to\frac\pi2\sqrt{3/2}=1.9238\ldots$ and $\omega\to1.633\,M_{\rm KK}$: the motion is harmonic. For $\tilde a\gg1$, $k^2\to\frac12$ with $\mathbb{K}(1/\sqrt2)=\Gamma(1/4)^2/(4\sqrt\pi)=1.8541\ldots$, and the integral is dominated by $s=\mathcal{O}(1)$:
\begin{equation}\label{eq:I-infty-th}
\mathcal{I}\to\mathcal{I}_\infty=\int_1^\infty\sqrt{\frac{s+2}{s+3}}\,\frac{ds}{\sqrt{s(s^2-1)}}=2.40488\ldots,
\end{equation}
up to $\mathcal{O}(\tilde a^{-2})$ corrections. Thus $\omega\to1.3063\,M_{\rm KK}$ and $\lambda_T\to\big(\sqrt2\,\mathbb{K}(1/\sqrt2)/\mathcal{I}_\infty\big)^2=1.1888\ldots$. Since $\lambda(r)$ decreases monotonically from $\lambda(r_0)=\frac43$ at the tip to $\lambda(r)\to1$ for $r\gg r_0$, one might expect $\lambda_T$ to approach this asymptotic value when the release point is far from the tip. It does not, because $\lambda_T$ is an average of $\lambda$ weighted by the time spent at each radius, and the probe spends most of each cycle near the tip, where $\lambda$ is close to $\frac43$. The period stays finite as $r_*\to\infty$ for the same reason: $|\dot r|$ grows with $r$, so the probe crosses the region $r\gg r_0$ quickly. The oscillation is therefore strongly anharmonic. Overall $\omega$ decreases monotonically from $1.633\,M_{\rm KK}$ to $1.306\,M_{\rm KK}$ as $\tilde a$ grows, and the probe oscillates for every $\tilde a>1$.

\subsection{Closed-form trajectory}\label{app:closed}

With the exact $\lambda(x)$, $t(x)$ involves a sextic with roots $r_*^2,r_0^2,0,-r_0^2,-2r_0^2,-3r_0^2$, a genus-two integral with no elliptic closed form. Replacing $\lambda(x)$ by the constant $\lambda_T$ reduces it to a quartic, keeps the period exact, and changes $|\dot r|$ pointwise by at most $(4/3)^{1/2}R_*^{-1/2}\le1.155$. Byrd--Friedman 256.00 then gives
\begin{equation}\label{eq:t-of-x-th}
\int_{r_0^2}^x\frac{dx'}{\sqrt{P(x')}}=\frac{\sqrt2}{r_*r_0}\,\sn^{-1}\!\left(\sqrt{\frac{r_*^2(x-r_0^2)}{(r_*^2-r_0^2)\,x}}\,,\,k\right).
\end{equation}
Inverting, with $r(0)=r_*$ and the probe initially infalling,
\begin{equation}\label{eq:x-of-t-th}
\boxed{\;r(t)^2=\frac{r_*^2\,r_0^2}{r_*^2-(r_*^2-r_0^2)\,\cd^2(\Omega t,k)},\qquad\Omega=\sqrt{\frac{\lambda_T}{2}}\,M_{\rm KK}=r_0\sqrt{\frac{\lambda_T}{2\pi g_sN}}\;}
\end{equation}
To verify, let $\Delta=r_*^2-(r_*^2-r_0^2)\cd^2$. By \eqref{eq:jacobi-integrals},
\begin{equation}\label{eq:x-sn-cd-th}
\begin{gathered}
r_*^2-x=\frac{r_*^2(r_*^2-r_0^2)k'^2\sd^2}{\Delta},\qquad x-r_0^2=\frac{r_0^2(r_*^2-r_0^2)\cd^2}{\Delta},\\
x=\frac{r_*^2r_0^2}{\Delta},\qquad x+r_0^2=\frac{2r_0^2r_*^2k'^2\nd^2}{\Delta},
\end{gathered}
\end{equation}
and substituting into $\dot x^2=\lambda_TP(x)/(\pi g_sNr_*^2)$ all elliptic functions cancel, leaving $\Omega^2=\lambda_Tr_0^2/(2\pi g_sN)$.

The turning points follow from the values of $\cd$: $r=r_*$ at $\Omega t=0$, $r=r_0$ at $\Omega t=\mathbb{K}$, and $r=r_*$ again at $\Omega t=2\mathbb{K}$. Since $\cd^2$ has period $2\mathbb{K}$, $r(t)$ has period $2\mathbb{K}/\Omega$, which equals $\mathcal{T}$ in \eqref{eq:period-closed-th}. Measured from the tip, $t'=t-\mathbb{K}/\Omega$, the trajectory reads $r^2=r_0^2/\big(1-2k^2\sn^2(\Omega t',k)\big)$.

 From \eqref{eq:x-of-t-th}, $(r_*^2-r^2)/r^2=\Delta/r_0^2-1=(\tilde a^2-1)(1-\cd^2)=(\tilde a^2-1)k'^2\sd^2$. With the sign of $\mathcal{P}_\rho$ fixed in Sec.~\ref{sec:deconfined}, positive on the infalling branch and negative on the outgoing one, we have $\sgn\mathcal{P}_\rho=-\sgn\dot r$. Since $\dot r<0$ for $0<\Omega t<\mathbb{K}$ (where $\sd>0$, $\cn>0$) and $\dot r>0$ for $\mathbb{K}<\Omega t<2\mathbb{K}$ (where $\sd>0$, $\cn<0$),
\begin{equation}\label{eq:Prho-t-th}
\boxed{\;\mathcal{P}_\rho(t)=+\,m\,k'\sqrt{\tilde a^2-1}\;\sd(\Omega t,k)\,\sgn\cn(\Omega t,k)\;}
\end{equation}
with modulus $|\mathcal{P}_\rho(t)|=m\,k'\sqrt{\tilde a^2-1}\,|\sd(\Omega t,k)|$. Both have period $2\mathbb{K}/\Omega=\mathcal{T}$. $\mathcal{P}_\rho$ vanishes at $r=r_*$ ($\Omega t=2n\mathbb{K}$), and at $r=r_0$ ($\Omega t=(2n+1)\mathbb{K}$) it jumps from $+m\sqrt{\tilde a^2-1}$ to $-m\sqrt{\tilde a^2-1}$, using $\sd(\mathbb{K})=1/k'$. (In a Cartesian coordinate running through the tip one would instead have the smooth $+m k'\sqrt{\tilde a^2-1}\,\sd(\Omega t)$, with period $2\mathcal{T}$; this is not the convention used here.)

Using $dt=dr/|\dot r|$, the complexity follows from \eqref{eq:rdot-Prho-th} without solving for $r(t)$, since $\sqrt{r_*^2-r^2}$ cancels in
\begin{equation}\label{eq:Prho-rdot-th}
\frac{|P_\rho|}{|\dot r|}=\frac{2m\,r_*\sqrt{\pi g_sN}}{r\sqrt{\lambda(r)\,(r^4-r_0^4)}}.
\end{equation}

Because $\mathcal{P}_\rho$ and $\dot r$ have opposite signs, $\epsilon\,d\mathcal{C}_{\mathcal K}=(\mathcal{P}_\rho/\dot r)\,dr=-\bigl(|\mathcal{P}_\rho|/|\dot r|\bigr)\,dr$ on both legs. With $\mathcal{C}_{\mathcal{K}}=0$ at release and $s=r^2/r_0^2$,
\begin{equation}\label{eq:CK-of-r-th}
\epsilon\,\mathcal{C}_{\mathcal{K}}(r)=\frac{m\,\tilde{a}}{M_{\rm KK}}\int_{r^2/r_0^2}^{\tilde{a}^2}\frac{ds}{s\sqrt{\lambda(s)\,(s^2-1)}},
\end{equation}
on the infalling and the outgoing leg alike. $\mathcal{C}_{\mathcal{K}}$ is thus a function of $r$ alone: on the way out the probe retraces the infalling values, and $\mathcal{C}_{\mathcal{K}}$ returns to zero each time $r=r_*$. Hence $\mathcal{C}_{\mathcal{K}}(t)$ is exactly $\mathcal{T}$-periodic, with no net growth per cycle, $\Delta\mathcal{C}_{\rm cycle}=0$. Its extremum is reached at the tip,
\begin{equation}\label{eq:CK-peak-exact-th}
\boxed{\;\epsilon\,\mathcal{C}_{\mathcal{K}}^{\rm peak}=\epsilon\,\mathcal{C}_{\mathcal{K}}(r_0)=\frac{m\,\tilde{a}\,\mathcal{J}(\tilde{a})}{M_{\rm KK}},\qquad\mathcal{J}(\tilde{a})=\int_1^{\tilde{a}^2}\frac{ds}{s}\sqrt{\frac{s+2}{(s+3)(s^2-1)}}\;}
\end{equation}
This is exact at leading order in $N$.

For $\lambda=1$, $\int_1^{\tilde{a}^2}ds/(s\sqrt{s^2-1})=\arccos(\tilde{a}^{-2})=2\arcsin k$. Applying \eqref{eq:mean-value} with weight $1/(s\sqrt{s^2-1})$ gives $\lambda_{\mathcal{C}}\in[R_*,\frac43]$ with
\begin{equation}\label{eq:CK-peak-th}
\mathcal{J}=\frac{2\arcsin k}{\sqrt{\lambda_{\mathcal{C}}}},\qquad\epsilon\,\mathcal{C}_{\mathcal{K}}^{\rm peak}=\frac{2m\,\tilde{a}\arcsin k}{\sqrt{\lambda_{\mathcal{C}}}\,M_{\rm KK}}.
\end{equation}
Since the weights differ, $\lambda_{\mathcal{C}}\neq\lambda_T$ in general; both tend to $\frac43$ as $\tilde{a}\to1$, where $|\epsilon\,\mathcal{C}_{\mathcal{K}}^{\rm peak}|\simeq\sqrt{3/2}\,m\sqrt{\tilde{a}^2-1}/M_{\rm KK}$. For $\tilde{a}\gg1$, $\mathcal{J}\to\mathcal{J}_\infty=1.40309\ldots$, so the peak grows linearly with the release point, $|\epsilon\,\mathcal{C}_{\mathcal{K}}^{\rm peak}|\simeq1.40309\,m\,\tilde{a}/M_{\rm KK}$.

 Along \eqref{eq:x-of-t-th}, Eq. \eqref{eq:Prho-t-th} integrates with \eqref{eq:jacobi-integrals} and $\sqrt{\tilde{a}^2-1}/k=\sqrt2\,\tilde{a}$. With $\mathcal{C}_{\mathcal{K}}(0)=0$ at release,
\begin{equation}\label{eq:CK-t-th}
\boxed{\;\epsilon\,\mathcal{C}_{\mathcal{K}}(t)=\frac{2m\,\tilde{a}}{\sqrt{\lambda_T}\,M_{\rm KK}}\Big[\arcsin k-\arcsin\!\big(k\,|\cd(\Omega t,k)|\big)\Big]\;}
\end{equation}
valid for all $t$, since $|\cd|$ has period $2\mathbb{K}$. $\mathcal{C}_{\mathcal{K}}$ vanishes at $\Omega t=2n\mathbb{K}$ and reaches its extremum at $\Omega t=(2n+1)\mathbb{K}$, where it has a cusp because $\dot{\mathcal{C}}_{\mathcal{K}}=P_\rho/\epsilon$ changes sign discontinuously. The extremum of \eqref{eq:CK-t-th}, $2m\tilde{a}\arcsin k/(\sqrt{\lambda_T}M_{\rm KK})$, differs from the exact \eqref{eq:CK-peak-exact-th} only by the factor $\sqrt{\lambda_{\mathcal{C}}/\lambda_T}$, which lies between $(3R_*/4)^{1/2}$ and $(4/(3R_*))^{1/2}$ and tends to $1$ as $\tilde{a}\to1$, while \eqref{eq:CK-of-r-th} is exact as a function of $r$.

\subsection{Relation to glueball masses and remarks}\label{app:glueball}

At leading order the glueball masses scale as $m_n=c_nM_{\rm KK}$ with dimensionless coefficients $c_n$ \cite{Csaki:1998qr, Sil:2017jtk}; in the MQGP background with IR cut-off $r_0$ of \cite{Sil:2017jtk} they are computed in units of $r_0/L^2=M_{\rm KK}/2$, so $c_n$ is half the coefficient quoted there, up to $\mathcal{O}(1)$ constants fixed in \cite{Sil:2017jtk} by matching to lattice data. Hence
\begin{equation}\label{eq:glueball-th}
\tau\,m_n=c_n\,\mathcal{I}(\tilde a),\qquad\frac{\omega}{m_n}=\frac{\pi}{c_n\,\mathcal{I}(\tilde a)},
\end{equation}
a prediction with no further free parameters once the $c_n$ are known. We close with four remarks.
\begin{itemize}
\item Periodicity, the period \eqref{eq:I-a-th}, and the cycle increment and average rate \eqref{eq:CK-of-r-th} are exact at leading order in $N$. Only the intra-cycle time dependence, \eqref{eq:x-of-t-th}, \eqref{eq:Prho-t-th} and \eqref{eq:CK-t-th}, uses the constant-$\lambda$ replacement.
\item The relation to $M_{\rm KK}$ assumes $L^4=4\pi g_sN$; another normalization changes only \eqref{eq:MKK-th}, not $\mathcal{I}$ or $\mathcal{J}$.
\item The lower turning point is the smooth tip, reached in finite $t$ since $\dot r\propto\sqrt{r-r_0}$. In the black-hole background the IR end $r_h$ is a horizon, approached only asymptotically in boundary time, so there is no turning point and no periodicity.
\item At order $g_s^2M^2N_f/N$, $\dot r^2$ acquires a smooth positive factor $\Phi(r)=1+\mathcal{O}(g_s^2M^2N_f/N)$. The periodicity proof is unchanged, and \eqref{eq:period-closed-th} holds with $\lambda_T\in[R_*\Phi_{\min},\frac43\Phi_{\max}]$.
\end{itemize}

\section{Proof of Eq(\ref{eq:period-ratio-th})}
\label{Sec:Eq137proof}
The ratio in Eq(\ref{eq:period-ratio-th}) is computed at LO in $N$, i.e. at $M=0$, where $F_{\rm th}\to32\pi^2N$. Its NLO correction, of order $g_sM^2/N$ and $g_s^2M^2N_f/N$, shifts $\omega_{\rm IR}$ and $\omega_{\rm UV}$ differently and is not computed here. At $M=0$ the confined rate gives, with $\tilde{a}=r_*/r_0$ and $M_{KK}=2r_0/L^2$,
\begin{equation}\label{eq:rdot-M0-th}
|\dot r|=\frac{M_{KK}}{2r_*r_0}\sqrt{\lambda(r)\,(r^4-r_0^4)(r_*^2-r^2)},\qquad\lambda(r)=\frac{r^2+3r_0^2}{r^2+2r_0^2}\in\left[\frac{\tilde{a}^2+3}{\tilde{a}^2+2},\frac43\right].
\end{equation}
In $s=r^2/r_0^2$ this becomes
\begin{equation}\label{eq:ds-dt-th}
\left(\frac{ds}{dt}\right)^2=\frac{M_{KK}^2}{\tilde{a}^2}\,\lambda(s)\,s\,(s^2-1)(\tilde{a}^2-s),\qquad\lambda(s)=\frac{s+3}{s+2}.
\end{equation}
The turning points are the tip, $s=1$, and the release point, $s=\tilde{a}^2$. Both are simple zeros, so the motion is periodic, with period
\begin{equation}\label{eq:period-I-th}
\mathcal{T}(\tilde{a})=\frac{2I(\tilde{a})}{M_{KK}},\qquad I(\tilde{a})=\tilde{a}\int_1^{\tilde{a}^2}\frac{ds}{\sqrt{\lambda(s)\,s\,(s^2-1)(\tilde{a}^2-s)}},\qquad\omega=\frac{2\pi}{\mathcal{T}}=\frac{\pi}{I(\tilde{a})}M_{KK}.
\end{equation}
The ratio of periods is therefore $\mathcal{T}_{\rm IR}/\mathcal{T}_{\rm UV}=I(1)/I(\infty)$, in which $M_{KK}$ cancels.
\begin{itemize}
\item \textit{IR release, $\tilde{a}\to1$.} The integration range shrinks to $s=1$. There $s(s^2-1)\simeq2(s-1)$ and $\lambda\to\frac43$. Using $\int_\alpha^\beta ds/\sqrt{(s-\alpha)(\beta-s)}=\pi$,
\begin{equation}\label{eq:omega-IR-th}
I(1)=\int_1^{\tilde{a}^2}\frac{ds}{\sqrt{\frac83(s-1)(\tilde{a}^2-s)}}=\frac{\pi}{\sqrt{8/3}},\qquad\omega_{\rm IR}=\sqrt{\tfrac83}\,M_{KK}=1.633\,M_{KK}.
\end{equation}
This is the harmonic frequency of small oscillations about the tip.
\item \textit{UV release, $\tilde{a}\to\infty$.} For $s\ll \tilde{a}^2$, $\tilde{a}/\sqrt{\tilde{a}^2-s}\to1$. The region $s\sim \tilde{a}^2$ contributes only $\mathcal{O}(1/\tilde{a})$, because there $s(s^2-1)\simeq \tilde{a}^6$. Hence
\begin{equation}\label{eq:omega-UV-th}
I(\infty)=\int_1^\infty\frac{ds}{\sqrt{\frac{s+3}{s+2}\,s\,(s^2-1)}}=2.4049,\qquad\omega_{\rm UV}=\frac{\pi}{I(\infty)}M_{KK}=1.306\,M_{KK}.
\end{equation}
The integral converges at both ends: as $(s-1)^{-1/2}$ at the tip, and as $s^{-3/2}$ at infinity.
\end{itemize}
$I(\tilde{a})$ grows monotonically between these limits: $\omega/M_{KK}=1.633,\,1.482,\,1.359,\,1.311,\,1.306$ for $\tilde{a}=1,\,1.5,\,3,\,10,\,100$. This gives the range $\omega\in[1.306,1.633]\,M_{KK}$, and
\begin{equation}\label{eq:period-ratio-value-th}
\frac{\mathcal{T}_{\rm IR}}{\mathcal{T}_{\rm UV}}=\frac{I(1)}{I(\infty)}=\frac{\pi/\sqrt{8/3}}{2.4049}=0.7999\simeq0.800.
\end{equation}

\section{Metric components}
\label{Sec:metric}

In this appendix we list the components of the $\mathcal{M}$-theory metric that enter the probe dynamics and the Krylov complexity, first explicitly and then in a compact notation.

The common notations used in the derivations are:
\begin{eqnarray}
L^4\equiv4\pi g_sN, \qquad \Sigma\left(\alpha_{\theta_1},\alpha_{\theta_2}\right)\equiv19683\sqrt{6}\,\alpha_{\theta_1}^6+6642\,\alpha_{\theta_1}^3\alpha_{\theta_2}^2-40\sqrt{6}\,\alpha_{\theta_2}^4, \nonumber\\
f_{x^{10}x^{10}}(\tilde{r})\equiv-\,\frac{27\,b^{10}\left(1+9b^2\right)^4M\left(6a^2+\tilde{r}^2\right)\log^3\tilde{r}\Sigma \left(\alpha_{\theta_1},\alpha_{\theta_2}\right)}{\pi\left(3b^2-1\right)^5\left(1+6b^2\right)^4N^{5/4}N_f\left(\log N\right)^4\tilde{r}^2\left(9a^2+\tilde{r}^2\right)\alpha_{\theta_2}^3},
\end{eqnarray}
where, $\tilde{r}=r_h$ in the black-hole background (deconfined phase), and $\tilde{r}=r_0$ in the thermal background (confined phase).

\subsection{Black-hole background ($T>T_c$)}
\label{sec:C-bh}

For $\alpha_{\theta_{1,2}}=1$, the components entering Eqs.~\eqref{eq:rdot-beta-general}--\eqref{eq:B-expand} are
\begin{align}
G^{(0)}_{tt}&=\frac{r^2\left(1-\frac{r_h^4}{r^4}\right)}{2\sqrt{\pi g_s}\,N^{3/2}}
\left[N-\frac{3g_sM^2\log r}{32\pi^2}\Big(8\pi+6g_sN_f-g_sN_f\log N-2g_sN_f\log4+12g_sN_f\log r\Big)\right],\label{eq:C-Gtt0-bh}\\[6pt]
G^{(0)}_{rr}&=\frac{2\sqrt{\pi g_s}\left(r^2+6b^2r_h^2\right)}{r^2\left(r^2+9b^2r_h^2\right)\left(1-\frac{r_h^4}{r^4}\right)}
\Bigg[\sqrt{N}-\frac{6\,b\,g_sM^2\,r^2r_h^2\left(c_1+c_2\log r_h\right)}{\sqrt{N}\left(r^2+6b^2r_h^2\right)\left(r^2+9b^2r_h^2\right)}\nonumber\\
&\hspace{4.6cm}+\frac{3g_sM^2\log r}{32\pi^2\sqrt{N}}\Big(8\pi+6g_sN_f-g_sN_f\log N-2g_sN_f\log4+12g_sN_f\log r\Big)\Bigg],\label{eq:C-Grr0-bh}\\[6pt]
G^{(1)}_{tt}&=\frac{27\,b^{10}\left(1+9b^2\right)^4M\,r^3\left(r-2r_h\right)\left(6a^2+r_h^2\right)\left(1-\frac{r_h^4}{r^4}\right)\log^3r_h\;\Sigma\left(\alpha_{\theta_1},\alpha_{\theta_2}\right)}{4\left(3b^2-1\right)^5\left(1+6b^2\right)^4\sqrt{g_s}\,\pi^{3/2}N^{7/4}N_f\left(\log N\right)^4r_h^4\left(9a^2+r_h^2\right)\alpha_{\theta_2}^3},\label{eq:C-Gtt1-bh}\\[6pt]
G^{(1)}_{rr}&=\frac{2\sqrt{\pi g_sN}\left(r^2+6b^2r_h^2\right)\left(\mathcal{C}^{\rm bh}_{zz}-2\mathcal{C}^{\rm bh}_{\theta_1z}+2\mathcal{C}^{\rm bh}_{\theta_1x}\right)}{r^2\left(r^2+9b^2r_h^2\right)\left(1-\frac{r_h^4}{r^4}\right)},\label{eq:C-Grr1-bh}
\end{align}
where $\mathcal{C}^{\rm bh}_{zz}$, $\mathcal{C}^{\rm bh}_{\theta_1z}$ and $\mathcal{C}^{\rm bh}_{\theta_1x}$ are the integration constants of the $\mathcal{O}(\beta)$ metric appearing in Eqs.~\eqref{eq:rdot-beta-bh}--\eqref{eq:Czz-Cth1z-bh}.

In the compact notations, and restoring the $\alpha_{\theta_1},\alpha_{\theta_2}$ we define the radial functions
\begin{align}
F(r)&\equiv32\pi^2N\left[1-\frac{3g_sM^2}{4\pi N}\log r+\frac{3g_s^2M^2N_f}{32\pi^2N}\left(\log N-6+\log\frac{16}{\left(\alpha_{\theta_1}\alpha_{\theta_2}\right)^2}\right)\log r-\frac{9g_s^2M^2N_f}{8\pi^2N}\log^2r\right],\label{eq:C-F-bh}\\
G(r)&\equiv64\pi^2N-F(r),\label{eq:C-G-bh}
\end{align}
which reduce to $\mathcal{F}(r)$ and $\mathcal{G}(r)$ of Eqs.~\eqref{eq:F-bh}--\eqref{eq:G-bh} for $\alpha_{\theta_{1,2}}=1$, together with their normalised forms
\begin{equation}
f(r)\equiv\frac{F(r)}{32\pi^2N},\qquad g(r)\equiv\frac{G(r)}{32\pi^2N}=2-f(r).
\label{eq:C-fg-bh}
\end{equation}
The resolution of the conifold enters through
\begin{equation}
\Lambda^{\rm bh}(r)\equiv\frac{r^2+6b^2r_h^2}{r^2+9b^2r_h^2},
\label{eq:C-Lambda-bh}
\end{equation}
the full $G_{rr}$ radial function, including the $c_{1,2}$ terms, is
\begin{equation}
\tilde h(r)\equiv\Lambda^{\rm bh}(r)\,g(r)-\frac{6\,b\,g_sM^2\,r^2r_h^2\left(c_1+c_2\log r_h\right)}{N\left(r^2+9b^2r_h^2\right)^2},
\label{eq:C-htilde-bh}
\end{equation}
and the $\mathcal{O}(\beta)$ integration constants enter only through
\begin{equation}
\mathcal{C}^{\rm bh}\equiv\mathcal{C}^{\rm bh}_{zz}-2\mathcal{C}^{\rm bh}_{\theta_1z}+2\mathcal{C}^{\rm bh}_{\theta_1x}.
\label{eq:C-C-bh}
\end{equation}
For $b=1/\sqrt3$, $\Lambda^{\rm bh}(r)=(r^2+2r_h^2)/(r^2+3r_h^2)$ and $\tilde h(r)=\mathcal{H}(r)/\big[32\pi^2N\,(r^2+3r_h^2)^2\big]$, with $\mathcal{H}(r)$ of Eq.~\eqref{eq:Hcal-bh}. In this notation, Eqs.~(\ref{eq:C-Gtt0-bh})--(\ref{eq:C-Grr1-bh}) read
\begin{align}
G^{(0)}_{tt}&=\frac{r^4-r_h^4}{L^2r^2}\,f(r), &
G^{(0)}_{rr}&=\frac{L^2r^2}{r^4-r_h^4}\,\tilde h(r),\label{eq:C-compact0-bh}\\
G^{(1)}_{tt}&=-\,\frac{r\left(r-2r_h\right)}{2r_h^2}\,f_{x^{10}x^{10}}(r_h)\,\frac{r^4-r_h^4}{L^2r^2}, &
G^{(1)}_{rr}&=\frac{L^2r^2}{r^4-r_h^4}\,\Lambda^{\rm bh}(r)\,\mathcal{C}^{\rm bh}.\label{eq:C-compact1-bh}
\end{align}
Since $\mathcal{C}^{\rm bh}\approx0$ by Eqs.~\eqref{eq:Cth1x-bh}--\eqref{eq:Czz-Cth1z-bh}, $G^{(1)}_{rr}$ is negligible, and the $\mathcal{O}(\beta)$ correction enters the complexity only through $G^{(1)}_{tt}$.

\subsection{Thermal background ($T<T_c$)}
\label{sec:C-th}

Up to $\mathcal{O}(\beta)$, the components entering the confined-phase analysis of Sec.~\ref{sec:confined} are
\begin{align}
&G_{tt}=G_{x^{1}x{1}}=G_{x^{2}x^{2}}=\frac{r^2\left(32\pi^2N+3g_s^2M^2N_f\log N\log r-36g_s^2M^2N_f\log^2r\right)}{64\sqrt{g_s}\,\pi^{5/2}N^{3/2}}+\frac{\beta\,r^2f_{x^{10}x^{10}}(r_0)}{4\sqrt{\pi g_sN}},\label{eq:C-Gtt-th}\\[6pt]
& G_{x^{3}x^{3}}=\frac{\left(r^4-r_0^4\right)\left(32\pi^2N+3g_s^2M^2N_f\log N\log r-36g_s^2M^2N_f\log^2r\right)}{64\sqrt{g_s}\,\pi^{5/2}N^{3/2}\,r^2}+\frac{\beta\left(r^4-r_0^4\right)f_{x^{10}x^{10}}(r_0)}{4\sqrt{\pi g_sN}\,r^2},\label{eq:C-G33-th}\\[6pt]
&G_{rr}=\frac{2\sqrt{\pi g_sN}\,r^2\left(r^2+6a^2\right)}{\left(r^2+9a^2\right)\left(r^4-r_0^4\right)}\nonumber\\
&\quad-\frac{3g_s^{3/2}M^2r^2}{16\,\pi^{3/2}\sqrt{N}\left(r^2+9a^2\right)^2\left(r^4-r_0^4\right)}\Big[g_sN_f\left(r^4+15a^2r^2+54a^4\right)\left(\log N\log r-12\log^2r\right)\nonumber\\
&\hspace{6.2cm}+64\pi^2a^2r^2\left(c_1+c_2\log r_0\right)\Big]\nonumber\\
&\quad+\frac{\beta\sqrt{\pi g_sN}\left(r^2+6a^2\right)f_{x^{10}x^{10}}(r_0)}{r^2\left(r^2+9a^2\right)\left(1-\frac{r_0^4}{r^4}\right)}.\label{eq:C-Grr-th}
\end{align}

\paragraph{Compact notation.} In the thermal background the bare cascade logarithm cancels, and only the flavour--cascade cross terms survive. We collect them in
\begin{equation}
\kappa_{\rm th}(r)\equiv3g_s^2M^2N_f\left(\log N\log r-12\log^2r\right),
\label{eq:C-kappa-th}
\end{equation}
and define
\begin{align}
F_{\rm th}(r)&\equiv32\pi^2N+\kappa_{\rm th}(r), & G_{\rm th}(r)&\equiv32\pi^2N-\kappa_{\rm th}(r),\label{eq:C-FG-th}\\
f_{\rm th}(r)&\equiv\frac{F_{\rm th}(r)}{32\pi^2N}=1+\frac{\kappa_{\rm th}(r)}{32\pi^2N}, & g_{\rm th}(r)&\equiv\frac{G_{\rm th}(r)}{32\pi^2N}=1-\frac{\kappa_{\rm th}(r)}{32\pi^2N},\label{eq:C-fg-th}
\end{align}
so that $F_{\rm th}$ and $G_{\rm th}$ are $\mathcal{F}_{\rm th}$ and $\mathcal{G}_{\rm th}$ of Eqs.~\eqref{eq:F-th}--\eqref{eq:G-th}. We further define
\begin{equation}
\Lambda^{\rm th}(r)\equiv\frac{r^2+6a^2}{r^2+9a^2},\qquad
\tilde h_{\rm th}(r)\equiv\Lambda^{\rm th}(r)\,g_{\rm th}(r)-\frac{6\,g_sM^2a^2r^2\left(c_1+c_2\log r_0\right)}{N\left(r^2+9a^2\right)^2}.
\label{eq:C-htilde-th}
\end{equation}
For $a=r_0/\sqrt3$, $\Lambda^{\rm th}(r)=(r^2+2r_0^2)/(r^2+3r_0^2)$ and $\tilde h_{\rm th}(r)=\tilde{\mathcal{A}}_{\rm th}(r)/\big[32\pi^2N\,(r^2+3r_0^2)^2\big]$, with $\tilde{\mathcal{A}}_{\rm th}(r)$ of Eq.~\eqref{eq:A-th}. In this notation, Eqs.~(\ref{eq:C-Gtt-th})--(\ref{eq:C-Grr-th}) read
\begin{align}
G_{tt}=G_{x^{1}x^{1}}=G_{x^{2}x^{2}}&=\frac{r^2}{L^2}\left[f_{\rm th}(r)+\frac{\beta}{2}\,f_{x^{10}x^{10}}(r_0)\right],\label{eq:C-compact-tt-th}\\
G_{x^{3}x^{3}}&=\left(1-\frac{r_0^4}{r^4}\right)G_{tt},\label{eq:C-compact-33-th}\\
G_{rr}&=\frac{L^2r^2}{r^4-r_0^4}\left[\tilde h_{\rm th}(r)+\frac{\beta}{2}\,\Lambda^{\rm th}(r)\,f_{x^{10}x^{10}}(r_0)\right].\label{eq:C-compact-rr-th}
\end{align}



\begin{thebibliography}{99}


\bibitem{Caputa:2024sux}
P.~Caputa, B.~Chen, R.~W.~McDonald, J.~Sim{\'o}n and B.~Strittmatter,
\textit{Spread complexity rate as proper momentum},
Phys. Rev. D \textbf{113}, no.4, L041901 (2026)
doi:10.1103/7zs8-9zpg
[arXiv:2410.23334 [hep-th]].

\bibitem{Susskind:2014rva} L. Susskind, \textit{Computational Complexity and Black Hole Horizons}, Fortsch. Phys. \textbf{64}, 24-43 (2016) [arXiv:1403.5695 [hep-th]].

\bibitem{Stanford:2014jda} D. Stanford and L. Susskind, \textit{Complexity and Shock Wave Geometries}, Phys. Rev. D \textbf{90}, no.12, 126007 (2014) [arXiv:1406.2678 [hep-th]].

\bibitem{Brown:2015bva} A. R. Brown, D. A. Roberts, L. Susskind, B. Swingle and Y. Zhao, \textit{Holographic Complexity Equals Bulk Action?}, Phys. Rev. Lett. \textbf{116}, no.19, 191301 (2016) [arXiv:1509.07876 [hep-th]].

\bibitem{Brown:2016wib} A. R. Brown, D. A. Roberts, L. Susskind, B. Swingle and Y. Zhao, \textit{Complexity, action, and black holes}, Phys. Rev. D \textbf{93}, no.8, 086006 (2016) [arXiv:1512.04993 [hep-th]].

\bibitem{Lehner:2016vdi}
L.~Lehner, R.~C.~Myers, E.~Poisson and R.~D.~Sorkin,
\textit{Gravitational action with null boundaries},
Phys. Rev. D \textbf{94}, no.8, 084046 (2016)
doi:10.1103/PhysRevD.94.084046
[arXiv:1609.00207 [hep-th]].

\bibitem{Parker:2018yvk} D. E. Parker, X. Cao, A. Avdoshkin, T. Scaffidi and E. Altman, \textit{A Universal Operator Growth Hypothesis}, Phys. Rev. X \textbf{9}, no.4, 041017 (2019) [arXiv:1812.08657 [cond-mat.stat-mech]].

\bibitem{Baggioli:2024wbz} M. Baggioli, K. B. Huh, H. S. Jeong, K. Y. Kim and J. F. Pedraza, \textit{Krylov complexity as an order parameter for quantum chaotic-integrable transitions}, Phys. Rev. Res. \textbf{7}, no.2, 023028 (2025) doi:10.1103/PhysRevResearch.7.023028[arXiv:2407.17054 [hep-th]].

\bibitem{Nunez:2026vhw} C. Nunez, J. F. Pedraza and J. G. Subils, \textit{Complexity measures in holographic cascading theories with multiscale dynamics},[arXiv:2608.10060 [hep-th]].

\bibitem{Fatemiabhari:2025usn}
A.~Fatemiabhari, H.~Nastase, C.~Nunez and D.~Roychowdhury,
\textit{Holographic Krylov complexity in confining gauge theories},
JHEP \textbf{09}, 155 (2026)
doi:10.1007/JHEP09(2026)155
[arXiv:2511.22717 [hep-th]].

\bibitem{Khan:2026lcz} M. A. Khan and J. Pal, \textit{Holographic Krylov Complexity in Taub--NUT--AdS$_4$: Particle and String Probes}, [arXiv:2612.13929 [hep-th]].

\bibitem{Fatemiabhari:2026goj} A. Fatemiabhari and C. N\'u\~nez, \textit{Krylov Complexity, Confinement and Universality}, JHEP \textbf{07}, 035 (2026) [arXiv:2602.17757 [hep-th]].

\bibitem{Ouyang:2003df} P. Ouyang, \textit{Holomorphic D7-branes and flavored $\mathcal{N}=1$ gauge theories}, Nucl. Phys. B \textbf{699}, 207 (2004) [arXiv:hep-th/0311084].


\bibitem{metrics}
M.~Mia, K.~Dasgupta, C.~Gale and S.~Jeon,
\textit{Five Easy Pieces: The Dynamics of Quarks in Strongly Coupled Plasmas},
Nucl. Phys. B \textbf{839}, 187-293 (2010)
doi:10.1016/j.nuclphysb.2010.06.014
[arXiv:0902.1540 [hep-th]].


\bibitem{MQGP}
M.~Dhuria and A.~Misra,
\textit{Towards MQGP},
JHEP \textbf{11}, 001 (2013)
doi:10.1007/JHEP11(2013)001
[arXiv:1306.4339 [hep-th]].

\bibitem{ACMS} A. Misra and G. Yadav, \textit{On the ubiquity of (almost) contact structures in hot MQCD at intermediate coupling}, Int. J. Geom. Meth. Mod. Phys. \textbf{23} (2026) no.11, 2550284 doi:10.1142/s0219887825502846 [arXiv:2211.13186 [hep-th]].

\bibitem{Vikas+Gopal+Aalok} V. Yadav, G. Yadav and A. Misra,\textit{(Phenomenology/Lattice-Compatible) $SU(3)$ M$\chi$PT HD up to $\mathcal{O}(p^4)$ and the $\mathcal{O}\left(R^4\right)$-Large-$N$ Connection}, JHEP 2108 (2021) 151 [arXiv:2011.04660 [hep-th]].

\bibitem{OR4} A. Misra and V. Yadav, \textit{On $\mathcal{M}$-Theory Dual of Large-$N$ Thermal QCD-Like Theories up to $\mathcal{O}(R^4)$ and $G$-Structure Classification of Underlying Non-Supersymmetric Geometries}, Adv. Theor. Math. Phys. 26, 10 (2022) [arXiv:2004.07259 [hep-th]].

\bibitem{M.Ionel and M.Min-OO (2008)} M. Ionel and M. Min-Oo, \textit{Cohomogeneity One Special Lagrangian 3-Folds in the Deformed and the Resolved Conifolds}, Illinois Journal of Mathematics, Vol. 52, Number 3 (2008).

\bibitem{NPB} K. Sil and A. Misra, \textit{On Aspects of Holographic Thermal QCD at Finite Coupling}, Nucl. Phys. B \textbf{910}, 754 (2016) [arXiv:1507.02692 [hep-th]].

\bibitem{SYZ-free-delocalization} M. Becker, K. Dasgupta, A. Knauf and R. Tatar, \textit{Geometric transitions, flops and nonKahler manifolds. I.}, Nucl. Phys. B \textbf{702}, 207 (2004) [hep-th/0403288].

\bibitem{Witten:1998zw} E. Witten, \textit{Anti-de Sitter space, thermal phase transition, and confinement in gauge theories}, Adv. Theor. Math. Phys. \textbf{2}, 505-532 (1998) doi:10.4310/ATMP.1998.v2.n3.a3 [arXiv:hep-th/9803131 [hep-th]].

\bibitem{VA-Glueball-decay} V. Yadav and A. Misra, \textit{M-Theory Exotic Scalar Glueball Decays to Mesons at Finite Coupling}, JHEP \textbf{09}, 133 (2018) [arXiv:1808.01182 [hep-th]].

\bibitem{Kruczenski et al-2003} M. Kruczenski, D. Mateos, R. C. Myers and D. J. Winters, \textit{Towards a holographic dual of large-$N_c$ QCD}, JHEP 0405 (2004) 041 [arXiv:hep-th/0311270].

\bibitem{DM-transport-2014} M. Dhuria and A. Misra, \textit{Transport Coefficients of Black MQGP M3-Branes}, Eur. Phys. J. C \textbf{75}, 16 (2015) [arXiv:1406.6076[hep-th]].

\bibitem{Armoni et al-2020} R. Argurio, A. Armoni, M. Bertolini, F. Mignosa and P. Niro, \textit{Vacuum structure of large N QCD$_3$ from holography}, JHEP \textbf{07}, 134 (2020) [arXiv:2006.01755[hep-th]].

\bibitem{Becker-sisters-O(R^4)} K. Becker and M. Becker, \textit{Supersymmetry Breaking, M-Theory and Fluxes}, JHEP \textbf{07}, 038 (2001) [arXiv:hep-th/0107044].

\bibitem{Gopal-Tc-Vorticity} G. Yadav, \textit{Deconfinement temperature of rotating QGP at intermediate coupling from M-theory}, Phys. Lett. B 841 (2023) 137925 [arXiv:2203.11959 [hep-th]].

\bibitem{Fan:2024iop} Z. Y. Fan, \textit{Momentum-Krylov complexity correspondence},[arXiv:2411.04492 [hep-th]].

\bibitem{Maldacena:2015waa} J. Maldacena, S. H. Shenker and D. Stanford, \textit{A bound on chaos}, JHEP \textbf{08}, 106 (2016) [arXiv:1503.01409 [hep-th]].


\bibitem{Kushwah:2024ngr}
S.~S.~Kushwah and A.~Misra,
\textit{Bulk viscosity, speed of sound, and contact structure at intermediate coupling},
Phys. Rev. D \textbf{110}, no.12, 126010 (2024)
doi:10.1103/PhysRevD.110.126010
[arXiv:2403.10541 [hep-th]].

\bibitem{Klebanov:2000nc} I. R. Klebanov and A. A. Tseytlin, \textit{Gravity duals of supersymmetric SU(N) x SU(N+M) gauge theories}, Nucl. Phys. B \textbf{578}, 123-138 (2000) [arXiv:hep-th/0002159].

\bibitem{Klebanov:2000hb} I. R. Klebanov and M. J. Strassler, \textit{Supergravity and a confining gauge theory: Duality cascades and $\chi$SB-resolution of naked singularities}, JHEP \textbf{08}, 052 (2000) [arXiv:hep-th/0007191].

\bibitem{Kushwah:2026fwn}
S.~S.~Kushwah,
\textit{Charge transport in magnetized holographic $ \mathcal{M} $-QGP},
JHEP \textbf{09}, 164 (2026)
doi:10.1007/JHEP09(2026)164
[arXiv:2605.08339 [hep-th]].

\bibitem{Nunez:2026kwr} C. Nunez and D. Roychowdhury, \textit{Krylov Complexity and $c$-function along RG Flows}, [arXiv:2608.02715 [hep-th]].

\bibitem{Klebanov:1998hh} I. R. Klebanov and E. Witten, \textit{Superconformal field theory on three-branes at a Calabi-Yau singularity}, Nucl. Phys. B \textbf{536}, 199-218 (1998) [arXiv:hep-th/9807080].

\bibitem{Dymarsky:2021bjq} A. Dymarsky and M. Smolkin, \textit{Krylov complexity in conformal field theory}, Phys. Rev. D \textbf{104}, no.8, L081702 (2021) [arXiv:2104.09514 [hep-th]].

\bibitem{Avdoshkin:2022xuw} A. Avdoshkin, A. Dymarsky and M. Smolkin, \textit{Krylov complexity in quantum field theory, and beyond}, JHEP \textbf{06}, 066 (2024) [arXiv:2212.14429 [hep-th]].

\bibitem{Byrd:1971bey}
P.~F.~Byrd and M.~D.~Friedman,
\textit{Handbook of Elliptic Integrals for Engineers and Scientists},
Springer, 1971,
ISBN 978-3-642-65140-3, 978-3-642-65138-0
doi:10.1007/978-3-642-65138-0
\bibitem{Csaki:1998qr}
C.~Cs\'aki, H.~Ooguri, Y.~Oz and J.~Terning,
\textit{Glueball mass spectrum from supergravity},
JHEP \textbf{01}, 017 (1999)
[arXiv:hep-th/9806021].

\bibitem{Sil:2017jtk}
K.~Sil, V.~Yadav and A.~Misra,
\textit{Top-down holographic $G$-structure glueball spectroscopy at (N)LO in $N$ and finite coupling},
Eur. Phys. J. C \textbf{77}, 381 (2017)
[arXiv:1703.01306].

\end{thebibliography}
\end{document}